\documentclass[prx,aps,superscriptaddress,floatfix,showpacs,preprintnumbers,amsmath,amssymb,amsfonts,lengthcheck]{revtex4-2}

\usepackage{graphicx}
\usepackage{dcolumn}
\usepackage{bm}

\usepackage{amsmath,amssymb,bm}
\usepackage{physics}
\usepackage{geometry}
\usepackage[colorlinks=true, allcolors=blue]{hyperref}
\usepackage{mathtools}
\usepackage{empheq}
\usepackage{esint}
\usepackage[most]{tcolorbox}
\usepackage[dvipsnames]{xcolor}
\usepackage[normalem]{ulem}

\usepackage{microtype}

\DeclareMathAlphabet\mathbfcal{OMS}{cmsy}{b}{n}

\newcommand{\lbra}[2]{\,{}_{#1}\!\bra{#2}}

\renewcommand{\vec}[1]{\mathbf{#1}}

\newcommand{\cW}{\boldsymbol{\mathcal{W}}}        
\newcommand{\fG}{\boldsymbol{\mathfrak{G}}}       
\newcommand{\bJ}{\mathbf{J}}                      
\newcommand{\bF}{\mathbf{F}}                      
\newcommand{\bLam}{\boldsymbol{\Lambda}}          
\newcommand{\nablaR}{\overleftarrow{\nabla}'}
\newcommand{\GAH}{\vec{G}_{\mathrm{AH}}}
\newcommand{\nd}{\bar{n}_{\mathrm{d}}}
\newcommand{\chit}{\tilde{\chi}}
\providecommand{\lambdabar}{{\mkern0.75mu\mathchar'26\mkern-9.75mu\lambda}} 
\newcommand{\dik}{\Delta(\kappa^{-1})^{(s)}}      

\newcommand{\madridone}{Departamento de Física Teórica de la Materia Condensada, Universidad Autónoma de Madrid, E-28049 Madrid, Spain}
\newcommand{\madridtwo}{Condensed Matter Physics Center (IFIMAC), Universidad Autónoma de Madrid, E-28049 Madrid, Spain}
\newcommand{\ethz}{Institute for Theoretical Physics, ETH Zürich, CH-8093 Zürich, Switzerland}
\newcommand{\ethztwo}{Quantum Center, ETH Zürich, CH-8093 Zürich, Switzerland}
\begin{document}

\title{Macroscopic QED for cavity-modified condensed matter:\\
When does the static picture fail?}

\author{Carlos J. Sánchez Martínez}
\affiliation{\madridone}
\affiliation{\madridtwo}
\author{Frieder Lindel}
\affiliation{\ethz}
\affiliation{\ethztwo}
\author{Francisco J. García-Vidal}
\email{fj.garcia@uam.es}
\affiliation{\madridone}
\affiliation{\madridtwo}
\author{Johannes Feist}
\email{johannes.feist@uam.es}
\affiliation{\madridone}
\affiliation{\madridtwo}

\begin{abstract}

Recent experiments have reported cavity-induced modifications of the equilibrium properties of condensed-matter systems, opening new avenues for controlling quantum phases of matter. Despite substantial theoretical effort, the mechanism behind these changes is still not well understood; in particular, it is debated whether these modifications are electrostatic in origin or reflect the dynamical vacuum fluctuations of the electromagnetic field. Here, we address this question with a general framework, valid for any condensed-matter system embedded in an arbitrary linear optical environment, which we refer to as the cavity. Using macroscopic quantum electrodynamics, we integrate out the medium-assisted electromagnetic field and obtain an effective action for the condensed-matter system. The cavity mediates a retarded (i.e., noninstantaneous) and nonresonant interaction, whose kernel is the dyadic Green tensor at imaginary frequencies; the static picture corresponds to the zero-frequency component of this kernel. We illustrate the failure of the static picture for a two-dimensional electron gas, treated within the random-phase approximation, at subwavelength distances from a planar substrate. We find that the cavity-mediated interaction is effectively static only when the characteristic frequencies of the cavity excitations lie well above those of the collective excitations of the electron gas. Self-screening makes the two-dimensional plasmon, rather than the Fermi energy or the particle--hole continuum, the relevant matter scale. When the cavity excitations lie at or below this plasmon energy, no static dielectric description applies: the cavity-induced corrections to the ground-state energy and compressibility can even change sign.
\end{abstract}

\maketitle


\section{\label{sec:1} Introduction}

Condensed-matter systems exhibit a remarkable variety of phases and collective phenomena, such as superconductivity~\cite{Bardeen1957}, ferromagnetism~\cite{Weiss1907}, and quantum Hall states~\cite{Klitzing1980}, which emerge from the interactions between their microscopic constituents~\cite{Chaikin1995}. The ability to manipulate and control these phases is of fundamental interest and provides new routes toward novel functionalities and technologies. Optical control is typically achieved by external driving, which can induce nonequilibrium effects that are inaccessible in equilibrium~\cite{Bao2022,Oka2019}, but suffers from side effects such as heating. A fundamentally different strategy is to engineer the vacuum fluctuations of the electromagnetic (EM) field with a cavity~\cite{GarciaVidal2021,Schlawin2022,bretscher2026fluctuation}. Here, a dark photonic cavity, i.e., one that is not driven and remains in its ground state, modifies the equilibrium fluctuations of the EM field experienced by the matter placed inside it.

Several experiments have reported cavity-induced modifications of, e.g., ferromagnetism~\cite{Thomas2021}, magnetotransport in quantum Hall systems~\cite{ParaviciniBagliani2019,Appugliese2022,Enkner2024,Enkner2025,Graziotto2026}, and superconductivity~\cite{Thomas2025,Keren2026,Wang2026,zhang2026cavity,montanaro2026cavity,xu2026vacuum}. Two features of these platforms are worth emphasizing. First, with two recent exceptions~\cite{montanaro2026cavity,xu2026vacuum}, the cavities used in these experiments confine the EM field to deeply subwavelength volumes and often display sharp edges that support strong field gradients~\cite{Appugliese2022,Enkner2025,Graziotto2026,Wang2026}, both of which distinguish them from wavelength-sized Fabry--P\'erot resonators. In this subwavelength regime, the longitudinal (Coulomb-like) component of the EM field dominates over the transverse (photon-like) one, which calls into question descriptions based solely on the transverse vector potential in the Coulomb gauge. Second, the relevant cavity excitations can lie in the terahertz frequency range, either through the cavity geometry~\cite{Appugliese2022,Wang2026} or through polar materials supporting phonon polaritons~\cite{Keren2026}, i.e., at energies comparable to the characteristic excitation energies of two-dimensional (2D) electronic systems.

A large body of theoretical work has predicted cavity-induced modifications of superconductivity~\cite{Sentef2018,Curtis2019,Allocca2019,Schlawin2019,LeDe2022,Grankin2023,Andolina2024,Kozin2025,riolo2025polariton}, ferroelectricity~\cite{Ashida2020,Latini2021,Curtis2023}, magnetism~\cite{RomanRoche2021,VinasBostrom2023}, topological properties~\cite{Cheng2025}, and the electronic properties of graphene~\cite{Riolo2025,Andolina2026}. Understanding such effects in the experimental regimes described above requires a careful treatment of both the spatial structure of the EM field and the frequency dependence of the interactions it mediates within matter.

Few-mode models of the cavity field provide an effective description of the resonant excited-state phenomena typically considered in cavity quantum electrodynamics (QED), such as polariton formation, Purcell enhancement~\cite{Purcell1946}, cavity-induced changes in photochemistry~\cite{Hutchison2012}, or enhanced exciton transport~\cite{JFeist2015,JSchachenmayer2015} and energy transfer~\cite{Coles2014}. Ground-state modifications, however, involve off-resonant virtual processes over a broad frequency range, and describing them requires accounting for the full EM spectrum beyond isolated resonances~\cite{SaezBlazquez2023,Baydin2025}. This connects equilibrium cavity-induced changes in matter to the physics of dispersion forces, such as van der Waals, Casimir, and Casimir--Polder forces~\cite{Buhmann2012DispersionForcesI}, as illustrated by recent works on the Casimir control of electronic order~\cite{carlsson2026casimir} and on Casimir--Lifshitz descriptions of ground-state energy shifts~\cite{kotov2025casimir}.

In Casimir--Lifshitz descriptions, every material, including the condensed-matter system of interest, enters only through its linear EM response. A many-body description must instead retain the relevant microscopic degrees of freedom of the condensed-matter system, and integrate out only the EM field together with the material degrees of freedom of the cavity, which jointly form an effective EM environment. This yields effective cavity-mediated interactions between the constituents of the matter.
Reference~\cite{RomanRoche2022} followed this route for the photon modes of a cavity of arbitrary geometry, obtaining an effective action for the matter that becomes an effective Hamiltonian in a large-$N$ limit. Many theoretical proposals, in contrast, couple the matter to a single cavity mode~\cite{Kiffner2019,LiEckstein2020,Latini2021,RomanRoche2021,Kozin2025}, often in the regime where the cavity frequency exceeds the relevant matter excitation energies and the photon can be eliminated to obtain an effective Hamiltonian for the matter~\cite{Kiffner2019,Latini2021}. In this low-energy limit, however, including the full multimode EM field changes the picture qualitatively: the cavity-mediated interactions become instantaneous and purely electrostatic and magnetostatic, i.e., they are determined by the Green tensor at zero frequency and describe, e.g., the interaction of the charges with their static images~\cite{Pantazopoulos2024,CarlosJ2024}. Single- or few-mode truncations can therefore easily give misleading results~\cite{DeBernardis2018,SaezBlazquez2023,Pantazopoulos2024,CarlosJ2024}. Related conclusions have been reached for specific systems. A single spatially uniform mode cannot induce photon condensation~\cite{Andolina2019}, which, in a spatially varying field, coincides with a magnetostatic instability of the matter~\cite{Nataf2019,Andolina2020}. In the adiabatic limit, the photon-mediated current--current interaction is magnetostatic, and deep-subwavelength cavities only modify the density--density interaction of a 2D material through static screening by polarization charges, which rules out cavity-induced Amperean superconductivity~\cite{Andolina2024}; see also Ref.~\cite{Andolina2026} for the separation of electrostatic and vacuum contributions for graphene Landau levels in a hyperbolic phonon-polariton cavity.

Beyond this static regime, Ref.~\cite{Riolo2025} described a 2D Fermi liquid in a polaritonic cavity by replacing the bare (instantaneous) Coulomb interaction with the retarded Green function of the frequency-dependent Poisson equation, incorporating in this way the cavity-induced dynamical screening; see also Refs.~\cite{riolo2025polariton,Andolina2026}. That electrons in a polarizable environment interact through the Coulomb interaction dynamically screened by it is standard in condensed-matter physics. It follows from integrating out the interface phonons of polar substrates~\cite{MoriAndo1989,Hwang2010}, underlies frequency-dependent effective interactions in correlated materials~\cite{Aryasetiawan2004,WernerMillis2010} and the dynamical substrate screening of 2D materials~\cite{Steinke2020}, and was recently obtained for a single electron near a polar mirror in the electrostatic limit~\cite{Basko2026}. In experiments, however, it is often unclear whether the observed cavity effects are electrostatic, i.e., due to images, static screening or gating, or reflect the dynamics of the cavity excitations (cavity-induced dynamical screening); for instance, the breakdown of the integer quantum Hall effect in split-ring cavities~\cite{Appugliese2022} has recently been attributed to electrostatics~\cite{AndolinaArXiv}, an interpretation that has been contested~\cite{CiutiComment2026}. Two questions are therefore central to the interpretation of experiments: under which conditions is the cavity-mediated interaction effectively static, as in the low-energy limit discussed above, and what controls the cavity-induced modifications when it is not? Answering these questions requires a framework that treats static and dynamical regimes, arbitrary cavity materials, and all light--matter couplings on the same footing.

Here, we develop such a framework and use it to answer both questions. We derive an effective action for a general condensed-matter system in the presence of any arrangement of arbitrarily shaped, dispersive, and lossy linear EM media, which we refer to as the cavity (e.g., a nanophotonic resonator, a planar substrate, or a Fabry--P\'erot cavity). Our strategy is based on macroscopic QED~\cite{Scheel2008,Buhmann2012DispersionForcesI}, which quantizes the EM field in the presence of such media. In macroscopic QED, the coupled excitations of the EM field and of the linearly polarizable matter are described by a continuum of bosonic modes, the \textit{medium-assisted} EM field, whose properties are fully determined by the classical dyadic Green tensor of the macroscopic Maxwell equations. This allows us to divide the matter into two systems. The \emph{macroscopic} system comprises the cavity material, together with any part of the condensed-matter system that we wish to treat through its linear response, and is absorbed into the medium-assisted field. The \emph{microscopic} system comprises the charges of the condensed-matter system that we treat explicitly as an interacting many-body system coupled to the medium-assisted field. We find that the cavity-mediated interaction between the charges of the microscopic system is a retarded current--current interaction, whose kernel is given in closed form by the Green tensor at imaginary frequencies.

The word ``retarded'' has different meanings in the two communities that this work aims to connect. In the theory of dispersion forces, ``retardation'' refers to the finite speed of light, and the nonretarded limit ($c\to\infty$) describes quasistatic near fields, as in the crossover from the London--van der Waals to the Casimir--Polder interaction~\cite{CasimirPolder1948,Buhmann2012DispersionForcesI}. In many-body theory, a ``retarded'' interaction is one that is not instantaneous in time and thus depends on frequency, as the phonon-mediated attraction between electrons in a metal. Throughout this work, we use the term in the latter sense. In particular, the cavity-mediated interaction in subwavelength cavities is quasistatic (nonretarded in the first sense), but remains retarded in the second sense, since the response of the cavity materials depends on frequency.

Our approach treats the linear light--matter coupling to all orders, keeps the frequency dependence of the interaction explicit through Matsubara frequencies, accounts for nonlocal and nonreciprocal optical environments~\cite{Buhmann2012,CarlosJ2024}, and is directly amenable to standard many-body techniques~\cite{NegeleOrland1988,AltlandSimons2010}, offering a toolbox for exploring different cavity-induced effects in condensed matter. In the subwavelength limit, and in the absence of inductive resonances of the cavity, the action recovers the density--density interaction used in Refs.~\cite{riolo2025polariton,Riolo2025,Basko2026}, which it places on a first-principles footing for arbitrary linear media, and it establishes the conditions for this reduction and the longitudinal and transverse couplings needed beyond it. Beyond unifying and extending existing theoretical descriptions, our framework allows us to identify the physical mechanism controlling the breakdown of the static picture and to establish when dynamical screening can qualitatively reverse cavity-induced equilibrium modifications.

We apply the framework to a two-dimensional electron gas (2DEG) above different planar substrates, which act as open cavities, and compute within the random-phase approximation (RPA) the cavity-induced corrections to the ground-state energy and to the compressibility, an experimentally accessible quantity. We find that the cavity-mediated interaction is effectively static only when the characteristic frequencies of the cavity excitations lie well above those of the collective excitations of the matter. The self-screening of the electron gas makes the 2D plasmon, rather than the Fermi energy or the particle--hole continuum, the matter energy scale that controls the validity of the static picture. Lowest-order perturbation theory in the light--matter coupling, which neglects self-screening, overestimates the cavity-induced corrections, increasingly so with the distance to the cavity.

In the opposite regime, when the cavity excitations lie at or below this plasmon energy, the static dielectric description does not apply. The cavity-induced corrections can then change sign, and are controlled by the ratio of the characteristic frequencies of the cavity and of the 2D plasmon. This crossover is nonresonant: there is no enhancement when both frequencies coincide. For realistic polar substrates, with permittivities based on infrared measurements, the static picture holds for hBN, whose optical phonons lie far above the excitation energies of the 2DEG, but overestimates the corrections by up to about $70\%$ for Bi$_2$Se$_3$ and predicts the wrong sign for the hybrid perovskite MAPbI$_3$. In the latter case, the dynamical correction changes sign as a function of the electron density, which shifts the 2D plasmon across the frequency at which the cavity-mediated interaction turns from attractive to repulsive. Since the density of a 2DEG can be tuned by gating, such a sign change could serve as an experimental signature of the dynamical character of the cavity-mediated interaction.

The article is organized as follows. In Sec.~\ref{sec:2}, we present the cavity-mediated effective action for a general condensed-matter system in an arbitrary linear EM environment and then specialize it to subwavelength cavities. In Sec.~\ref{sec:3}, we apply it to a homogeneous 2DEG close to a planar substrate and analyze, within the RPA, when the static picture fails. Section~\ref{sec:4} summarizes our conclusions. Technical details are collected in the appendices.


\section{\label{sec:2}Cavity-mediated effective action}

We start from the full light--matter Hamiltonian of a condensed-matter system embedded in a cavity. Integrating out the medium-assisted EM field in the path-integral representation of the partition function, we obtain our main technical result: an effective action that contains all cavity-mediated interactions between the charges of the microscopic system. We then specialize this action to subwavelength cavities, where the longitudinal sector of the EM field dominates.

\subsection{Full light--matter Hamiltonian}

We write the total light--matter Hamiltonian in the standard form
\begin{equation}\label{eq:total_H}
    \hat H = \hat H_0 + \hat V,
\end{equation}
which separates the free (noninteracting) part $\hat H_0$ from the interactions $\hat V$.
The free part,
\begin{equation}\label{eq:H0}
    \hat H_0 = \hat H_{\mathrm{q}} + \hat H_{\mathrm{ph}},
\end{equation}
contains the free Hamiltonians of the microscopic system, $\hat{H}_{\mathrm{q}}$, and of the medium-assisted EM field, $\hat{H}_{\mathrm{ph}}$. The microscopic system consists of the charges of the condensed-matter system that we treat explicitly, typically electrons and, possibly, nuclei or ions. $\hat H_{\mathrm{q}}$ contains their kinetic energy, together with any external, confining, or lattice potentials, and its precise form depends on the system under investigation. Since we are free to choose which charges are included in the microscopic system, we choose it to be globally neutral. All other matter, i.e., the cavity material and the parts of the condensed-matter system that are described through their linear response, is included in the medium-assisted field. In macroscopic QED~\cite{Scheel2008,Buhmann2012DispersionForcesI}, this field is described by bosonic operators $\hat{\vec{f}}(\vec{r},\omega)$, which annihilate a combined excitation of field and matter of frequency $\omega$ at position $\vec{r}$, and $\hat H_{\mathrm{ph}}=\int d^3r\int_0^\infty d\omega\,\hbar\omega\,\hat{\vec{f}}^\dagger(\vec{r},\omega)\cdot\hat{\vec{f}}(\vec{r},\omega)$. The EM field operators are linear in $\hat{\vec{f}}$ and $\hat{\vec{f}}^\dagger$, with coefficients determined by the classical dyadic Green tensor $\vec{G}(\vec{r},\vec{r}',\omega)$ (\autoref{app:mqed}). The Green tensor describes the electric field at $\vec{r}$ generated by a point dipole $\vec{d}$ oscillating at frequency $\omega$ at $\vec{r}'$ in the presence of all macroscopic media, $\vec{E}(\vec{r})=\mu_0\omega^2\vec{G}(\vec{r},\vec{r}',\omega)\cdot\vec{d}$. It is the only input that characterizes the cavity, and it can be obtained with standard classical electrodynamics methods for arbitrary geometries and materials.

In the minimal-coupling representation and the Coulomb gauge, the interaction $\hat{V}$ consists of the bare Coulomb interaction between the charges of the microscopic system and the linear and diamagnetic light--matter couplings:
\begin{equation}\label{eq:total_interaction}
    \hat V = \hat V_{\mathrm{q}} + \hat V_{\mathrm{linear}} + \hat V_{\mathrm{dia}}.
\end{equation}
The bare Coulomb interaction is
\begin{multline}\label{eq:bareCoulomb}
    \hat V_{\mathrm{q}} = \frac{1}{2}\int d^3r\int d^3r^{\prime}\ \frac{\hat{\rho}\left(\vec{r}\right)\hat{\rho}\left(\vec{r}^{\prime}\right)}{4\pi\varepsilon_0\left|\vec{r}-\vec{r}^{\prime}\right|}
    \\
    =\frac{1}{2\varepsilon_0}\int d^3r\,\big[\hat{\vec{P}}^{\parallel}(\vec{r})\big]^2,
\end{multline}
where $\hat\rho(\vec{r})=\sum_{i}q_i\,\delta(\vec{r}-\hat{\vec{r}}_i)$ is the charge-density operator of the microscopic system, $\hat{\vec{r}}_i$ is the position operator of the charge $i$, and $q_i$ its charge. In the last equality, we have written $\hat V_{\mathrm{q}}$ in terms of the longitudinal component of the polarization-density operator $\hat{\vec{P}}(\vec{r})$, defined by $\overrightarrow\nabla\cdot\hat{\vec{P}}=-\hat\rho$ for a globally neutral microscopic system (see \autoref{app:A}). Note that this form of the Coulomb interaction includes the self-interaction of each charge.

The linear light--matter coupling contains three contributions:
\begin{equation}\label{eq:linear_compact}
    \hat V_{\mathrm{linear}} = \hat V_{\mathrm{lon}} + \hat V_{\mathrm{para}} + \hat V_{\mathrm{spin}}
    =-\int d^3r\;\hat{\bJ}(\vec{r})\cdot\hat{\bF}(\vec{r}),
\end{equation}
which we have written compactly as the coupling of a generalized current $\hat{\bJ}=\big(\hat{\vec{P}}^{\parallel},\,\hat{\vec{j}}_{\mathrm{p}},\,\hat{\vec{j}}_{\mathrm{s}}\big)$ to a generalized field $\hat{\bF}=\big(\hat{\vec{E}}^{\parallel},\,\hat{\vec{A}}^{\perp},\,\hat{\vec{B}}\big)$.
The longitudinal term, $\hat V_{\mathrm{lon}}=\int d^3r\,\hat\rho\,\hat\phi=-\int d^3r\,\hat{\vec{P}}^\parallel\cdot\hat{\vec{E}}^\parallel$, describes the interaction of the microscopic charges with the scalar potential $\hat\phi$ of the medium-assisted field. In free space, the longitudinal electric field is completely determined by the charges and gives rise only to the instantaneous Coulomb interaction $\hat V_{\mathrm{q}}$. In the presence of macroscopic media, however, the longitudinal field generated by the polarization and charge fluctuations of the media is part of the medium-assisted field and is thus a dynamical degree of freedom. This coupling is omitted in descriptions that account for the cavity solely through modified transverse photon modes while leaving the Coulomb interaction unchanged. Retaining it allows us to capture the dynamical longitudinal response of the environment and the resulting retarded density--density interaction. The other two terms describe the coupling to the transverse components of the EM field: via the canonical momenta $\hat{\vec{p}}_i$ of the charges in the paramagnetic term, $\hat V_{\mathrm{para}}=-\sum_i\frac{q_i}{m_i}\hat{\vec{p}}_i\cdot\hat{\vec{A}}^\perp(\hat{\vec{r}}_i)$, and via their spins $\hat{\vec{s}}_i$ in the spin term, $\hat V_{\mathrm{spin}}=-\sum_i\frac{q_i}{m_i}\hat{\vec{s}}_i\cdot\hat{\vec{B}}(\hat{\vec{r}}_i)$, with $m_i$ the mass of charge $i$. Accordingly, we have introduced the momentum- and spin-current operators, $\hat{\vec{j}}_{\mathrm{p}}(\vec{r}) = \sum_i \frac{q_i}{m_i} \hat{\vec{p}}_i\,\delta(\vec{r}-\hat{\vec{r}}_i)$ and $\hat{\vec{j}}_{\mathrm{s}}(\vec{r}) = \sum_i \frac{q_i}{m_i} \hat{\vec{s}}_i\,\delta(\vec{r}-\hat{\vec{r}}_i)$ \footnote{In the Coulomb gauge, we have $\hat{\vec{p}}_i\cdot\hat{\vec{A}}^\perp=\hat{\vec{A}}^\perp\cdot\hat{\vec{p}}_i$, such that no ordering ambiguity arises.}. The expressions of the EM operators in terms of the bosonic operators of macroscopic QED are given in \autoref{app:mqed}, and the definition of $\hat{\vec{P}}(\vec{r})$ and its connection with $\hat{\rho}(\vec{r})$ are discussed in \autoref{app:A}.

Finally, the diamagnetic coupling displays the standard quadratic dependence on the vector potential:
\begin{align}\label{eq:quadraticcoupling}
    \hat V_{\mathrm{dia}} = \int d^3r\;\hat n_{\mathrm{d}}(\vec{r})\left[\hat{\vec{A}}^{\perp}\left(\vec{r}\right)\right]^2,
\end{align}
with diamagnetic density $\hat n_{\mathrm{d}}(\vec{r})\equiv\sum_i\frac{q_i^2}{2m_i}\delta(\vec{r}-\hat{\vec{r}}_i)$.

\subsection{General effective action}

We are interested in the equilibrium properties of the microscopic system, and in particular in its ground state. These are encoded in the partition function $Z=\mathrm{Tr}\,e^{-\beta\hat H}$ at inverse temperature $\beta=1/k_BT$, with $T\to0$ for the ground state. We represent $Z$ as an imaginary-time path integral, using bosonic coherent states for the medium-assisted EM field and any suitable path-integral representation for the microscopic system (e.g., Grassmann fields for electrons)~\cite{NegeleOrland1988,AltlandSimons2010}. Integrating out (i.e., tracing over) the medium-assisted field gives
\begin{equation}\label{eq:partition}
    Z = Z_{\mathrm{ph}}\int\mathcal{D}[\mathrm{matter}]\;e^{-S_{\mathrm{eff}}/\hbar},
\end{equation}
where $Z_{\mathrm{ph}}$ is the partition function of the free medium-assisted field and the effective action of the microscopic system reads
\begin{equation}\label{eq:Seff_general}
    S_{\mathrm{eff}} = S_{\mathrm{q}} + S_{\mathrm{q}}^{\mathrm{int}} + S_{\mathrm{cav}}^{\mathrm{int}}.
\end{equation}
Here, $S_{\mathrm{q}}$ is the action of the free microscopic system, $S_{\mathrm{q}}^{\mathrm{int}}=\int_0^{\hbar\beta}d\tau\,V_{\mathrm{q}}(\tau)$ is the instantaneous bare Coulomb action, and $S_{\mathrm{cav}}^{\mathrm{int}}$ is the cavity-mediated interaction generated by the trace over the field. It contains the contributions of the linear and diamagnetic couplings, which we discuss in turn.

\emph{Linear light--matter coupling.} We first consider the contribution of the linear coupling and discuss the diamagnetic term below. The EM field enters quadratically through $\hat H_{\mathrm{ph}}$ and linearly through $\hat V_{\mathrm{linear}}$, \autoref{eq:linear_compact}. The field integral is therefore Gaussian and can be evaluated exactly (\autoref{app:B-2}), yielding $S_{\mathrm{cav}}^{\mathrm{int}}=-(2\hbar\beta)^{-1}\sum_m\bJ_{-m}\cdot\cW_m\cdot\bJ_m$, where $\bJ_m\equiv\bJ(\vec{r},i\nu_m)=\int_0^{\hbar\beta}d\tau\,e^{i\nu_m\tau}\bJ(\vec{r},\tau)$ are the Matsubara components of the generalized current, with bosonic Matsubara frequencies $\nu_m=2\pi m/\hbar\beta$, and we use the compact notation $\bJ_{-m}\cdot\cW_m\cdot\bJ_m\equiv\int d^3r\int d^3r'\,\bJ(\vec{r},-i\nu_m)\cdot\cW(\vec{r},\vec{r}';i\nu_m)\cdot\bJ(\vec{r}',i\nu_m)$, where the dot also implies the sum over the components of $\bJ$.

This interaction has the current--current structure found for interacting charges in free-space QED~\cite{Breit1929}, but it is \emph{retarded}: in imaginary time, $(\hbar\beta)^{-1}\sum_{m}\bJ_{-m}\cdot\cW_m\cdot\bJ_m=\int_0^{\hbar\beta} d\tau\int_0^{\hbar\beta} d\tau'\,\bJ(\tau)\cdot\cW(\tau-\tau')\cdot\bJ(\tau')$, so that it couples the generalized currents at different imaginary times through the kernel
\begin{equation}\label{eq:kernel}
    \cW = \begin{pmatrix}
        \cW_{L} & \cW_{LT}^{p} & \cW_{LT}^{s}
        \\
        \cW_{TL}^{p} & \cW_{T}^{p} & \cW_{T}^{ps}
        \\
        \cW_{TL}^{s} & \cW_{T}^{sp} & \cW_{T}^{s}
    \end{pmatrix},
\end{equation}
whose entries are labeled by the longitudinal $(L)$, transverse $(T)$ or mixed $(LT/TL)$ polarization of the EM field, and by the currents they couple: no superscript for $\hat{\vec{P}}^{\parallel}$, $p$ for $\hat{\vec{j}}_{\mathrm{p}}$ and $s$ for $\hat{\vec{j}}_{\mathrm{s}}$. As shown in \autoref{app:B-2}, every block is the Matsubara transform of the imaginary-time-ordered correlation function of the corresponding components of the free medium-assisted field, divided by $\hbar$. In many-body language, $\cW$ is thus the free photon propagator of the cavity, which includes the response of all macroscopic media. By the fluctuation--dissipation theorem, these correlation functions are determined by the Green tensor. They can be expressed in closed form through the Green tensor evaluated at positive imaginary frequencies (\autoref{app:B-3}), which is real (see below), so that all kernels are real. As an illustration, for reciprocal optical environments, the purely longitudinal block reads (see \autoref{app:B-3} for the generalization to nonreciprocal media)
\begin{equation}\label{eq:W_L_closed}
    \cW_L(\vec{r},\vec{r}';i\nu)=\frac{1}{\varepsilon_0}\left[\boldsymbol{\delta}^{\parallel}(\vec{r}-\vec{r}')-\frac{\nu^2}{c^2}\,{}^{\parallel}\vec{G}^{\parallel}(\vec{r},\vec{r}';i|\nu|)\right],
\end{equation}
where ${}^{\parallel}\vec{G}^{\parallel}$ denotes the projection of $\vec{G}$ onto its longitudinal part with respect to both position arguments, and $\boldsymbol{\delta}^{\parallel}$ is the longitudinal delta function~\cite{CohenTannoudji1997}.

\emph{Cancellation of the bare Coulomb interaction.} The first term of \autoref{eq:W_L_closed} is independent of $\nu$. It originates from the transparency of any material at high frequencies, $\lim_{|\omega|\to\infty}\omega^2\vec{G}(\vec{r},\vec{r}',\omega)=-c^2\boldsymbol{\delta}(\vec{r}-\vec{r}')$~\cite{CarlosJ2024}. In imaginary time, this frequency-independent term becomes proportional to $\delta(\tau-\tau')$, i.e., instantaneous, and its contribution to $S_{\mathrm{cav}}^{\mathrm{int}}$ is $-(1/2\varepsilon_0)\int d\tau\int d^3r\,[\vec{P}^\parallel(\vec{r},\tau)]^2=-S_{\mathrm{q}}^{\mathrm{int}}$ [see \autoref{eq:bareCoulomb}]. The bare Coulomb action is therefore canceled \emph{exactly} for any cavity, and the effective action with linear coupling becomes
\begin{equation}\label{eq:Seff_linear_cancel}
    S_{\mathrm{eff}}^{\mathrm{lin}}=S_{\mathrm{q}}
    -\frac{1}{2\hbar\beta}\sum_m\bJ_{-m}\cdot\bar{\cW}_m\cdot\bJ_m,
\end{equation}
where $\bar{\cW}$ is obtained from $\cW$ by dropping the instantaneous term, i.e., $\bar{\cW}_L=-\nu^2\,{}^\parallel\vec{G}^\parallel/(\varepsilon_0c^2)$, while all other blocks are unchanged. The microscopic charges thus interact exclusively through the medium-assisted field. The Coulomb interaction is not lost, however: as we show explicitly in Sec.~\ref{sec:2C}, it is contained in $\bar{\cW}_L$, which, in a homogeneous medium, reduces to the Coulomb interaction dynamically screened by the medium.

\emph{Diamagnetic contribution.} The diamagnetic coupling, \autoref{eq:quadraticcoupling}, is treated in \autoref{app:B-dia}. Normal ordering it with respect to the field operators produces a vacuum contribution, a one-body term proportional to the vacuum fluctuations of the vector potential that renormalizes the energy of the individual charges. The remaining normal-ordered term is linearized with a Hubbard--Stratonovich transformation within a mean-density approximation. It dresses the blocks of the kernel that involve the transverse field and adds a contribution to the free energy of the field. The cancellation of the bare Coulomb interaction is not affected. Since the diamagnetic terms involve only the transverse field, and are negligible together with it in the subwavelength regime of interest here (Sec.~\ref{sec:2C}), we keep only the linear terms in the main text; the physical picture is unchanged.

Equation~\eqref{eq:Seff_linear_cancel}, together with its diamagnetic extension, \autoref{eq:full_cavity_interaction}, is our first main result. Before specializing it to subwavelength cavities, we discuss its physical content.

\emph{Nonresonant and dynamical nature of the interaction.} In imaginary time, every block of the kernel is a superposition of propagators $e^{-\omega|\tau-\tau'|}$, weighted by the spectral density of the medium-assisted field (\autoref{app:B-2}). An EM excitation of frequency $\omega$ thus mediates an interaction of duration $\sim1/\omega$ in imaginary time. Meanwhile, the currents of the microscopic system evolve under the full matter action, and their correlations decay as $e^{-\delta E_\alpha\tau/\hbar}$, with $\delta E_\alpha$ the excitation energies of matter. The convolution of both produces energy denominators $1/(\hbar\omega+\delta E_\alpha)$, which decrease monotonically with $\omega$. The interaction is therefore nonresonant. Equivalently, in the Matsubara representation, the nonresonant character is reflected in the fact that the kernel depends on the Green tensor only at imaginary frequencies. By the Schwarz reflection principle, $\vec{G}(\vec{r},\vec{r}',-\omega^*)=\vec{G}^*(\vec{r},\vec{r}',\omega)$, which follows from the reality of the fields in the time domain, $\vec{G}(i\nu)$ is real for $\nu>0$. Moreover, causality allows the kernel to be written as an integral over the spectral density of the medium-assisted field, $\propto\mathrm{Im}\,\vec{G}(\omega)$ for reciprocal media, with the smooth weight $\omega/(\omega^2+\nu^2)$ [\autoref{eq:W_spectral}]. Analogously, response functions such as the permittivity, $\varepsilon(i\nu)=1+\frac{2}{\pi}\int_0^\infty d\omega\,\omega\,\mathrm{Im}\,\varepsilon(\omega)/(\omega^2+\nu^2)$, are real and decrease monotonically with $\nu$. In contrast to the spectral density at real frequencies, they do not display sharp peaks at the cavity resonances~\cite{kotov2025casimir}: every cavity excitation contributes, weighted by its spectral weight, and far-detuned excitations can contribute as much as resonant ones. This is the same mechanism that underlies the Lifshitz theory of dispersion forces~\cite{Lifshitz1956,Buhmann2012DispersionForcesI}.

\emph{Adiabatic limit and static interaction.} Suppose that the spectral weight of the medium-assisted field relevant for the microscopic system lies at frequencies much larger than the matter excitation frequencies, $\hbar\omega\gg\delta E_\alpha$. The kernel then decays in imaginary time much faster than the currents evolve, and it can be replaced by $\cW(\vec{r},\vec{r}';\tau-\tau')\simeq\delta(\tau-\tau')\,\cW(\vec{r},\vec{r}';i\nu=0)$, i.e., only its zero-frequency component is retained. The cavity-mediated term then becomes local in imaginary time, $-\frac12\int d\tau\int d^3r\int d^3r'\,\bJ(\vec{r},\tau)\cdot\bar{\cW}(\vec{r},\vec{r}';0)\cdot\bJ(\vec{r}',\tau)$, which corresponds to an instantaneous interaction that can be represented by a Hamiltonian. Since $\bar{\cW}(0)$ is determined by the static limit of the Green tensor, e.g., $\bar{\cW}_L(0)=-[\omega^2\,{}^\parallel\vec{G}^\parallel]_{\omega=0}/(\varepsilon_0c^2)$ for reciprocal media, this limit recovers the purely electrostatic and magnetostatic cavity-mediated interactions of Refs.~\cite{Pantazopoulos2024,CarlosJ2024} (see also Refs.~\cite{DeBernardis2018,Andolina2024}). In the action formalism, this adiabatic limit thus follows directly from the separation of time scales, by setting the frequency argument of the kernel to zero. The same reduction to the zero Matsubara frequency of the kernel appears in the path-integral treatment of Ref.~\cite{RomanRoche2022}, where it follows from the large-$N$ limit: for a number of cavity modes that does not grow with the number $N$ of particles, the photon paths become constant in imaginary time, the effective action becomes local, and an exact effective Hamiltonian emerges. For the continuum of modes supported by a macroscopic material, this condition is not met, and the locality of the action must instead be justified by the separation of time scales between the cavity and the matter excitations. The nonzero Matsubara components of the kernel, which both arguments discard, are what allows our framework to describe configurations in which the excitation energies of matter are comparable to or exceed those of the relevant cavity excitations, and thus to assess when the static picture fails.

\emph{Comparison to energy-dependent effective Hamiltonians.} Cavity-mediated interactions can also be described by energy-dependent effective Hamiltonians, obtained by projecting the full Hamiltonian onto the subspace without photons~\cite{Fano1961,Feshbach1964,Andolina2024}. Both approaches coincide at lowest order in the light--matter coupling, but, in contrast to the effective action, the effective Hamiltonian cannot be extended beyond this order in a size-extensive way (\autoref{app:E}).

\emph{Interpretation and other representations.} Our approach starts from a consistent quantization of the EM field in arbitrary linear media, without any normal-mode expansion, and treats longitudinal and transverse degrees of freedom on the same footing. The minimal-coupling representation allows a familiar interpretation of the different cavity-induced interactions in terms of charges and currents: $\cW_L$ mediates a density--density interaction, as we show in Sec.~\ref{sec:2C}; $\cW_T^{p}$ and $\cW_T^{s}$ mediate current--current and spin--spin interactions; and $\cW_{T}^{ps}$ and $\cW_{T}^{sp}$ induce spin--orbit couplings. An equivalent effective action can be derived in the multipolar-coupling representation (\autoref{app:C}), which is better suited to systems described by electric and magnetic multipole moments, such as atoms and molecules. For such systems, the multipolar representation underlies the computation of Casimir--Polder potentials in arbitrary EM environments~\cite{CasimirPolder1948,Galego2019}; our formalism allows an analogous computation for condensed-matter systems, including the many-body correlations of the matter. Finally, the effective action could also be constructed from the Weyl-gauge (temporal-gauge, $\phi=0$) version of the total light--matter Hamiltonian in \autoref{eq:total_H}~\cite{Jackson2002}. This gauge is commonly used in condensed-matter physics. We note, however, that in the presence of a material environment the Weyl-gauge Hamiltonian acquires an additional term compared to its standard version in free space, which describes cavity-mediated static density--density interactions~\cite{Fernandezpradilla2025}.

\subsection{\label{sec:2C}Effective action for subwavelength cavities}

Equation~\ref{eq:Seff_general} describes a condensed-matter system in an arbitrary cavity-engineered EM vacuum. It contains the full information on both the medium-assisted EM field and the charge distribution of the microscopic system, including all transverse and longitudinal contributions of the field [see \autoref{eq:kernel}]. Transverse fields dominate in the far field, where the finite speed of light matters (the retarded regime of dispersion forces), whereas longitudinal fields dominate in the quasistatic near field~\cite{Buhmann2012DispersionForcesI}. Our theory covers both limits, which are reached by tuning the length scale to which the EM field is confined. The far-field limit applies when the confinement volume $V$ is comparable to or larger than the cubed free-space wavelength, $V\gtrsim\lambda_0^3$, as in standard Fabry--P\'erot cavities, while the near-field limit applies for subwavelength confinement, $V\ll\lambda_0^3$, which requires structures that beat the diffraction limit, such as nanophotonic cavities~\cite{GonzalezTudela2024}.

Since the light--matter coupling strength scales as $\sqrt{N/V}$, with $N$ the number of charges, subwavelength cavities are an ideal platform for strong light--matter coupling. Ultrastrong coupling has indeed been reported in such structures~\cite{Scalari2012,Maissen2014}, and they are used in most experiments on cavity-induced ground-state modifications in solid-state systems~\cite{Appugliese2022,Enkner2024,Enkner2025,Graziotto2026,Wang2026,zhang2026cavity}. We therefore specialize the general effective action to this regime.

Let $d$ be the characteristic length of the problem (e.g., the distance between the sample and the cavity, or the inverse wavevector of the cavity field) and $\nu$ the characteristic frequency. The subwavelength regime is defined by $\sqrt{\varepsilon}\,\nu d/c\ll1$, with $c$ the speed of light in vacuum and $\varepsilon$ the relative permittivity of the medium that hosts the charges, i.e., $d$ is much smaller than the reduced wavelength $\lambdabar_\nu/\sqrt{\varepsilon}$ in this medium, with $\lambdabar_\nu=c/\nu$. In this regime, all contributions of transverse character, i.e., the transverse and mixed blocks of \autoref{eq:kernel}, are suppressed with respect to the longitudinal one by a factor of order $\varepsilon(\nu d/c)^2$, as the magnetic (Breit) interaction between moving charges is suppressed with respect to their Coulomb interaction~\cite{Breit1929}; the spin blocks are suppressed analogously, by $\varepsilon(g\lambdabar_C/4d)^2$, with $\lambdabar_C$ the reduced Compton wavelength and $g$ the spin $g$ factor (see \autoref{app:B-3} for details). For the 2DEG studied in Sec.~\ref{sec:3}, $\varepsilon(\nu d/c)^2\lesssim3\times10^{-5}$ at $z_0=15$~nm and $\sim10^{-3}$ at $z_0=100$~nm, and the spin factor is of order $10^{-11}$.

Only the purely longitudinal sector thus survives, and, using \autoref{eq:Seff_linear_cancel}, the effective action becomes
\begin{equation}\label{eq:H_sub_1}
    S_{\mathrm{eff}}^{\mathrm{sub}} = S_{\mathrm{q}}
    -\frac{1}{2\hbar\beta}\sum_m\vec{P}^{\parallel}_{-m}\cdot\bar{\cW}_{L,m}\cdot\vec{P}^{\parallel}_{m},
\end{equation}
where the bare Coulomb action has already been canceled by the instantaneous part of $\cW_L$.

\emph{Density--density interaction.} For any passive medium, the longitudinal Green tensor can be expressed exactly through a scalar function, $\frac{\omega^2}{c^2}\,{}^\parallel\vec{G}^\parallel(\vec{r},\vec{r}',\omega)=-\overrightarrow\nabla\otimes\overrightarrow\nabla'\mathrm{g}_L(\vec{r},\vec{r}',\omega)$ (\autoref{app:B-4}). In general, $\mathrm{g}_L$ differs from the fully quasistatic Green function $\mathrm{g}$ of the frequency-dependent Poisson equation, $\overrightarrow\nabla\cdot[\boldsymbol{\varepsilon}(\vec{r},\omega)\overrightarrow\nabla\mathrm{g}(\vec{r},\vec{r}',\omega)]=-\delta(\vec{r}-\vec{r}')$ for a local medium [see \autoref{eq:Poisson_general} for the general case], which describes the electrostatics of the dispersive cavity:
\begin{equation}\label{eq:gL_split}
    \mathrm{g}_L=\mathrm{g}+\delta\mathrm{g}.
\end{equation}
The correction $\delta\mathrm{g}$ is inductive in origin (in magnetoelectric media, it also contains magnetoelectric contributions, one of which, unlike the inductive one, survives in the static limit) and is negligible in the subwavelength regime, $\mathrm{g}_L\simeq\mathrm{g}$, unless the cavity supports inductive resonances, such as the LC resonance of split-ring resonators~\cite{Scalari2012,Maissen2014,Appugliese2022,Enkner2025,Graziotto2026}; see \autoref{app:B-4} for a detailed discussion. In particular, $\mathrm{g}_L\simeq\mathrm{g}$ for the planar substrates of Sec.~\ref{sec:3}. For reciprocal media, $\bar{\cW}_L(\vec{r},\vec{r}';i\nu)=-\varepsilon_0^{-1}\overrightarrow\nabla\otimes\overrightarrow\nabla'\mathrm{g}_L(\vec{r},\vec{r}';i\abs{\nu})$; an analogous expression for nonreciprocal media is given in \autoref{app:B-4}. Integrating twice by parts and using $\overrightarrow\nabla\cdot\vec{P}^{\parallel}=-\rho$, the action takes the transparent form
\begin{equation}\label{eq:H_sub_2}
    S_{\mathrm{eff}}^{\mathrm{sub}} = S_{\mathrm{q}} + S_{L}^{(0)} + S_{L}^{(s)},
\end{equation}
where we have split the longitudinal scalar function into its bulk and scattering parts, $\mathrm{g}_L=\mathrm{g}^{(0)}+\mathrm{g}_L^{(s)}$, with $\mathrm{g}_L^{(s)}=\mathrm{g}^{(s)}+\delta\mathrm{g}$. The bulk part is the Green function of the infinitely extended homogeneous medium that hosts the microscopic system, for which $\delta\mathrm{g}=0$ if it is isotropic, and the scattering part describes the reflections at the boundaries of the cavity. The corresponding bulk $(\zeta=0)$ and scattering $(\zeta=s)$ density--density interactions read
\begin{equation}\label{eq:SL_zeta}
    S_{L}^{(\zeta)} = \frac{1}{2\varepsilon_0\hbar\beta}\sum_m \rho_{-m}\,\mathrm{g}^{(\zeta)}_{L,m}\rho_{m},
\end{equation}
with $\mathrm{g}_L^{(0)}\equiv\mathrm{g}^{(0)}$ and the compact notation $\rho_{-m}\,\mathrm{g}^{(\zeta)}_{L,m}\rho_{m}\equiv\int d^3r\int d^3r'\,\rho(\vec r,-i\nu_m)\,\mathrm{g}_L^{(\zeta)}(\vec r, \vec r'; i\abs{\nu_m})\,\rho(\vec r',i\nu_m)$, analogous to the one used in \autoref{eq:Seff_linear_cancel}. The scattering kernel admits the spectral representation
\begin{equation}\label{eq:kernel_VL_s_2}
    \mathrm{g}_L^{(s)}(\vec{r},\vec{r}';i\abs{\nu}) = \frac{1}{\pi} \int_{-\infty}^{\infty}d\omega\,\frac{\Im \mathrm{g}_L^{(s)}\left(\vec{r},\vec{r}^{\prime},\omega\right)}{\omega-i\nu},
\end{equation}
which makes explicit that every excitation supported by the cavity contributes to the interaction, weighted by the loss function $\Im\,\mathrm{g}_L^{(s)}$. The bulk kernel $\mathrm{g}^{(0)}(\vec{r},\vec{r}';i|\nu|)$ admits the same representation in terms of $\Im\,\mathrm{g}^{(0)}$, complemented by its frequency-independent high-frequency limit, the vacuum Coulomb kernel $\mathrm{g}_{\infty}^{(0)}(\vec r, \vec r')=1/(4\pi\abs{\vec r - \vec r'})$.

Equation~\ref{eq:H_sub_2} has a straightforward interpretation. $S_{\mathrm{q}}$ describes the free microscopic system. $S_L^{(0)}$ is the Coulomb interaction between its charges, dynamically screened by the host medium: it reduces to the Coulomb interaction screened by the static bulk permittivity for $\nu\to0$, and to the vacuum Coulomb interaction for $\nu\to\infty$. This interaction, usually taken as the starting point of many-body calculations, emerges here naturally, and it is relevant, e.g., for polar host materials, whose optical phonons dynamically screen the Coulomb interaction. Finally, $S_L^{(s)}$ is the cavity-mediated interaction: a retarded density--density interaction mediated by the reflections at the cavity boundaries, whose frequency dependence is inherited from that of the scalar function $\mathrm{g}_L^{(s)}$. In the static limit, where $\delta\mathrm{g}$ vanishes in the absence of magnetoelectric response, it reduces to the familiar interaction of each charge with the image charges of all charges, including itself, screened by the static permittivities.

For reciprocal media and $\mathrm{g}_L\simeq\mathrm{g}$, the retarded density--density interaction of \autoref{eq:H_sub_2} coincides with the kernel used by Riolo \emph{et al.}~\cite{Riolo2025} (see also Refs.~\cite{riolo2025polariton,Andolina2026}). Our derivation places this kernel on a first-principles footing for arbitrary linear media: it follows exactly from integrating out the medium-assisted field of macroscopic QED, without a lossless intermediate step; it makes explicit the cancellation of the bare Coulomb interaction, so that no instantaneous interaction is double counted; it identifies the transverse, diamagnetic, inductive and magnetoelectric corrections and the conditions under which they can be neglected; and it holds for nonlocal, nonreciprocal and magnetoelectric media (see \autoref{app:B-3} and \autoref{app:B-4}). In the next section, we use it to study the ground state of a 2DEG and to determine when the static picture fails.


\section{\label{sec:3}Application: Homogeneous two-dimensional electron gas}

\begin{figure}[t]
    \centering
    \includegraphics[width=\linewidth]{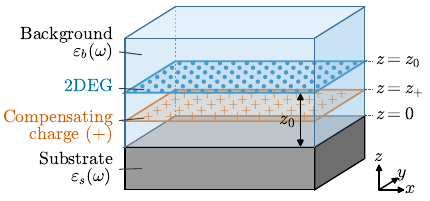}
    \caption{Sketch of the photonic platform. A background material of permittivity $\varepsilon_b(\omega)$ (light blue) hosts a 2DEG at a distance $z_0$ above a planar substrate of permittivity $\varepsilon_s(\omega)$, which acts as an open cavity. Blue dots represent the electrons of the 2DEG and the orange layer the compensating positive charge.}
    \label{fig:2layers}
\end{figure}

In this section, we apply the effective action for subwavelength cavities to a homogeneous 2DEG located above a translationally invariant planar substrate, which acts as an open cavity. Within the RPA, we compute the cavity-induced corrections to two properties of the 2DEG: the ground-state energy and the compressibility. By varying the excitation energies of the substrate, we determine when a purely static description of the cavity-mediated interaction holds and which excitation of the 2DEG controls its failure.

\subsection{Model}

We consider a semiconductor quantum-well heterostructure hosting a 2DEG at a distance $z_0$ above a translationally invariant (and reciprocal) planar substrate, as depicted in \autoref{fig:2layers}. A typical example is a GaAs/$\mathrm{Al}_x\mathrm{Ga}_{1-x}\mathrm{As}$ heterostructure, in which the electrons are confined in the quantum well formed at the GaAs/$\mathrm{Al}_x\mathrm{Ga}_{1-x}\mathrm{As}$ interface. The charge of the electrons is compensated by an equal positive charge. In doped heterostructures, this charge is provided by the ionized donors that release the electrons. To preserve the mobility, the donors are usually placed in the barrier, separated from the 2DEG by an undoped spacer layer (modulation doping)~\cite{Dingle1978,Stormer1979}. A gate is not required in this case, but it is often added to tune the electron density. In undoped heterostructures, the electrons are induced by a gate through the field effect, and the compensating charge sits on the gate electrode~\cite{Kane1993,Mak2013}. In the language of our formalism, the condensed-matter system consists of the mobile electrons that form the 2DEG, the compensating positive charge, and all other charges of the heterostructure, which we refer to as background matter. The background matter enters in two ways: (1) its lattice potential renormalizes the bare mass of the mobile electrons, and (2) its EM response is described macroscopically by a dielectric permittivity and thus contributes to the medium-assisted EM field. Since the EM responses of the materials that form the heterostructure are similar for small $x$, the background matter can be described approximately by a spatially uniform permittivity~\cite{Hale2026}. The microscopic system therefore consists only of the mobile electrons and the compensating positive charge. As we show below, the position of the latter does not affect the cavity-induced corrections, so that our model applies to both doped and undoped heterostructures. Other 2D electron systems, e.g., in van der Waals heterostructures, can be described in the same way with the appropriate background permittivity.

As shown in \autoref{fig:2layers}, the mobile electrons are confined around the plane $z=z_0$. Assuming that they move freely in the two lateral directions, their single-particle eigenfunctions and eigenenergies are $\psi_{\vec{k}_{\parallel},n}(\vec{r})=1/\sqrt{A}\,e^{i\vec{k}_{\parallel}\cdot\vec{r}_{\parallel}}\varphi_{n}(z)$ and $E_{\vec{k}_{\parallel},n}=E_n^z+\hbar^2k_{\parallel}^2/2m^{*}$, respectively, with $A$ the area of the system and $m^{*}$ the effective mass. The particular form of $\varphi_{n}(z)$ and $E_n^z$ depends on the shape of the quantum well. We treat the compensating charge as a uniform positive charge distribution. The charge density of the microscopic system can then be written as
\begin{equation}\label{eq:density_2deg}
    \rho(\vec{r}) = -e\,n_{\mathrm{el}}(\vec{r})+e\,n_{\mathrm{el}}\varphi_{+}(z),
\end{equation}
where the last term accounts for the compensating positive charge. Here, $\rho(\vec{r})$ is the charge-density field, $e$ is the elementary charge, $n_{\mathrm{el}}(\vec{r})$ is the electron-density field, $n_{\mathrm{el}}$ without argument is its average areal density, and $\varphi_{+}(z)$ describes the out-of-plane distribution of the compensating charge. The electron-density field is $n_{\mathrm{el}}(\vec{r}) = A^{-1}\sum_{\vec{q}_{\parallel}}e^{i\vec{q}_{\parallel}\cdot\vec{r}_{\parallel}}n_{\vec{q}_{\parallel}}(z)$, with $n_{\vec{q}_{\parallel}}(z)=\sum_{\vec{k}_{\parallel},n,n',\sigma}\varphi_n^{*}(z)\varphi_{n'}(z)\bar{c}_{\vec{k}_{\parallel},n,\sigma}c_{\vec{k}_{\parallel}+\vec{q}_{\parallel},n',\sigma}$, where $\bar c$ and $c$ are the Grassmann fields associated with the electronic creation and annihilation operators.

A strictly two-dimensional electron gas requires $E_2^z-E_1^z\gg E_F$, with $E_F$ the Fermi energy. In this limit, the electrons remain in the lowest subband, and we omit the subband index, $c_{\vec{k}_{\parallel},1,\sigma}\equiv c_{\vec{k}_{\parallel},\sigma}$. The out-of-plane distribution $\abs{\varphi_1(z)}^2\equiv\abs{\varphi_{\mathrm{el}}(z)}^2$ still has a finite width around $z=z_0$, but we consider an ideally confined 2DEG with $\abs{\varphi_{\mathrm{el}}(z)}^2=\delta(z-z_0)$. For the compensating charge, we likewise assume a single sheet, $\varphi_{+}(z)=\delta(z-z_{+})$, located at the donor layer in doped heterostructures and at the gate in undoped ones.

The substrate models considered here have no magnetoelectric response, so that $\delta\mathrm{g}$ in \autoref{eq:gL_split} is purely inductive, and a planar substrate has no inductive resonance: $\delta\mathrm{g}$ is negligible (\autoref{app:B-4}). We therefore use $\mathrm{g}_L\simeq\mathrm{g}$. Owing to the in-plane translational invariance of the substrate, it is convenient to write the scalar Green function, $\mathrm{g}(\vec{r}_{\parallel},\vec{r}'_{\parallel},z,z',\omega)=\mathrm{g}(\vec{r}_{\parallel}-\vec{r}'_{\parallel},z,z',\omega)$, in terms of its in-plane Fourier transform $\tilde{\mathrm{g}}\left(\vec{q}_{\parallel},z,z',\omega\right)$. Solving the frequency-dependent Poisson equation, \autoref{eq:Poisson_general}, with the standard boundary conditions at the planar interface, i.e., with the method of images in Fourier space~\cite{Jackson1999}, for $z,z'>0$, we find
\begin{multline}\label{eq:scalar_green_function}
\tilde{\mathrm{g}}(\mathbf q_{\parallel},z,z',\omega)
=\frac{1}{2\varepsilon_b(\omega)q_{\parallel}}
\biggl[
e^{-q_{\parallel}|z-z'|}
\\
+
R(\mathbf q_{\parallel},\omega)e^{-q_{\parallel}(z+z')}
\biggr],
\end{multline}
where the bulk and scattering contributions are $\tilde{\mathrm{g}}^{(0)}(q_{\parallel},z-z',\omega)=\frac{1}{2\varepsilon_b(\omega)q_{\parallel}}e^{-q_{\parallel}|z-z'|}$ and $\tilde{\mathrm{g}}^{(s)}(\mathbf q_{\parallel},z,z',\omega)=\frac{1}{2\varepsilon_b(\omega)q_{\parallel}}R(\mathbf q_{\parallel},\omega)e^{-q_{\parallel}(z+z')}$, respectively. The reflection coefficient $R(\mathbf q_{\parallel},\omega)$ describes the reflection of the quasistatic field at the substrate, and its form depends on the substrate permittivity. When the latter is invariant under in-plane rotations, $R$ depends only on $q_{\parallel}=\abs{\vec{q}_{\parallel}}$. The Matsubara kernels entering the effective action follow from the analytic continuation $\omega\to i|\nu|$, under which all permittivities, and hence $\tilde{\mathrm{g}}$, become real.

Introducing \autoref{eq:density_2deg} and the above considerations into \autoref{eq:H_sub_2}, the effective action of the 2DEG reads
\begin{equation}\label{eq:H2DEG_sub}
    S_{\mathrm{2DEG}}^{\mathrm{sub}} = S_{\mathrm{2DEG}} + S_{L}^{(0)} + S_{L}^{(s)}.
\end{equation}
The free 2DEG action has the usual quadratic and diagonal form in terms of the Matsubara components of the Grassmann fields~\cite{NegeleOrland1988,AltlandSimons2010}
\begin{equation}\label{eq:S2DEG}
    S_{\mathrm{2DEG}} = \frac{1}{\hbar\beta}\sum_{l,\vec{k}_{\parallel},\sigma}(-i\hbar\omega_l+\xi_{\vec{k}_{\parallel}})\,\bar c_{\vec{k}_{\parallel}\sigma}(i\omega_l)c_{\vec{k}_{\parallel}\sigma}(i\omega_l),
\end{equation}
where $\omega_l=(2l+1)\pi/\hbar\beta$ are fermionic Matsubara frequencies and $\xi_{\vec{k}_{\parallel}}=\hbar^2k_{\parallel}^2/2m^{*}-\mu$ is the single-electron energy, measured from the bottom $E_1^z$ of the lowest subband, relative to the chemical potential $\mu$. The bulk and scattering interactions take the form in \autoref{eq:SL_zeta}:
\begin{multline}\label{eq:VL_0_2deg}
    S_{L}^{(0)}+S_L^{(s)} = \frac{1}{2A\hbar\beta}\sum_{\vec{q}_{\parallel}\neq\vec{0}}\sum_{m}n_{\vec{q}_{\parallel},-m}
    \\
    \times\Big[U_0(q_{\parallel},i\nu_m)+U_s(q_{\parallel},i\nu_m)\Big]n_{-\vec{q}_{\parallel},m},
\end{multline}
where $n_{\vec{q}_{\parallel},m}=\int_0^{\hbar\beta}d\tau\,e^{i\nu_m\tau}n_{\vec{q}_{\parallel}}(\tau)$, with $n_{\vec{q}_{\parallel}}(\tau)=\sum_{\vec{k}_{\parallel},\sigma}\bar c_{\vec{k}_{\parallel},\sigma}(\tau)c_{\vec{k}_{\parallel}+\vec{q}_{\parallel},\sigma}(\tau)$ the Fourier component of the electron-density field of the ideal 2DEG, $n_{\vec{q}_{\parallel}}(z)=\delta(z-z_0)\,n_{\vec{q}_{\parallel}}$. We have introduced the bulk and scattering interaction amplitudes, with units of energy times area,
\begin{subequations}
    \begin{align}
         U_0(q_{\parallel},i\nu) &= \frac{e^2}{\varepsilon_0}\tilde{\mathrm{g}}^{(0)}(q_{\parallel},0,i|\nu|),\label{eq:amplitude_0_2deg}
         \\
         U_s(q_{\parallel},i\nu) &= \frac{e^2}{\varepsilon_0}\tilde{\mathrm{g}}^{(s)}(q_{\parallel},z_0,z_0,i|\nu|)\label{eq:amplitude_s_2deg}
    \end{align}
\end{subequations}

In \autoref{eq:VL_0_2deg}, the $\vec q_{\parallel}=\vec 0$ term has been omitted. Since the compensating charge is uniform in the plane, it enters the action only through this term. In this term, the electron density reduces to the conserved total number of electrons, so that it describes the electrostatics of the neutral pair of charged sheets formed by the electrons and the compensating charge. Its divergent parts cancel by neutrality. The finite remainder of the bulk interaction is the energy of the parallel-plate capacitor formed by the two sheets, $e^2n_{\mathrm{el}}^2|z_0-z_+|/2\varepsilon_0\varepsilon_{0,b}$ per unit area, which does not depend on the cavity. The scattering part vanishes in the thermodynamic limit, because the field of the capacitor is confined between the sheets and induces no charge in the substrate. The compensating charge therefore does not affect the cavity-induced corrections, whatever its position, and drops out of the problem. As discussed in Sec.~\ref{sec:2C}, $U_0$ is the Coulomb interaction between the electrons of the 2DEG, dynamically screened by the background matter, and $U_s$ the retarded interaction of each electron with the images of all electrons, including its own, induced in the substrate. In the static limit, $U_s(q_{\parallel},0)$ reduces to the familiar image-charge interaction screened by the static permittivities.

\subsection{Results}

We now compute the cavity-induced corrections to the ground-state energy and to the compressibility of the 2DEG. We consider a 2DEG hosted in a GaAs/AlGaAs heterostructure with typical parameters $n_{\mathrm{el}}=2\times10^{11}\,\mathrm{cm}^{-2}$ and $m^{*}=0.067m_e$, with $m_e$ the free-electron mass, which gives $E_F\simeq7.1$~meV. The permittivity tensor has the following form in our planar configuration:
\begin{equation}
    \boldsymbol{\varepsilon}(\vec{r},\omega) = \left\{ \begin{array}{lr} \varepsilon_b(\omega)\vec{I} \quad \mathrm{for}\, z > 0, \\ \varepsilon_s(\omega)\vec{I} \quad \mathrm{for}\, z < 0, \end{array} \right.
\end{equation}
where $\varepsilon_s(\omega)$ and $\varepsilon_b(\omega)$ are the permittivities of the substrate and of the background matter, respectively. We do not include the gate in this model: a metallic gate placed behind the substrate, $100$~nm or more away from its surface, changes the cavity-induced corrections presented below by less than $2\%$, except close to the sign change of \autoref{fig:polar}(e,f), where the relative change is larger because the cavity-induced correction itself nearly vanishes; the sign change persists, and its critical density shifts by less than $10\%$. The isotropy of $\boldsymbol{\varepsilon}$ makes the reflection coefficient in \autoref{eq:scalar_green_function} independent of $\vec{q}_{\parallel}$:
\begin{equation}\label{eq:R_plasma}
    R(\omega)=\frac{\varepsilon_b(\omega)-\varepsilon_s(\omega)}{\varepsilon_b(\omega)+\varepsilon_s(\omega)}.
\end{equation}
We first consider a plasmonic substrate described by the Drude model
\begin{equation}\label{eq:eps_plasma}
    \varepsilon_s(\omega) = 1 - \frac{\omega_p^2}{\omega\left(\omega+i\gamma_p\right)},
\end{equation}
with plasma frequency $\omega_p\propto \sqrt{n_p}$, where $n_p$ is the free-electron density of the substrate, and small losses, $\gamma_p=0.01\,\omega_p$. Varying $\omega_p$ allows us to elucidate the interplay between the excitation spectrum of the 2DEG and the relevant excitation energies of the cavity. For the background matter, we use the two-Lorentz-oscillator model
\begin{equation}\label{eq:eps_b}
    \varepsilon_b(\omega) = 1 + \frac{\omega_{T,b}^2\left(\varepsilon_{0,b}-\varepsilon_{\infty,b}\right)}{\omega_{T,b}^2-\omega^2-i\omega\gamma_{T,b}} + \frac{\omega_{e,b}^2\left(\varepsilon_{\infty,b}-1\right)}{\omega_{e,b}^2-\omega^2-i\omega\gamma_{e,b}},
\end{equation}
with $\hbar\omega_{e,b}=1.52\,\mathrm{eV}$ the bandgap of GaAs and $\hbar\omega_{T,b}=33\,\mathrm{meV}$ the energy of its transverse optical phonon. We set the decay rates to $\gamma_{T,b}\,(\gamma_{e,b})=10^{-2}\,\omega_{T,b}\,(\omega_{e,b})$, the static permittivity to $\varepsilon_b(\omega=0)\equiv\varepsilon_{0,b}=12.9$, and the intermediate-plateau permittivity to $\varepsilon_{\infty,b}=10.9$~\cite{Panish1969,Moore1996}. In this way, we capture the infrared Reststrahlen band produced by optical phonons, the plateau at $\varepsilon_{\infty,b}$ between the phonon and electronic resonances, and the onset of electronic polarization at higher frequencies. The background permittivity enters both $U_0$ and $U_s$ dynamically.

The ground-state energy of the 2DEG is obtained from the effective action, \autoref{eq:H2DEG_sub}, as the zero-temperature limit of the grand potential. We evaluate it within the RPA, which resums the ring diagrams generated by the retarded interaction $U_0+U_s$ to all orders and becomes exact in the high-density limit~\cite{BohmPines1953,GellMannBrueckner1957}. Physically, the RPA treats the 2DEG as a polarizable medium that responds linearly to the self-consistent potential generated by its own density fluctuations and their images. Subtracting the result in the absence of the cavity, the cavity-induced correction to the ground-state energy density reads (see \autoref{app:D} for a derivation based on coupling-constant integration)
\begin{multline}\label{eq:u_correction}
    \Delta u^{(s)}=\frac{\hbar}{2}\int\frac{d^2 q_{\parallel}}{\left(2\pi\right)^2}\int_{-\infty}^{\infty}\frac{d\nu}{2\pi}
    \\
    \times\ln\!\Big[1-U_s(q_{\parallel},i\nu)\,\chit(q_{\parallel},i\nu)\Big],
\end{multline}
with $\chit=\chi_0/(1-U_0\chi_0)$ being the RPA density response of the 2DEG in the absence of the cavity, i.e., screened by the bulk Coulomb interaction $U_0$. Here, $\chi_0(q_{\parallel},i\nu)$ is the Lindhard function, i.e., the density response of the noninteracting 2DEG, at imaginary frequency [\autoref{eq:chi0_closed}]. Equation~\ref{eq:u_correction} has the structure of a Lifshitz-type zero-point energy~\cite{Lifshitz1956}: the 2DEG and the cavity act as two linear media coupled by the longitudinal field, and the logarithm accounts for the multiple reflections of density fluctuations between the electron gas and the cavity. The cavity-induced correction to the inverse compressibility, $\dik$, follows from the thermodynamic relation $\kappa^{-1}=n_{\mathrm{el}}^2\,\partial^2u/\partial n_{\mathrm{el}}^2$,
\begin{equation}\label{eq:kappa_correction}
    \dik=n_{\mathrm{el}}^2\frac{\partial^2\Delta u^{(s)}}{\partial n_{\mathrm{el}}^2}.
\end{equation}
Note that $\dik$ is the change of the inverse compressibility, not the inverse of the change of the compressibility; for small corrections, $\Delta\kappa^{(s)}\simeq-\kappa^2\,\dik$.

To identify the physical content of the RPA result, we compare it with three approximations. Expanding the logarithm to first order in $U_s$ gives the \emph{screened first-order} correction, $\Delta u^{(s)}_{1,\mathrm{scr}} = -\frac{\hbar}{2}\int\!\frac{d^2q_\parallel}{(2\pi)^2}\!\int\!\frac{d\nu}{2\pi}U_s\chit$, in which the cavity-mediated interaction acts once but the 2DEG responds collectively. Further replacing $\chit$ by $\chi_0$ gives the \emph{unscreened first-order} correction,
\begin{equation}\label{eq:u_first}
    \Delta u^{(s)}_{1}=-\frac{\hbar}{2}\int\frac{d^2 q_{\parallel}}{\left(2\pi\right)^2}\int_{-\infty}^{\infty}\frac{d\nu}{2\pi}\,U_s(q_{\parallel},i\nu)\,\chi_0(q_{\parallel},i\nu),
\end{equation}
which, as shown in \autoref{app:E}, coincides with the expectation value of the energy-dependent effective Hamiltonian in the noninteracting Fermi sea, i.e., with second-order perturbation theory in the light--matter coupling for noninteracting electrons. Finally, the \emph{static} RPA is obtained from \autoref{eq:u_correction} by replacing the interactions by their zero-frequency values, $U_0(q_{\parallel},i\nu)\to U_0(q_{\parallel},0)$ and $U_s(q_{\parallel},i\nu)\to U_s(q_{\parallel},0)$, while keeping the full dynamics of the 2DEG in $\chi_0$. This is the adiabatic limit of Sec.~\ref{sec:2}, in which the cavity-mediated interaction becomes the instantaneous screened image-charge interaction. To show the order of magnitude of the cavity-induced corrections, we normalize them by the noninteracting values $u_0=n_{\mathrm{el}}E_F/2$ and $\kappa_0^{-1}=n_{\mathrm{el}}E_F$.

\begin{figure}
    \centering
    \includegraphics[width=\linewidth]{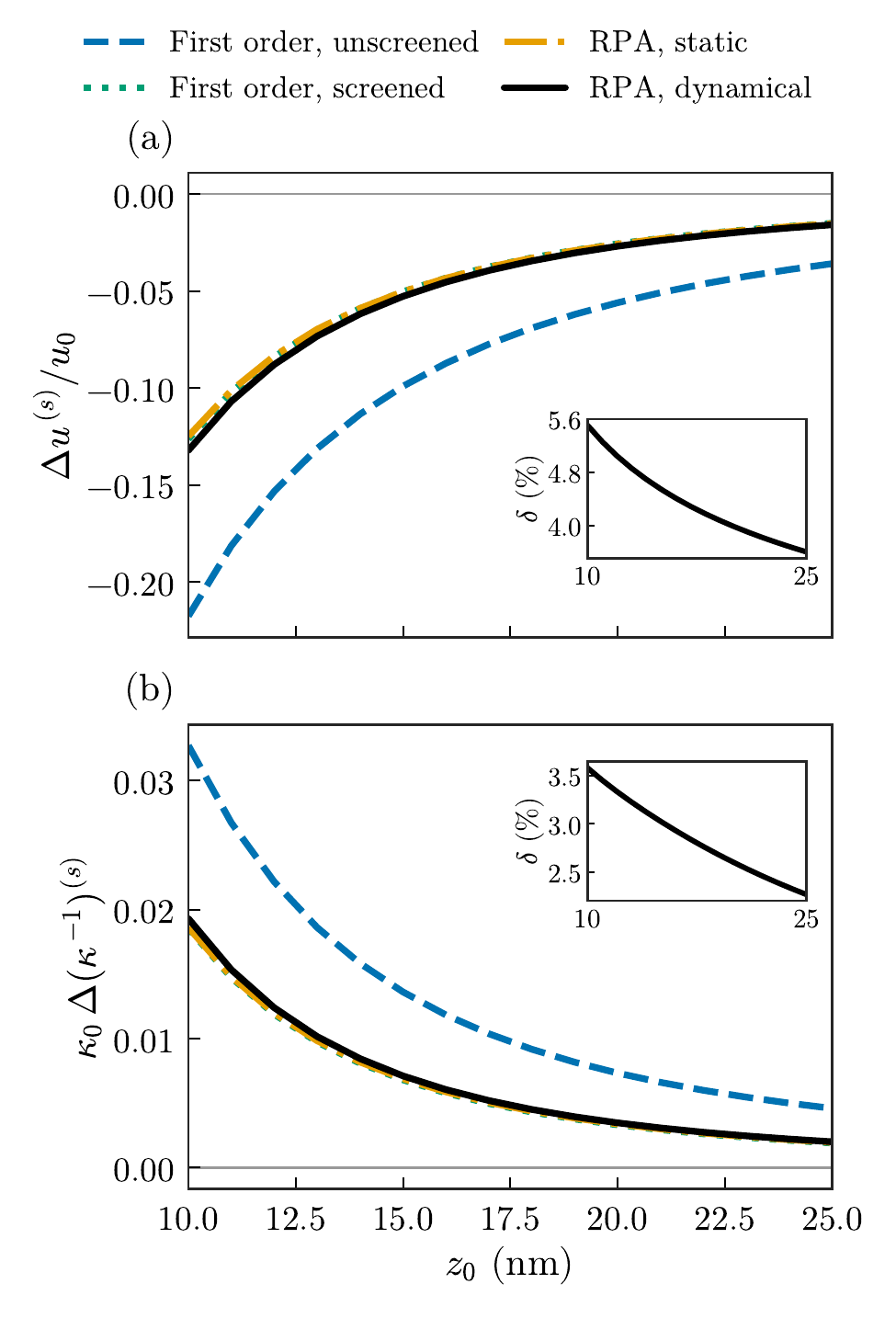}
    \caption{Cavity-induced correction by a metallic substrate ($\hbar\omega_p=8.95$ eV) to (a) the ground-state energy density and (b) the inverse compressibility of a 2DEG at a distance $z_0$ from the substrate. Dashed blue: unscreened first order [\autoref{eq:u_first}]; dotted green: screened first order; dash-dotted orange: RPA with static interactions; solid black: dynamical RPA [\autoref{eq:u_correction}]. Insets: relative deviation $\delta$ (in \%) of the static RPA from the dynamical RPA.}
    \label{fig:fig1_plasmon}
\end{figure}

In \autoref{fig:fig1_plasmon}, we consider a substrate that behaves as a conventional metal, $\hbar\omega_p=8.95$~eV~\cite{Novotny2012}, for different distances $z_0$ between the 2DEG and the substrate. Over the spectral range relevant for the 2DEG, the reflection coefficient fulfills the perfect-conductor condition, $R\approx -1$, and the cavity-mediated interaction is the attractive image-charge interaction. All approximations predict a lowering of the ground-state energy and a reduction of the compressibility (positive $\kappa_0\dik$). Moreover, the static RPA reproduces the dynamical RPA within $2$--$6\%$ (insets), confirming that the metallic substrate is in the adiabatic regime: its excitations lie far above those of the 2DEG, and the cavity-mediated interaction can be treated as instantaneous. As a consistency check, we have verified that the static cavity-mediated interaction recovers the classical image-charge result for a perfect conductor, $U_s(q_\parallel,0)=-e^2e^{-2q_\parallel z_0}/(2\varepsilon_0\varepsilon_{0,b}q_\parallel)$, i.e., $-e^2/(4\pi\varepsilon_0\varepsilon_{0,b}\sqrt{r_{\parallel}^2+4z_0^2})$ in real space.

\emph{Self-screening.} The unscreened first-order result, however, overestimates the corrections, by a factor that grows from about two at $z_0=15$~nm to about four at $z_0=100$~nm, as a consequence of the different decay laws discussed below. Almost all of this reduction is already captured by the screened first-order correction, which differs from the full RPA by about $5\%$. The difference between first order and RPA is thus not due to multiple scattering between the 2DEG and the substrate, i.e., to higher orders in $U_s$. It stems instead from the way in which the 2DEG responds to the cavity-mediated interaction. At first order, the energy correction is the image interaction $U_s$ weighted by the density fluctuations of the 2DEG, which are described by $\chi_0$ for independent electrons and by $\chit$ when the electrons interact through their own Coulomb interaction $U_0$. Although $U_0$ is present with or without the cavity, it strongly modifies these density fluctuations, and hence the cavity-induced correction.

This self-screening also affects the physical picture of the correction, since it changes the excitations through which the 2DEG couples to the cavity. The factor $e^{-2q_\parallel z_0}$ in $U_s$ selects wavevectors $q_\parallel\sim1/2z_0$. For independent electrons, the density fluctuations at these wavevectors are particle--hole excitations, whose energies are bounded by $\hbar v_F q_\parallel\approx4$~meV at $z_0=15$~nm, with $v_F$ the Fermi velocity. The first-order correction thus describes the interaction of each electron and its exchange hole with their images. In the interacting 2DEG, the long-range Coulomb interaction couples these particle--hole excitations into a collective density oscillation, the 2D plasmon, whose energy, $\hbar\Omega_{\mathrm{2D}}(q_\parallel=1/2z_0)\approx8$~meV, lies above the particle--hole continuum. At small wavevectors, the plasmon carries almost the entire spectral weight of the density response allowed by the $f$-sum rule~\cite{GiulianiVignale2005}, so that the spectral weight of the noninteracting particle--hole excitations is effectively transferred to the plasmon. By the $f$-sum rule, shifting the spectral weight to higher energies weakens the density fluctuations of the 2DEG, and hence reduces the correction. The RPA correction then becomes the shift of the zero-point energy of the 2D plasmon interacting with its own image (\autoref{app:D}). Consequently, the decay with distance changes: the RPA correction decays asymptotically as $z_0^{-5/2}$, as the nonadditive dispersion interaction between 2D metals~\cite{Dobson2006}, whereas the first-order correction decays as $z_0^{-2}$.

The minimum distance considered, $z_0=10$~nm, is of the order of the effective Bohr radius $a_B^{*}=4\pi\varepsilon_0\varepsilon_{0,b}\hbar^2/m^{*}e^2\simeq 10.2$~nm, below which the overlap between the electronic wavefunctions and the substrate surface may invalidate the macroscopic description; the electron density corresponds to a dimensionless Wigner--Seitz radius $r_s=(\pi\,n_{\mathrm{el}})^{-1/2}/a_B^{*}\simeq1.2$. Such distances are within experimental reach in gate-induced GaAs/AlGaAs 2DEGs~\cite{Mak2010,Mak2013} and in van der Waals heterostructures~\cite{Kim2020,Stepanov2020,Liu2021}.

\begin{figure*}
    \centering
    \includegraphics[width=\linewidth]{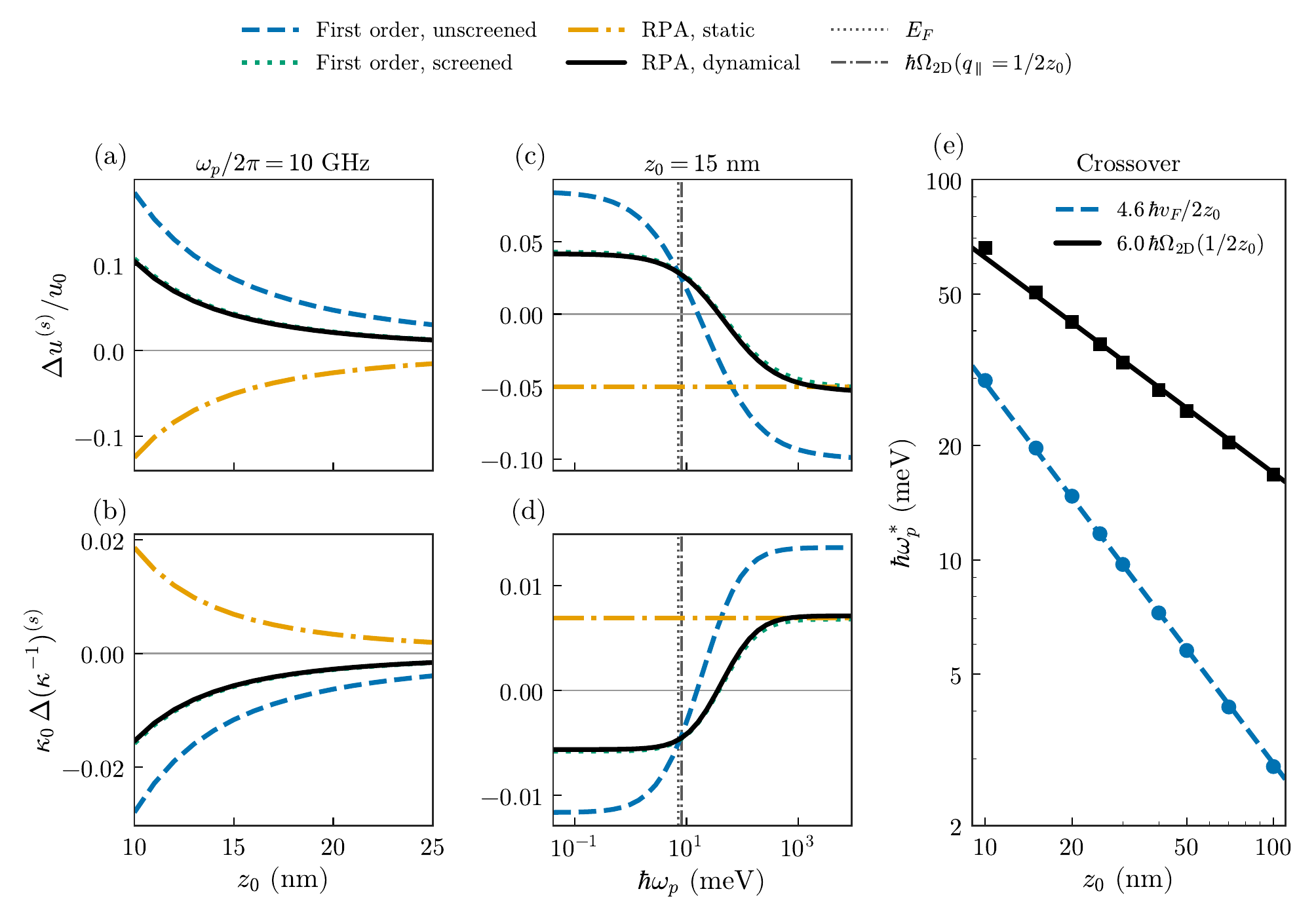}
    \caption{Cavity-induced correction to the ground-state energy density and to the inverse compressibility of a 2DEG for low substrate plasma frequencies. (a,b) $\omega_p/2\pi=10$~GHz, varying $z_0$; insets as in \autoref{fig:fig1_plasmon} are omitted since static and dynamical results have opposite signs. (c,d) $z_0=15$~nm, varying $\omega_p$. The dotted vertical line marks $E_F$ and the dash-dotted line the 2D plasmon energy $\hbar\Omega_{\mathrm{2D}}$ at $q_\parallel=1/2z_0$. Line styles as in \autoref{fig:fig1_plasmon}. (e) Crossover plasma energy $\hbar\omega_p^*$, at which $\Delta u^{(s)}$ lies half-way between its low- and high-$\omega_p$ plateaus, as a function of $z_0$, for the unscreened first order (circles) and the dynamical RPA (squares). The lines are proportional to $\hbar v_F/2z_0$ (dashed) and to the 2D plasmon energy $\hbar\Omega_{\mathrm{2D}}(q_\parallel=1/2z_0)$ (solid), with the prefactors indicated in the legend.}
    \label{fig:fig2_plasmon}
\end{figure*}

\emph{Breakdown of the static approximation.} We now drastically reduce the plasma frequency to $\omega_p/2\pi=10$~GHz $(\hbar\omega_p\simeq41\,\mu\mathrm{eV})$; see \autoref{fig:fig2_plasmon}(a,b). Strikingly, the dynamical and static RPA now predict corrections of opposite sign. Statically, the Drude substrate is still a perfect conductor, $R(0)=-1$, so that the static RPA is identical to that of \autoref{fig:fig1_plasmon}. Over the spectral range relevant for the 2DEG, however, the substrate is transparent, $\varepsilon_s(i\nu)\simeq1$ for $\nu\gg\omega_p$, so that $R\simeq(\varepsilon_b-1)/(\varepsilon_b+1)>0$. The cavity-mediated interaction is then repulsive, the ground-state energy increases, and the compressibility is enhanced. The breakdown of the static approximation, already present at first order, thus survives in the RPA and is not an artifact of perturbation theory. Self-screening again reduces the magnitude of the corrections by about a factor of two. Plasma energies in the THz and mid-infrared ranges, where the crossover discussed next takes place, are common in doped semiconductors~\cite{Han2009,Law2012}.

\emph{Crossover between the static and dynamical regimes.} To connect the high- and low-frequency limits, we fix $z_0=15$~nm and vary the plasma frequency, which sets the frequency scale of the cavity; see \autoref{fig:fig2_plasmon}(c,d). The static RPA does not depend on $\omega_p$. The dynamical results interpolate between the transparent-substrate plateau at low $\omega_p$ and the metallic plateau at high $\omega_p$, and depart from the static prediction when the plasma frequency becomes comparable to the excitation energies of the 2DEG. We define the crossover plasma energy $\hbar\omega_p^*$ as the point where $\Delta u^{(s)}$ lies halfway between both plateaus. Interestingly, it is more than twice as large in RPA ($\approx50$~meV) as at first order ($\approx20$~meV). This shift reflects the change of the relevant matter excitation discussed above. On the imaginary-frequency axis, the substrate changes from transparent to reflecting when $\varepsilon_s(i\nu)\sim\varepsilon_b$, i.e., at $\nu\sim\omega_p/\sqrt{\varepsilon_b-1}$, and the corrections are weighted by the response of the 2DEG at $q_\parallel\sim1/2z_0$. At first order, this response stems from the particle--hole continuum, below $\hbar v_F q_\parallel$, whereas in RPA it is dominated by the 2D plasmon at higher energy. The crossover is thus controlled by the excitation spectrum of the 2DEG at the wavevectors selected by the distance to the cavity, which at $z_0=15$~nm happens to be of the order of $E_F$ (vertical lines). This interpretation is confirmed by the dependence of the crossover on $z_0$, shown in \autoref{fig:fig2_plasmon}(e). At first order, $\hbar\omega_p^*\propto\hbar v_F/2z_0\propto z_0^{-1}$, set by the upper edge of the particle--hole continuum at $q_\parallel=1/2z_0$, whereas in RPA, $\hbar\omega_p^*\propto\hbar\Omega_{\mathrm{2D}}(1/2z_0)$, which scales approximately as $z_0^{-1/2}$, as the long-wavelength 2D plasmon. In both cases, the proportionality constant is of the order of $\sqrt{\varepsilon_{0,b}-1}\approx3.4$, as expected from the condition above. Since the two scales depend differently on $z_0$, $E_F$ alone does not control the crossover; at $z_0=50$~nm, for example, the first-order crossover already lies below $E_F$, whereas the RPA crossover lies well above it. Equivalently, the crossover can be stated in terms of the characteristic excitations of both subsystems: in RPA, it occurs when the surface plasmon of the substrate, $\hbar\omega_p/(1+\varepsilon_{0,b})^{1/2}$, becomes comparable to the plasmon of the 2DEG at $q_\parallel\sim1/2z_0$.

Unlike the bare Drude model of \autoref{eq:eps_plasma}, a doped semiconductor does not become transparent above $\omega_p$: its permittivity tends to that of the undoped host, which is much larger than $1$ (e.g., $\varepsilon_\infty\approx15$ for InSb~\cite{Han2009}). In \autoref{app:Fbg}, we add this background permittivity to the Drude model for three different hosts. The static limit is unchanged, and the crossover remains controlled by the ratio between the surface-plasmon frequency of the substrate, now red-shifted by the host, and the 2D plasmon frequency. The host only determines the plateau at low $\omega_p$, whose sign is set by the high-frequency permittivity of the host relative to that of the background matter. For a host with a lower permittivity than GaAs, such as ZnO, the dynamical and static corrections still have opposite signs, whereas for a host with a larger one, such as InSb, the dynamical correction has the same sign as the static one but is strongly suppressed. In both cases, the static approximation fails when the substrate excitations lie below those of the 2DEG.

Figure~\ref{fig:fig2_plasmon}(e) shows that the crossover is not suppressed by the distance: up to $z_0=100$~nm, the crossover plasma energy follows the 2D plasmon, $\hbar\omega_p^*\approx6.0\,\hbar\Omega_{\mathrm{2D}}(1/2z_0)$, and only the magnitude of the corrections decreases. The analogous curves to \autoref{fig:fig2_plasmon}(c,d) for $z_0=100$~nm are shown in \autoref{fig:scrlayer}(a,b) (\autoref{app:F2}). Normalized by the static prediction, they display the same crossover, shifted to lower plasma energies together with the 2D plasmon, while the static corrections are about $100$ times smaller than at $z_0=15$~nm. Distances $z_0\gtrsim100$~nm are compatible with modulation-doped heterostructures~\cite{Rossler2010}. Interestingly, in these structures, some of the electrons released by the donors may not reach the GaAs/AlGaAs interface and remain close to the donor layer, where they form a low-mobility electron gas with a much larger effective mass~\cite{Reichl2014,Sammon2018,Friedland1996}. This parasitic layer lies between the substrate and the 2DEG and can screen the cavity. In \autoref{app:F2}, we model it as a thin conducting layer, characterized by an effective screening frequency $\omega_d$, at mid-distance between the metallic substrate of \autoref{fig:fig1_plasmon} and a 2DEG at $z_0=100$~nm. For low $\omega_d$, the static approximation treats the layer as a perfect conductor that completely screens the substrate, and it overestimates the correction by a factor of about six [\autoref{fig:scrlayer}(c,d)]. Over the spectral range relevant for the 2DEG, in contrast, the layer is transparent, and the dynamical correction is that of the bare metallic substrate. The crossover between both limits occurs at $\hbar\omega_d\approx0.3$~eV. This large value does not reflect a cavity excitation far above those of the 2DEG: a 1-nm-thick layer behaves as a 2D conducting sheet with a strongly red-shifted plasmon, which at the crossover is comparable to the 2D plasmon of the 2DEG at the same wavevector (\autoref{app:F2}). The static picture thus breaks down again when the excitation of the cavity becomes comparable to the 2D plasmon.

\begin{figure*}
    \centering
    \includegraphics[width=\linewidth]{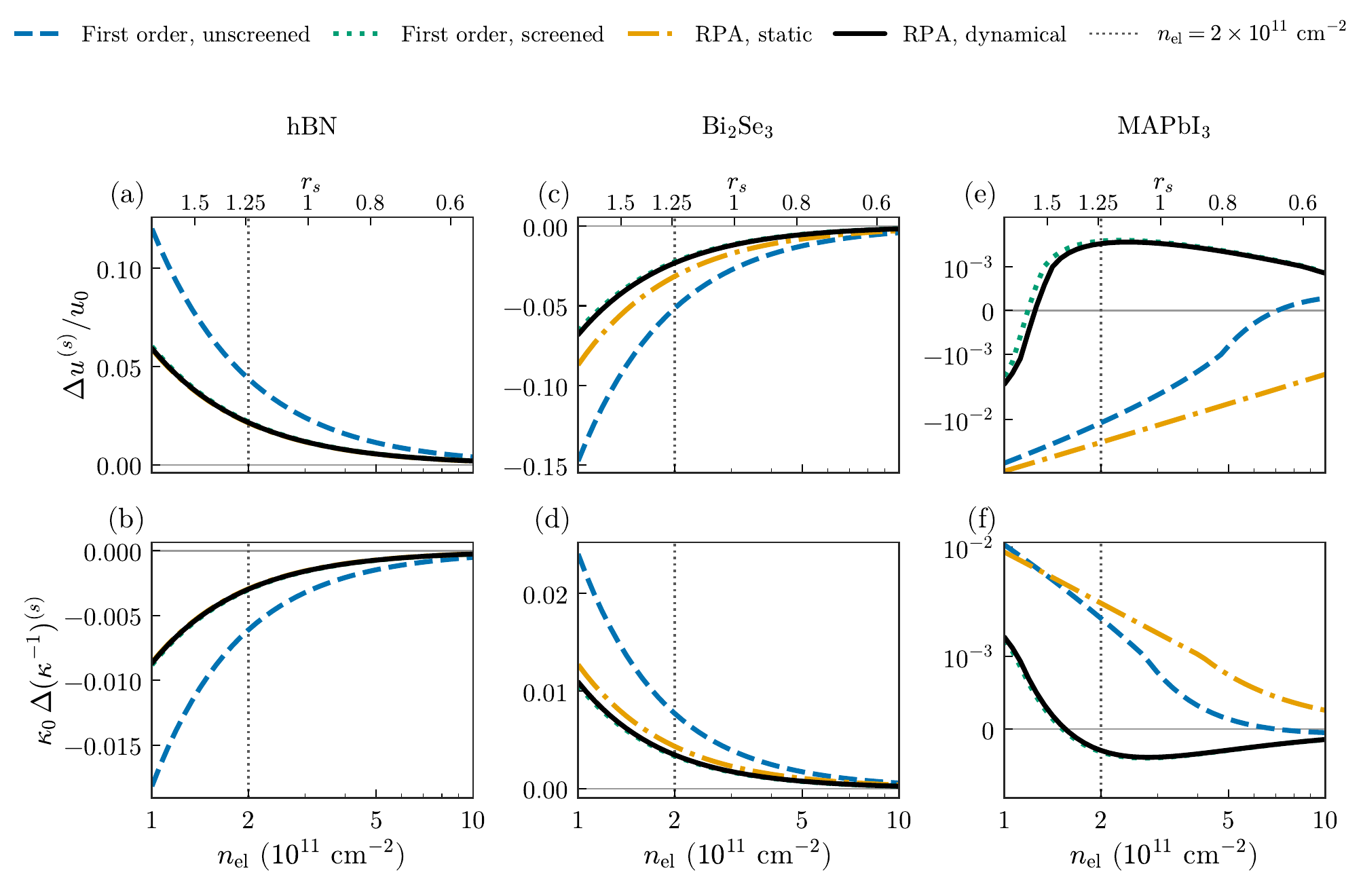}
    \caption{Cavity-induced correction to the ground-state energy density (top row) and to the inverse compressibility (bottom row) of a 2DEG at $z_0=15$~nm above realistic polar substrates, as a function of the electron density, with the corresponding Wigner--Seitz radius $r_s$ on the top axis: (a,b) hBN, (c,d) $\mathrm{Bi_2Se_3}$ and (e,f) $\mathrm{MAPbI_3}$. The substrate permittivities are based on infrared measurements~\cite{Alfaromozaz2019,Wu2015,Pogna2021,Sendner2016}; models and parameters are given in \autoref{app:F1}. For $\mathrm{MAPbI_3}$, the vertical axis is logarithmic for both signs and linear for $|\Delta u^{(s)}/u_0|,|\kappa_0\dik|<10^{-3}$, so that the change of sign is visible. The dotted line marks $n_{\mathrm{el}}=2\times10^{11}$~cm$^{-2}$. Line styles as in \autoref{fig:fig1_plasmon}.}
    \label{fig:polar}
\end{figure*}

\emph{Realistic polar substrates.} These results show that ground-state modifications depend strongly on the relative spectral position of the excitations of the microscopic system and of the cavity, and that a purely static interpretation only holds when the relevant cavity excitations lie far above those of matter, as for the metallic substrate considered first. This breakdown of the static approximation is not particular to plasmonic cavities. The same physics arises for realistic polar substrates supporting surface and hyperbolic phonon polaritons, whenever the energies of these excitations are comparable to or lower than the excitation energies of the 2DEG\@. In \autoref{fig:polar}, we consider three polar materials whose permittivities are based on infrared measurements (the permittivity models, the parameters, and the reflection coefficients are given in \autoref{app:F1}): the hyperbolic materials hBN and $\mathrm{Bi_2Se_3}$ used in the cavities of Ref.~\cite{Riolo2025}, with optical phonons at $94$--$169$~meV and $8$--$19$~meV, respectively, and the hybrid perovskite $\mathrm{MAPbI_3}$, with optical phonons at $4$--$17$~meV. We fix $z_0=15$~nm and vary the electron density from $10^{11}$ to $10^{12}$~cm$^{-2}$, i.e., $1.75\geq r_s\geq0.55$, where the RPA is reliable. This shifts the 2D plasmon at $q_\parallel=1/2z_0$ from $\approx6$ to $\approx18$~meV.

For hBN [\autoref{fig:polar}(a,b)], the phonon polaritons lie far above the excitation energies of the 2DEG at all densities, and the static RPA reproduces the dynamical RPA within $1\%$: hBN acts as a static dielectric for the 2DEG. Since its effective static permittivity, $\sqrt{\varepsilon_{0,\parallel}\varepsilon_{0,\perp}}\simeq4.9$, is smaller than $\varepsilon_{0,b}$, the cavity-mediated interaction is repulsive. For $\mathrm{Bi_2Se_3}$ [\autoref{fig:polar}(c,d)], the large static permittivity, $\sqrt{\varepsilon_{0,\parallel}\varepsilon_{0,\perp}}\simeq58$, makes the interaction attractive, but the optical phonons lie at the energy scale of the 2DEG excitations. The static RPA then overestimates the magnitude of the correction by about $35\%$ at $n_{\mathrm{el}}=2\times10^{11}$~cm$^{-2}$, and by about $70\%$ at $n_{\mathrm{el}}=10^{12}$~cm$^{-2}$, where the 2D plasmon lies above the phonon resonances and the substrate responds with its smaller high-frequency permittivity, $\sqrt{\varepsilon_{\infty,\parallel}\varepsilon_{\infty,\perp}}\simeq22$. For both materials, self-screening again reduces the corrections by about a factor of two with respect to the unscreened first order. These results are consistent with the observation of Riolo \emph{et al.}~\cite{Riolo2025} that cavity effects on the Fermi-liquid parameters of graphene are much larger for $\mathrm{Bi_2Se_3}$ than for hBN, which they attributed to the mismatch between the graphene plasmon and the high-energy Reststrahlen bands of hBN, i.e., to the same plasmon-controlled mechanism identified here.

For $\mathrm{MAPbI_3}$ [\autoref{fig:polar}(e,f)], the static and dynamical approximations even predict opposite signs. Its static permittivity, $\varepsilon_s(0)\approx35$, is much larger than that of the GaAs background, whereas above the phonon resonances it decreases to $\varepsilon_\infty=5<\varepsilon_{\infty,b}$. On the imaginary-frequency axis, $\varepsilon_s(i\nu)$ thus crosses $\varepsilon_b(i\nu)$ at $\hbar\nu\approx9$~meV, and the cavity-mediated interaction is attractive at lower and repulsive at higher frequencies. The static RPA, which only probes the zero-frequency limit, predicts a lowering of the energy and a reduction of the compressibility at all densities. The dynamical RPA, in contrast, predicts the opposite sign for $n_{\mathrm{el}}\gtrsim1.25\times10^{11}$~cm$^{-2}$, together with an enhancement of the compressibility. At $n_{\mathrm{el}}=2\times10^{11}$~cm$^{-2}$, the unscreened first order keeps the sign of the static result, whereas the screened first order already reproduces the dynamical RPA. The sign of the dynamical correction follows from the plasmon-controlled mechanism identified above. The response of the 2DEG at imaginary frequencies decays on the scale of the 2D plasmon frequency at $q_\parallel\sim1/2z_0$, so that the correction samples the cavity-mediated interaction over a window of imaginary frequencies set by $\Omega_{\mathrm{2D}}(1/2z_0)$, and its sign is determined by the relative weight of the attractive ($\hbar\nu\lesssim9$~meV) and repulsive ($\hbar\nu\gtrsim9$~meV) parts of the interaction within this window. At $n_{\mathrm{el}}=2\times10^{11}$~cm$^{-2}$, $\hbar\Omega_{\mathrm{2D}}(1/2z_0)\approx8$~meV, and the repulsive part dominates. Decreasing the electron density lowers the plasmon energy and shifts the window toward the attractive part, so that the dynamical correction changes sign at $n_{\mathrm{el}}\approx1.25\times10^{11}$~cm$^{-2}$, i.e., at $r_s\approx1.6$. At such densities, local-field corrections beyond the RPA become appreciable, and the value of this critical density should be taken as an estimate. The mechanism itself, however, relies on the energy of the long-wavelength 2D plasmon, whose leading dispersion is fixed by the $f$-sum rule and is not modified by these corrections~\cite{GiulianiVignale2005}. Since the carrier density of a 2DEG can be tuned by gating, a density-driven sign change of the cavity-induced correction could serve as a signature of the dynamical character of the cavity-mediated interaction.

Altogether, these examples point to a general conclusion, expected to hold beyond the plasmonic and polar cavities considered here: the cavity-mediated interaction is effectively static only when the characteristic frequencies of the cavity excitations lie well above those of the matter, here dominated by its collective plasmon. When they become comparable or lower, the cavity-induced modifications differ qualitatively from those expected in the adiabatic limit, and no static dielectric description applies. The crossover is nonresonant: it is controlled by the ratio of the characteristic frequencies of both subsystems, and the dynamical corrections interpolate monotonically between the two limits [\autoref{fig:fig2_plasmon}(c,d)]. Cavity excitations in the GHz to THz range, as needed to enter the dynamical regime for 2D materials, are found in polar materials and in the split-ring resonators used in state-of-the-art experiments~\cite{Appugliese2022,Enkner2024,Enkner2025,Graziotto2026,Wang2026,zhang2026cavity}. For the latter, however, the relevant cavity excitation is the LC resonance, which enters the longitudinal kernel through the inductive part of $\delta\mathrm{g}$ rather than through $\mathrm{g}$ (Sec.~\ref{sec:2C} and \autoref{app:B-4}), so that the results for planar substrates cannot be transferred directly; their analysis requires the full longitudinal kernel $\mathrm{g}_L$. Since the inductive part of $\delta\mathrm{g}$ vanishes in the static limit, the LC resonance is a purely dynamical effect without static counterpart: in the static picture, the resonator acts as a connected conductor, whose electrostatics does not depend on its inductance. The LC resonance is thus expected to matter when the relevant excitation energies of the matter, at the wavevectors selected by the capacitive gap, are comparable to or larger than $\hbar\omega_{\mathrm{LC}}$.

\section{\label{sec:4}Conclusions}

In this work, we addressed when cavity-mediated interactions in condensed matter are effectively static, and what controls the cavity-induced modifications of the ground state when they are not. To this end, we introduced a general theoretical framework, which unifies and extends existing theoretical descriptions within a common formalism. Based on macroscopic QED, we integrated out the medium-assisted EM field in the imaginary-time path integral of the partition function and derived an effective action for the microscopic degrees of freedom of the condensed-matter system in equilibrium, valid for arbitrary linear cavity materials, including anisotropic, nonlocal, and nonreciprocal ones. The cavity mediates retarded, nonresonant current--current interactions, whose kernel is given in closed form by the Green tensor at imaginary frequencies. The high-frequency limit of the kernel cancels the bare Coulomb interaction exactly, and its zero-frequency component yields the static (electrostatic and magnetostatic) picture, whose validity can thus be assessed directly. The action formalism keeps the full dynamics of both the cavity and the matter and gives direct access to the toolbox of many-body theory.

In the experimentally relevant subwavelength regime, the transverse and diamagnetic contributions are negligible, and the cavity mediates a retarded density--density interaction given by the longitudinal scalar function $\mathrm{g}_L$. In the absence of inductive resonances, it reduces to the Green function of the frequency-dependent Poisson equation, which places the kernel used by Riolo \emph{et al.}~\cite{Riolo2025} on a first-principles footing; for LC resonators, the inductive part of $\delta\mathrm{g}$ must be retained. Since it vanishes in the static limit, the LC resonance is a purely dynamical effect, absent from any static description. We illustrated our framework in this regime with a 2DEG above a planar substrate, computing the cavity-induced corrections to its ground-state energy and compressibility within the RPA. Lowest-order perturbation theory in the light--matter coupling, which neglects the self-screening of the electron gas, overestimates the corrections, by a factor that grows with the distance to the cavity, from about two at $z_0=15$~nm to about four at $z_0=100$~nm. Screening also changes the physical picture: the relevant matter excitation becomes the 2D plasmon at wavevectors set by the distance to the cavity. By tuning the plasma frequency of the substrate or the screening frequency of a layer in the heterostructure, we showed that a purely static interpretation of the cavity-induced corrections fails, and can even predict the wrong sign, when the relevant cavity excitations are comparable to or lower than the excitation energies of the 2DEG. The same holds for realistic polar substrates, with permittivities based on infrared measurements. While hBN, whose optical phonons lie far above the excitation energies of the 2DEG, acts as a static dielectric, the static picture overestimates the corrections by up to about $70\%$ for $\mathrm{Bi_2Se_3}$, whose phonons lie at the energy scale of the 2DEG, and predicts the wrong sign for $\mathrm{MAPbI_3}$. For the latter, the dynamical correction changes sign as a function of the electron density, as the 2D plasmon shifts relative to the frequency at which the cavity-mediated interaction turns from attractive to repulsive. Since the density of a 2DEG can be tuned by gating, such a sign change could serve as an experimental signature of the dynamical character of the cavity-mediated interaction. Natural extensions of this work include vertex corrections beyond the RPA, the cavity-induced renormalization of quasiparticle properties, the role of the transverse couplings in larger cavities, and applications to the nanophotonic resonators and matter systems used in state-of-the-art experiments.

Taken together, our results establish when cavity-induced ground-state modifications can be understood electrostatically: only when the relevant cavity excitations lie well above the collective excitations of matter, which for a 2DEG is the 2D plasmon at the wavevectors selected by the distance to the cavity, rather than the Fermi energy or the particle--hole continuum. Otherwise, the static picture fails not only quantitatively but also qualitatively, and image-charge or static dielectric arguments can predict the wrong sign of the cavity-induced corrections. Since the only input describing the EM environment is its classical Green tensor, the framework can be applied directly to realistic structures, such as gated van der Waals heterostructures, polar substrates, or split-ring resonators. It thus provides a bridge between theory and experiment, and opens new avenues to revisit and explore state-of-the-art condensed-matter platforms such as 2D quantum Hall systems and superconductors.

\begin{acknowledgments}
C.~J.~S.~M.~and F.~L. acknowledge fruitful discussions with Jerome Faist, Giacomo Scalari, and Ethan Koskas.
We acknowledge financial support by the Spanish Ministerio de Ciencia y Universidades-Agencia Estatal de Investigación through Grants No.\ PID2024161142NB-I00 and No.\ CEX2023-001316-M (through the María de Maeztu program for Units of Excellence in R\&D), as well as by Programa Fundamentos FBBVA through Grant No.\ EIC24-1-17304.
F.~L.~was supported by the Quantum Center Research Fellowship and the Dr Alfred and Flora Spälti Fonds.
\end{acknowledgments}

\appendix

\section{\label{app:mqed} Main definitions of macroscopic QED}

The formalism of macroscopic QED~\cite{Scheel2008,Buhmann2012DispersionForcesI} describes the medium-assisted EM field by an infinite set of bosonic operators, $\hat{\vec{f}}(\vec{r},\omega)$, labeled with four continuum (three spatial and frequency) and one discrete (Cartesian direction) degrees of freedom. These operators $\hat{\vec{f}}(\vec{r},\omega)$ act as sources for the EM field through the classical EM dyadic Green tensor $\vec{G}\left(\vec{r},\vec{r}',\omega\right)$, which is the solution of the Helmholtz version of Maxwell equations
\begin{multline}\label{eq:helmholtz}
  \left(\overrightarrow\nabla \times \overrightarrow\nabla \times -\frac{\omega^2}{c^2}\right) \mathbf{G}(\vec{r},\vec{r}',\omega)
  \\
  -i\mu_0\omega\int d^3 s \hspace{0.05cm}\vec{Q}(\vec{r},\vec{s},\omega)\cdot \vec{G}(\vec{s},\vec{r'},\omega) = \boldsymbol{\delta}(\vec{r}-\vec{r}^\prime ),
\end{multline}
where $\boldsymbol{\delta}(\vec{r}-\vec{r}^\prime )=\vec{I}\,\delta(\vec{r}-\vec{r}^\prime)$. Here, $\vec{Q}(\vec{r},\vec{r}',\omega)$ is the conductivity tensor, which macroscopically characterizes the material. It fulfills the Schwarz reflection principle $\vec{Q}^{*}(\vec{r},\vec{r}',\omega)=\vec{Q}(\vec{r},\vec{r}',-\omega^{*})$ and describes a general nonlocal, anisotropic and nonreciprocal EM response~\cite{Buhmann2012,CarlosJ2024}. When no cross-magnetoelectric susceptibilities are considered, the conductivity tensor takes the standard form $\vec{Q}(\vec{r},\vec{r}',\omega)=\left(i\mu_0\omega\right)^{-1}\overrightarrow\nabla \times\left[\boldsymbol{\delta}(\vec{r},\vec{r}',\omega)-\boldsymbol{\mu}(\vec{r},\vec{r}',\omega)^{-1}\right]\times\overleftarrow\nabla' - i\varepsilon_0\omega\left[\boldsymbol{\varepsilon}(\vec{r},\vec{r}',\omega)-\boldsymbol{\delta}(\vec{r},\vec{r}',\omega)\right]$. Here, $\varepsilon_0$ and $\mu_0$ are the vacuum permittivity and permeability constants, related by $\varepsilon_0\mu_0=1/c^2$, while $\boldsymbol{\varepsilon}(\vec{r},\vec{r}',\omega)$ and $\boldsymbol{\mu}(\vec{r},\vec{r}',\omega)$ are the material permittivity and permeability tensors, respectively. For media with cross magnetoelectric susceptibilities $\boldsymbol{\xi}(\vec{r},\vec{r}',\omega)$ and $\boldsymbol{\zeta}(\vec{r},\vec{r}',\omega)$, defined through the constitutive relations $\vec{D}=\varepsilon_0\boldsymbol{\varepsilon}\star\vec{E}+c^{-1}\boldsymbol{\xi}\star\vec{H}$ and $\vec{B}=c^{-1}\boldsymbol{\zeta}\star\vec{E}+\mu_0\boldsymbol{\mu}\star\vec{H}$, where $\star$ denotes the spatial convolution $[\vec{T}_1\star\vec{T}_2](\vec{r},\vec{r}',\omega)=\int d^3s\,\vec{T}_1(\vec{r},\vec{s},\omega)\cdot\vec{T}_2(\vec{s},\vec{r}',\omega)$ of two tensors, the conductivity tensor reads~\cite{Buhmann2012,CarlosJ2024}
\begin{multline}\label{eq:Q_ME}
    \vec{Q}=\left(i\mu_0\omega\right)^{-1}\overrightarrow\nabla\times\left(\boldsymbol{\delta}-\boldsymbol{\mu}^{-1}\right)\times\overleftarrow\nabla'+Z_0^{-1}\overrightarrow\nabla\times\boldsymbol{\mu}^{-1}\star\boldsymbol{\zeta}
    \\
    -Z_0^{-1}\boldsymbol{\xi}\star\boldsymbol{\mu}^{-1}\times\overleftarrow\nabla'-i\varepsilon_0\omega\left(\boldsymbol{\varepsilon}-\boldsymbol{\xi}\star\boldsymbol{\mu}^{-1}\star\boldsymbol{\zeta}-\boldsymbol{\delta}\right),
\end{multline}
with $Z_0=\sqrt{\mu_0/\varepsilon_0}$ the vacuum impedance. Here and in the following, $\overrightarrow\nabla\times$ and $\times\overleftarrow\nabla'$ denote the left and right curls of a tensor field $\vec{T}(\vec{r},\vec{r}')$, which act on its first and second arguments, respectively~\cite{CarlosJ2024},
\begin{equation}\label{eq:curls}
    \big[\overrightarrow\nabla\times\vec{T}\big]_{\alpha\beta}=\epsilon_{\alpha\gamma\delta}\,\partial_\gamma T_{\delta\beta},\qquad
    \big[\vec{T}\times\overleftarrow\nabla'\big]_{\alpha\beta}=\epsilon_{\beta\gamma\delta}\,\partial'_\gamma T_{\alpha\delta},
\end{equation}
with $\partial_\gamma=\partial/\partial r_\gamma$, $\partial'_\gamma=\partial/\partial r'_\gamma$, $\epsilon_{\alpha\gamma\delta}$ the Levi-Civita symbol, and summation over repeated indices. Applying both gives the two-sided curl, $[\overrightarrow\nabla\times\vec{T}\times\overleftarrow\nabla']_{\alpha\beta}=\epsilon_{\alpha\gamma\delta}\,\epsilon_{\beta\mu\nu}\,\partial_\gamma\partial'_\mu T_{\delta\nu}$. The right curl is thus the curl acting on the second index of $\vec{T}$. Consequently, the Hermitian conjugate of a left curl is a right curl, and, for a field $\vec{V}$ that decays at infinity, $\int d^3s\,[\vec{T}(\vec{r},\vec{s})\times\overleftarrow\nabla_{\vec{s}}]\cdot\vec{V}(\vec{s})=\int d^3s\,\vec{T}(\vec{r},\vec{s})\cdot[\overrightarrow\nabla_{\vec{s}}\times\vec{V}(\vec{s})]$. This convention differs by a sign from that of Ref.~\cite{Buhmann2012}, which is why the right-curl terms of $\vec{Q}$ above carry the opposite sign. Finally, $\dagger$ denotes the conjugate transpose of the Cartesian indices at fixed arguments, while, for a tensor kernel, $[\vec{T}(\vec{r},\vec{r}')]^\ddagger\equiv\vec{T}^\dagger(\vec{r}',\vec{r})$ denotes its adjoint as an integral operator, i.e., the generalization of $\dagger$ that also exchanges the positions. When the positions are omitted, we write $\vec{T}^\ddagger$; e.g., $\vec{G}(\omega)^\ddagger\equiv[\vec{G}(\vec{r},\vec{r}',\omega)]^\ddagger$.

Under this quantization scheme, the free EM Hamiltonian takes the standard quadratic form
\begin{equation}
    \hat H_{\mathrm{ph}}=\int d^3r\int_0^{\infty} d\omega\,\hbar\omega\,\hat{\vec{f}}^{\dagger}(\vec{r},\omega)\cdot\hat{\vec{f}}(\vec{r},\omega),
\end{equation}
and the electric and magnetic field operators, $\hat{\vec{E}}(\vec{r})$ and $\hat{\vec{B}}(\vec{r})$, can be written as
\begin{subequations}\label{eq:emfield}
\begin{align}
\hat{\vec{E}}\left(\vec{r}\right) &= \int_0^{\infty}d\omega\int d^3r'\, \mathbfcal{G}\left(\vec{r},\vec{r}',\omega\right)\cdot \hat{\vec{f}}\left(\vec{r}',\omega\right) + \mathrm{H.c.},
\\
\hat{\vec{B}}\left(\vec{r}\right) &= \int_0^{\infty}\frac{d\omega}{i\omega}\int d^3r'\,\overrightarrow{\nabla}\times\mathbfcal{G}\left(\vec{r},\vec{r}',\omega\right)\cdot \hat{\vec{f}}\left(\vec{r}',\omega\right)\notag\\
&\quad + \mathrm{H.c.},
\end{align}
\end{subequations}
where the coefficient $\mathbfcal{G}\left(\vec{r},\vec{r}',\omega\right)$ includes the EM Green tensor via
\begin{equation}\label{eq:G_coefficient}
    \mathbfcal{G}(\vec{r},\vec{r}',\omega)=i\omega\sqrt{\frac{\hbar\omega}{\pi}}\int d^3s\,\vec{G}(\vec{r},\vec{s},\omega)\cdot\vec{R}(\vec{s},\vec{r}',\omega).
\end{equation}
The tensor $\vec{R}(\vec{r},\vec{r}',\omega)$ is related to the conductivity tensor by $\int d^3s\,\vec{R}(\vec{r},\vec{s},\omega)\cdot\vec{R}^{\dagger}(\vec{r}',\vec{s},\omega)=\vec{Q}_{\textup{H}}(\vec{r},\vec{r}',\omega)$, where $\mathbf{Q}_{\textup{H}}(\mathbf{r},\mathbf{r'},\omega) \equiv [\mathbf{Q}(\mathbf{r},\mathbf{r'},\omega)+\mathbf{Q}^\dagger(\mathbf{r'}, \mathbf{r},\omega)]/2 $ is the Hermitian part of the conductivity tensor.

Importantly, the coefficient $\mathbfcal{G}\left(\vec{r},\vec{r}',\omega\right)$ obeys the integral relation~\cite{Buhmann2012,CarlosJ2024}:
\begin{equation}\label{eq:Green_identity}
    \int d^3s\,\mathbfcal{G}\left(\vec{r},\vec{s},\omega\right)\cdot\mathbfcal{G}^{\dagger}\left(\vec{r}',\vec{s},\omega\right)
    =\frac{\hbar\omega^2}{\pi\varepsilon_0c^2}\vec{G}_{\textup{AH}}\left(\vec{r},\vec{r}',\omega\right),
\end{equation}
where $i\vec{G}_{\textup{AH}}(\vec{r},\vec{r'},\omega) \equiv [\vec{G}(\vec{r},\vec{r}',\omega) - \vec{G}^\dagger(\vec{r}',\vec{r},\omega)]/2$, or, equivalently, $i\GAH(\omega)=[\vec{G}(\omega)-\vec{G}(\omega)^\ddagger]/2$, is the anti-Hermitian part of $\vec{G}$. Then $\vec{G}_{\textup{AH}}(\vec{r},\vec{r'},\omega)$ is a Hermitian tensor that crucially reduces to $\Im\,\vec{G}(\vec{r},\vec{r}',\omega)$ when the medium is reciprocal, fulfilling $\vec{G}(\vec{r},\vec{r}',\omega)=\vec{G}^{\mathrm{T}}(\vec{r}',\vec{r},\omega)$. We can thus interpret $\vec{G}_{\textup{AH}}(\vec{r},\vec{r'},\omega)$ as a generalized imaginary part of $\vec{G}$ when nonreciprocity applies.

The frequency components of the electric and magnetic field operators can be decomposed in terms of the frequency components of the scalar and vector potential operators, $\hat \phi (\vec{r})$ and $\hat{\vec{A}}(\vec{r})$, as $\hat{\vec{E}}(\vec{r},\omega)=-\overrightarrow\nabla\hat \phi(\vec{r},\omega)+i\omega\hat{\vec{A}}(\vec{r},\omega)$ and $\hat{\vec{B}}(\vec{r},\omega)=\overrightarrow\nabla\times\hat{\vec{A}}(\vec{r},\omega)$. The Coulomb gauge $\overrightarrow\nabla\cdot\hat{\vec{A}}(\vec{r})=0$, which enforces the vector potential to be a purely transverse quantity, $\hat{\vec{A}}=\hat{\vec{A}}^{\perp}$, allows for a clean identification of the longitudinal and transverse contributions in the electric field as $\hat{\vec{E}}^{\parallel}(\vec{r},\omega)=-\overrightarrow\nabla\hat \phi(\vec{r},\omega)$ and $\hat{\vec{E}}^{\perp}(\vec{r},\omega)=i\omega\hat{\vec{A}}^{\perp}(\vec{r},\omega)$. The scalar and vector potential operators are then written as:
\begin{subequations}
    \begin{align}
        \overrightarrow\nabla\hat \phi(\vec{r}) &= -\int_0^{\infty}d\omega\int d^3r'\,^{\parallel} \mathbfcal{G}\left(\vec{r},\vec{r}',\omega\right)\cdot \hat{\vec{f}}\left(\vec{r}',\omega\right)+ \mathrm{H.c.}
        \\
        \hat{\vec{A}}^{\perp}(\vec{r}) &= \int_0^{\infty}\frac{d\omega}{i\omega}\int d^3r'\,^{\perp}\mathbfcal{G}\left(\vec{r},\vec{r}',\omega\right)\cdot \hat{\vec{f}}\left(\vec{r}',\omega\right) + \mathrm{H.c.}
    \end{align}
\end{subequations}

\section{\label{app:A} On the definition of the polarization density}

We define the polarization density associated with a system of charges following Ref.~\cite{CohenTannoudji1997}. The concept of polarization describes the displacement of the actual charge distribution with respect to a reference distribution. We choose as reference the total charge $\sum_iq_i$ located at a point $\vec{r}_{0}$. Each charge $q_i$ at $\vec{r}_i$ can then be obtained from the reference distribution by adding a line of infinitesimal electric dipoles from $\vec{r}_0$ to $\vec{r}_i$. Taking the continuum limit, we obtain the polarization density
\begin{multline}\label{eq:polarization}
    \vec{P}\left(\vec{r}\right) = \int_{0}^{1}d\eta\sum_{i}\ q_i\vec{x_i}\ \delta\left(\vec{r}-\vec{r}_{0}-\eta\vec{x}_i\right)
    \\
    =\int d^3x\int_0^1 d\eta\ \vec{x}\ \delta\left(\vec{r}-\vec{r}_{0}-\eta\vec{x}\right)\rho\left(\vec{x}\right),
\end{multline}
where in the last equality, we have used the definition of the charge density for the actual charge distribution,  $\rho\left(\vec{x}\right)=\sum_i\ q_i\ \delta\left(\vec{x}-\vec{x}_i\right)$, with $\vec{x}_i=\vec{r}_i-\vec{r}_{0}$.

The relation between the polarization density $\vec{P}\left(\vec{r}\right)$ and the charge density $\rho\left(\vec{r}\right)$ becomes explicit when taking the divergence of \autoref{eq:polarization}:
\begin{equation}\label{eq:polarizationvscharge}
    \overrightarrow\nabla\cdot\vec{P}\left(\vec{r}\right) = \overrightarrow\nabla\cdot\vec{P}^{\parallel}\left(\vec{r}\right) = - \rho\left(\vec{r}\right) + \rho_{0}\left(\vec{r}\right).
\end{equation}
Here, $\rho_{0}\left(\vec{r}\right)=\left(\sum_iq_i\right)\delta\left(\vec{r}-\vec{r}_{0}\right)$ is the charge density of the reference distribution. For a nonneutral system, $\rho_{0}\left(\vec{r}\right)\neq0$, and the reference point $\vec{r}_{0}$ must be chosen such that $\lvert \vec{r}_i-\vec{r}_{0} \rvert\rightarrow\infty$ for all charges. Any function $f\left(\vec{r}\right)$ with $\lim_{\vec{r}\rightarrow\vec{r}_0}f\left(\vec{r}\right)=0$ then fulfills $\int d^3r\ \rho_{0}\left(\vec{r}\right)f\left(\vec{r}\right)=\left(\sum_iq_i\right)f\left(\vec{r}_{0}\right)=0$, so that $\rho_{0}\left(\vec{r}\right)$ plays no role.

Moreover, we can obtain a well-known expression for the longitudinal component of the polarization density by writing \autoref{eq:polarizationvscharge} in reciprocal space~\cite{CohenTannoudji1997}:
\begin{equation}\label{eq:polarizationvscharge_reciprocal}
    i\vec{k}\cdot\vec{P}^{\parallel}\left(\vec{k}\right) = -e^{-i\vec{k}\cdot\vec{r}_0}\rho(\vec{k})+e^{-i\vec{k}\cdot\vec{r}_0}\rho(\vec{0}),
\end{equation}
such that
\begin{equation}\label{eq:longitudinalpolarization_reciprocal}
    \vec{P}^{\parallel}\left(\vec{k}\right) = \frac{i\vec{k}}{k^2}e^{-i\vec{k}\cdot\vec{r}_0}\left[\rho(\vec{k})-\rho(\vec{0})\right].
\end{equation}
Note that $\rho(\vec{0})=\sum_{i}q_{i}$ is zero for a neutral charge distribution.

\section{\label{app:B} Details on the derivation of the cavity-mediated effective action}

\subsection{\label{app:B-2}Tracing out the medium-assisted field: derivation of the effective action}

In this appendix, we derive \autoref{eq:Seff_general}. We first rewrite the diamagnetic term, then express the partition function as a coherent-state path integral, and finally trace out the field by Gaussian integration, first for the linear coupling and then including the diamagnetic term. The latter is handled by a Hubbard--Stratonovich linearization~\cite{Hubbard1959,Stratonovich1957}, after which the trace over the field reduces to that of a linearly coupled field.

\subsubsection{Field operators and diamagnetic term}

Using \autoref{eq:emfield} and the decomposition of the potentials at the end of \autoref{app:mqed}, every component of the generalized field $\hat{\bF}=(\hat{\vec{E}}^\parallel,\hat{\vec{A}}^\perp,\hat{\vec{B}})$ is linear in the bosonic operators,
\begin{multline}\label{eq:F_linear}
    \hat F_a(\vec{r})=\int_0^\infty d\omega\int d^3s\;\mathbfcal{G}_a(\vec{r},\vec{s},\omega)\cdot\hat{\vec{f}}(\vec{s},\omega)+\mathrm{H.c.},
    \\
    \mathbfcal{G}_E={}^{\parallel}\mathbfcal{G},\quad \mathbfcal{G}_A=\frac{1}{i\omega}{}^{\perp}\mathbfcal{G},\quad \mathbfcal{G}_B=\frac{1}{i\omega}\overrightarrow\nabla\times\mathbfcal{G},
\end{multline}
with $a\in\{E,A,B\}$. All products of these coefficients can be reduced to the Green tensor through the integral relation \autoref{eq:Green_identity}. For the $B$ components, we use that the Hermitian conjugate of a left curl is a right curl, \autoref{eq:curls}: since $[\overrightarrow\nabla'\times\mathbfcal{G}(\vec{r}',\vec{s},\omega)]^\dagger_{\alpha\beta}=\epsilon_{\beta\gamma\delta}\,\partial'_\gamma\mathbfcal{G}^*_{\delta\alpha}(\vec{r}',\vec{s},\omega)$, we have $\int d^3s\,\mathbfcal{G}(\vec{r},\vec{s},\omega)\cdot[\overrightarrow\nabla'\times\mathbfcal{G}(\vec{r}',\vec{s},\omega)]^\dagger=[\int d^3s\,\mathbfcal{G}(\vec{r},\vec{s},\omega)\cdot\mathbfcal{G}^\dagger(\vec{r}',\vec{s},\omega)]\times\overleftarrow\nabla'$. We define
\begin{equation}\label{eq:Gamma_def}
    \int d^3s\;\mathbfcal{G}_a(\vec{r},\vec{s},\omega)\cdot\mathbfcal{G}_b^\dagger(\vec{r}',\vec{s},\omega)\equiv\frac{\hbar}{\pi\varepsilon_0c^2}\,\boldsymbol{\Gamma}_{ab}(\vec{r},\vec{r}',\omega),
\end{equation}
whose blocks are collected in the matrix
\begin{equation}\label{eq:Gamma_table}
    \boldsymbol{\Gamma}=\begin{pmatrix}
    \omega^2\,{}^\parallel\GAH^\parallel & i\omega\,{}^\parallel\GAH^\perp & i\omega\,{}^\parallel\GAH\!\times\!\nablaR\\
    -i\omega\,{}^\perp\GAH^\parallel & {}^\perp\GAH^\perp & {}^\perp\GAH\!\times\!\nablaR\\
    -i\omega\,\overrightarrow\nabla\!\times\!\GAH^\parallel & \overrightarrow\nabla\!\times\!\GAH^\perp & \overrightarrow\nabla\!\times\!\GAH\!\times\!\nablaR
    \end{pmatrix},
\end{equation}
where rows (columns) correspond to $a\,(b)=E,A,B$ and all tensors are evaluated at $(\vec{r},\vec{r}',\omega)$. Since the curl of a longitudinal field vanishes, a curl acting on a tensor kernel $\vec{T}$ removes its longitudinal part, $\overrightarrow\nabla\times\vec{T}=\overrightarrow\nabla\times{}^\perp\vec{T}$ and $\vec{T}\times\nablaR=\vec{T}^\perp\times\nablaR$, and the result is transverse; we therefore omit the transverse projection next to a curl here and in the following.
The powers of $\omega$ arise from $\vec{E}^\perp=i\omega\vec{A}^\perp$ and $\vec{B}=\overrightarrow\nabla\times\vec{A}^\perp$ at the level of frequency components.

The diamagnetic term \autoref{eq:quadraticcoupling} is normal ordered with respect to $\hat{\vec{f}},\hat{\vec{f}}^\dagger$:
\begin{equation}\label{eq:A2_normal}
    \big[\hat{\vec{A}}^\perp(\vec{r})\big]^2={:}\big[\hat{\vec{A}}^\perp(\vec{r})\big]^2{:}+\lbra{\mathrm{ph}}{0}\big[\hat{\vec{A}}^\perp(\vec{r})\big]^2\ket{0}_{\mathrm{ph}},
\end{equation}
with the vacuum expectation value
\begin{multline}\label{eq:A2_vacuum}
    \lbra{\mathrm{ph}}{0}\big[\hat{\vec{A}}^\perp(\vec{r})\big]^2\ket{0}_{\mathrm{ph}}
    \\
    =\int_0^\infty d\omega\,\mathrm{Tr}\int d^3s\,\mathbfcal{G}_A(\vec{r},\vec{s},\omega)\cdot\mathbfcal{G}_A^\dagger(\vec{r},\vec{s},\omega)
    \\
    =\frac{\hbar}{\pi\varepsilon_0c^2}\int_0^\infty d\omega\,\mathrm{Tr}\,{}^\perp\GAH^\perp(\vec{r},\vec{r},\omega).
\end{multline}
Multiplied by $\hat n_{\mathrm{d}}(\vec{r})$ and integrated over $\vec{r}$, the vacuum term gives the one-body operator
\begin{equation}\label{eq:Vren}
    \hat V_{\mathrm{ren}}=\int d^3r\,\hat n_{\mathrm{d}}(\vec{r})\,\lbra{\mathrm{ph}}{0}\big[\hat{\vec{A}}^\perp(\vec{r})\big]^2\ket{0}_{\mathrm{ph}},
\end{equation}
which acts only on the microscopic system and whose action is $S_{\mathrm{ren}}$ in \autoref{eq:Sren}. In the normal-ordered part, we write $\hat n_{\mathrm{d}}=\nd+\delta\hat n_{\mathrm{d}}$, with $\nd(\vec{r})$ the equilibrium average of the diamagnetic density, and drop $\delta\hat n_{\mathrm{d}}{:}[\hat{\vec{A}}^\perp]^2{:}$, a two-photon vertex beyond Gaussian order. Then
\begin{equation}\label{eq:Vdia_approx}
    \hat V_{\mathrm{dia}}\simeq\hat V_{\mathrm{ren}}+\frac12\int d^3r\int d^3r'\,{:}\hat{\vec{A}}^\perp(\vec{r})\cdot\bLam(\vec{r},\vec{r}')\cdot\hat{\vec{A}}^\perp(\vec{r}'){:},
\end{equation}
with $\bLam(\vec{r},\vec{r}')=2\nd(\vec{r})\delta(\vec{r}-\vec{r}')\vec{I}$, where $\nd(\vec{r})>0$ on the region occupied by the charges. For a 2DEG at $z_0$, $2\nd=(n_{\mathrm{el}}e^2/m^*)\,\delta(z-z_0)$.

\subsubsection{Coherent-state path integral}

To represent the partition function as a path integral, we discretize the continuous labels $(\vec{r},\omega,k)$ of the medium-assisted field, with $k$ the Cartesian index, into modes $\lambda\equiv(\vec{r}_\lambda,\omega_\lambda,k_\lambda)$ of cell volume $\Delta V_\lambda=\Delta^3r\,\Delta\omega$, with bosonic operators $\hat a_\lambda=\sqrt{\Delta V_\lambda}\,\hat f_{k_\lambda}(\vec{r}_\lambda,\omega_\lambda)$, $[\hat a_\lambda,\hat a^\dagger_{\lambda'}]=\delta_{\lambda\lambda'}$, and coherent states $\ket{z_\lambda}$, $\hat a_\lambda\ket{z_\lambda}=z_\lambda\ket{z_\lambda}$. We divide the imaginary-time interval $[0,\hbar\beta)$ into $N$ slices of width $\epsilon=\hbar\beta/N$, at times $\tau_n=n\epsilon$, and use the Trotter product formula~\cite{Trotter1959},
\begin{equation}\label{eq:trotter}
    e^{-\beta\hat H}=\lim_{N\to\infty}\Big(e^{-\epsilon\hat H_{\mathrm{m}}/\hbar}\,e^{-\epsilon\hat H_{\mathrm{B}}/\hbar}\Big)^N,
\end{equation}
to separate the matter Hamiltonian, $\hat H_{\mathrm{m}}=\hat H_{\mathrm{q}}+\hat V_{\mathrm{q}}+\hat V_{\mathrm{ren}}$, from the part that contains the field and the coupling, $\hat H_{\mathrm{B}}=\hat H_{\mathrm{ph}}+\frac12\int d^3r\int d^3r'\,{:}\hat{\vec{A}}^\perp\cdot\bLam\cdot\hat{\vec{A}}^\perp{:}-\int d^3r\,\hat{\bJ}\cdot\hat{\bF}$, which is normal ordered with respect to the field. Inserting the coherent-state resolution of the identity of the field between consecutive factors, the normal-ordered field operators of the slice $n$ are replaced by their coherent-state symbols, $\hat a_\lambda\to z_{\lambda,n}$ and $\hat a_\lambda^\dagger\to\bar z_{\lambda,n+1}$. In the continuum limit, $z_{\lambda,n}/\sqrt{\Delta V_\lambda}\to f_{k}(\vec{r},\omega,\tau_n)$ and $\sum_\lambda\Delta V_\lambda\to\sum_k\int d^3r\int_0^\infty d\omega$, i.e., $\hat{\vec{f}}\to\vec{f}$ and $\hat{\vec{f}}^\dagger\to\bar{\vec{f}}$. The matter is kept as operators, whose imaginary-time-ordered products define the path integral of the matter in any representation~\cite{NegeleOrland1988}, and the partition function reads $Z=\int\mathcal{D}[\mathrm{matter}]\,\mathcal{D}[\bar{\vec{f}},\vec{f}]\,e^{-S/\hbar}$, with the Euclidean action
\begin{multline}\label{eq:full_action}
    \frac{S}{\hbar}=\frac{S_{\mathrm{q}}+S_{\mathrm{q}}^{\mathrm{int}}+S_{\mathrm{ren}}}{\hbar}
    \\
    +\int d\tau\int d^3s\int_0^\infty d\omega\;\bar{\vec{f}}\cdot(\partial_\tau+\omega)\vec{f}
    \\
    +\frac{1}{2\hbar}\int d\tau\int d^3r\int d^3r'\,\vec{A}^\perp(\vec{r},\tau)\cdot\bLam(\vec{r},\vec{r}')\cdot\vec{A}^\perp(\vec{r}',\tau)
    \\
    -\frac1\hbar\int d\tau\int d^3r\;\bJ(\vec{r},\tau)\cdot\bF(\vec{r},\tau).
\end{multline}
Here, $\bF=L\vec{f}+L^*\bar{\vec{f}}$ is the coherent-state symbol of $\hat{\bF}$, \autoref{eq:F_linear}, where $L\equiv(\mathbfcal{G}_E,\mathbfcal{G}_A,\mathbfcal{G}_B)$ denotes the linear map from the bosonic fields to the generalized field, and $\vec{A}^\perp=L_A\vec{f}+L_A^*\bar{\vec{f}}$ is its $A$ component. To lighten the notation, we collect the labels of the generalized field into a single index $\alpha=(a,\vec{r},\tau)$ and write $X\cdot Y=\sum_a\int d\tau\int d^3r\,X_a(\vec{r},\tau)\cdot Y_a(\vec{r},\tau)$ for the product of two fields. Performing the Gaussian integral over the medium-assisted field in \autoref{eq:full_action}, as we show in the remainder of this appendix, we recover the effective action \autoref{eq:Seff_general}.

\subsubsection{Free-field covariance}

In \autoref{eq:full_action}, the field enters quadratically, through its free action and the diamagnetic term, and linearly, through its coupling to the generalized current. Tracing it out is therefore a Gaussian integral, which is fully determined by the second moments of the free field. We compute them first and use them for the linear coupling (\autoref{app:B-lin}) and for the diamagnetic term (\autoref{app:B-dia}). We define the average over the free field,
\begin{equation}\label{eq:free_average}
    \langle\mathcal{O}\rangle_0=\frac{1}{Z_{\mathrm{ph}}}\int\mathcal{D}[\bar{\vec{f}},\vec{f}]\;\mathcal{O}\;e^{-\bar{\vec{f}}\cdot M_0\vec{f}},
\end{equation}
with $Z_{\mathrm{ph}}=\int\mathcal{D}[\bar{\vec{f}},\vec{f}]\,e^{-\bar{\vec{f}}\cdot M_0\vec{f}}$ and $M_0=\partial_\tau+\omega$. The weight is Gaussian, and the only nonzero contraction is
\begin{multline}\label{eq:f_contraction}
    \langle f_k(\vec{r},\omega,\tau)\bar f_{k'}(\vec{r}',\omega',\tau')\rangle_0
    \\
    =\delta_{kk'}\delta(\vec{r}-\vec{r}')\delta(\omega-\omega')\,\mathcal{D}_\omega(\tau-\tau'),
\end{multline}
with
\begin{equation}\label{eq:propagator}
    \mathcal{D}_\omega(\tau)=e^{-\omega\tau}\big[(1+n_B(\omega))\Theta(\tau)+n_B(\omega)\Theta(-\tau)\big].
\end{equation}
Here, $n_B(\omega)=(e^{\beta\hbar\omega}-1)^{-1}$ is the Bose function, and $\mathcal{D}_\omega(\tau)$ is the free propagator of a bosonic mode of frequency $\omega$, i.e., its imaginary-time-ordered correlation function $\langle\mathcal{T}_\tau\hat a(\tau)\hat a^\dagger(0)\rangle$ for $-\hbar\beta<\tau<\hbar\beta$, which is periodic in $\tau$ with period $\hbar\beta$; at $T=0$, $\mathcal{D}_\omega(\tau)=\Theta(\tau)e^{-\omega\tau}$. All higher moments follow from Wick's theorem. Since all the components $F_\alpha$ are linear combinations of $\vec{f}$ and $\bar{\vec{f}}$, they are \emph{jointly Gaussian}: all their moments are determined by the covariance $C_{\alpha\beta}=\langle F_\alpha F_\beta\rangle_0$, and their generating function is
\begin{equation}\label{eq:generating}
    \big\langle e^{\mathbf{b}\cdot\bF}\big\rangle_0=e^{\frac12\mathbf{b}\cdot C\cdot\mathbf{b}}
\end{equation}
for any source $\mathbf{b}$. Inserting $\bF=L\vec{f}+L^*\bar{\vec{f}}$, the two cross terms survive, and the resulting spatial integral is performed with \autoref{eq:Gamma_def}:
\begin{multline}\label{eq:covariance}
    C_{ab}(\vec{r},\tau;\vec{r}',\tau')
    \\
    =\frac{\hbar}{\pi\varepsilon_0c^2}\int_0^\infty d\omega\Big[\boldsymbol{\Gamma}_{ab}(\vec{r},\vec{r}',\omega)\mathcal{D}_\omega(\tau-\tau')
    \\
    +\boldsymbol{\Gamma}_{ab}^*(\vec{r},\vec{r}',\omega)\mathcal{D}_\omega(\tau'-\tau)\Big]
    \\
    \equiv\hbar\,\cW_{ab}(\vec{r},\vec{r}';\tau-\tau').
\end{multline}
The covariance depends only on $\tau-\tau'$. Using $\int_0^{\hbar\beta}d\tau\,e^{i\nu_m\tau}\mathcal{D}_\omega(\tau)=1/(\omega-i\nu_m)$, valid at any temperature, its Matsubara transform is
\begin{multline}\label{eq:W_spectral}
    \cW_{ab}(\vec{r},\vec{r}';i\nu)=\frac{1}{\pi\varepsilon_0c^2}\int_0^\infty d\omega\Bigg[\frac{\boldsymbol{\Gamma}_{ab}(\vec{r},\vec{r}',\omega)}{\omega-i\nu}
    \\
    +\frac{\boldsymbol{\Gamma}^*_{ab}(\vec{r},\vec{r}',\omega)}{\omega+i\nu}\Bigg]
    =\frac{1}{\pi\varepsilon_0c^2}\int_{-\infty}^\infty d\omega\,\frac{\boldsymbol{\Gamma}_{ab}(\vec{r},\vec{r}',\omega)}{\omega-i\nu}.
\end{multline}
In the last step, we have substituted $\omega\to-\omega$ in the second term and used that, by the Schwarz reflection principle (property P2 of \autoref{app:B-3}), the blocks continued to negative frequencies satisfy $\boldsymbol{\Gamma}_{ab}(-\omega)=-\boldsymbol{\Gamma}^*_{ab}(\omega)$. For $a=b=E$, \autoref{eq:W_spectral} gives the longitudinal block $\cW_L$, whose closed form is \autoref{eq:W_L_closed}. Note that $C$ is singular as a matrix over $\alpha$, since $\vec{E}^\parallel$, $\vec{A}^\perp$ and $\vec{B}=\overrightarrow\nabla\times\vec{A}^\perp$ are built from the same bosonic fields; none of the steps below requires $C^{-1}$.

\subsubsection{\label{app:B-lin}Linear coupling}

We first neglect the diamagnetic term altogether, $\hat V_{\mathrm{dia}}=0$, i.e., $S_{\mathrm{ren}}=0$ and $\bLam=0$ in \autoref{eq:full_action}. The field then appears only through the quadratic form $\bar{\vec{f}}\cdot M_0\vec{f}$ and the linear coupling $\frac1\hbar\bJ\cdot\bF=\frac1\hbar(\boldsymbol{\eta}\cdot\vec{f}+\bar{\vec{f}}\cdot\bar{\boldsymbol{\eta}})$, with sources $\boldsymbol{\eta}=L^{\mathrm{T}}\bJ$ and $\bar{\boldsymbol{\eta}}=L^\dagger\bJ$. The complex Gaussian integral with sources, $\int\mathcal{D}[\bar z,z]\,e^{-\bar z Mz+\bar Jz+\bar zJ}=\det M^{-1}e^{\bar JM^{-1}J}$, gives
\begin{equation}\label{eq:eta_route}
    \frac{1}{Z_{\mathrm{ph}}}\int\mathcal{D}[\bar{\vec{f}},\vec{f}]\,e^{-\bar{\vec{f}}\cdot M_0\vec{f}+\frac1\hbar\bJ\cdot\bF}=\exp\Big[\frac{1}{\hbar^2}\,\boldsymbol{\eta}\cdot M_0^{-1}\cdot\bar{\boldsymbol{\eta}}\Big],
\end{equation}
with $M_0^{-1}=\mathcal{D}_\omega(\tau-\tau')$. The exponent equals $\hbar^{-2}\bJ\cdot(LM_0^{-1}L^\dagger)\cdot\bJ$, and symmetrizing it using that $\GAH(\vec{r},\vec{r}')=\GAH^{\dagger}(\vec{r}',\vec{r})$ yields $\frac{1}{2\hbar^2}\bJ\cdot C\cdot\bJ$, in agreement with \autoref{eq:generating} for $\mathbf{b}=\bJ/\hbar$. Hence
\begin{equation}\label{eq:linear_trace}
    \big\langle e^{\frac1\hbar\bJ\cdot\bF}\big\rangle_0=\exp\Big[\frac{1}{2\hbar}\bJ\cdot\cW\cdot\bJ\Big].
\end{equation}
Since the cumulants of order higher than two of a linear function of a Gaussian field vanish, this trace is exact and produces only a two-body retarded interaction. Inserting \autoref{eq:linear_trace} into the partition function, we recover \autoref{eq:partition} and \autoref{eq:Seff_general} with $S_{\mathrm{cav}}^{\mathrm{int}}=-(2\hbar\beta)^{-1}\sum_m\bJ_{-m}\cdot\cW_m\cdot\bJ_m$, as in the main text. Cancelling out the bare Coulomb interaction with the instantaneous part of $\cW_L$ (\autoref{app:B-3}), we recover \autoref{eq:Seff_linear_cancel}.

\subsubsection{\label{app:B-dia}Diamagnetic term}

We now include the diamagnetic term, \autoref{eq:Vdia_approx}. Its vacuum part gives the one-body term $S_{\mathrm{ren}}$ of the matter action in \autoref{eq:full_action}, which is not affected by the trace over the field. Its normal-ordered part adds to the exponent the quadratic term $\frac{1}{2\hbar}\vec{A}^\perp\cdot\bLam\cdot\vec{A}^\perp$, which includes anomalous products $\vec{f}\vec{f}$ and $\bar{\vec{f}}\bar{\vec{f}}$ coupling all frequencies and positions, so that the complex Gaussian formula above does not apply directly. Since $\bLam$ is positive on the support of $\nd$, we linearize this term with the Hubbard--Stratonovich identity, i.e., the real Gaussian integral $\int d^nx\,e^{-\frac12x^{\mathrm{T}}Kx+b^{\mathrm{T}}x}=(2\pi)^{n/2}(\det K)^{-1/2}e^{\frac12b^{\mathrm{T}}K^{-1}b}$ with $K=\bLam^{-1}$ and $b=i\vec{A}^\perp/\sqrt{\hbar}$:
\begin{equation}\label{eq:HS_dia}
    e^{-\frac{1}{2\hbar}\vec{A}^\perp\cdot\bLam\cdot\vec{A}^\perp}=\frac{1}{\mathcal{N}_\vartheta}\int\mathcal{D}\boldsymbol{\vartheta}\;e^{-\frac{1}{2\hbar}\boldsymbol{\vartheta}\cdot\bLam^{-1}\cdot\boldsymbol{\vartheta}+\frac{i}{\hbar}\boldsymbol{\vartheta}\cdot\vec{A}^\perp},
\end{equation}
with $\mathcal{N}_\vartheta=\int\mathcal{D}\boldsymbol{\vartheta}\,e^{-\frac{1}{2\hbar}\boldsymbol{\vartheta}\cdot\bLam^{-1}\cdot\boldsymbol{\vartheta}}$ and $\boldsymbol{\vartheta}(\vec{r},\tau)$ a real auxiliary vector field defined on the support of $\nd$. The inverse $\bLam^{-1}$ appears only at intermediate steps. To relate the auxiliary field to the generalized field, we introduce the selection matrix $\mathsf{P}_A$, which extracts the $A$ component of a generalized field on the support of $\nd$, $\vec{A}^\perp=\mathsf{P}_A\bF$; its transpose $\mathsf{P}_A^{\mathrm{T}}$ embeds a field defined on this support into the $A$ slot of a generalized field. After the linearization, the field enters only through $\bar{\vec{f}}\cdot M_0\vec{f}$ and linear terms, and the paramagnetic current is simply shifted, $\vec{j}_{\mathrm{p}}\to\vec{j}_{\mathrm{p}}+i\boldsymbol{\vartheta}$, i.e., $\bJ\to\tilde{\bJ}=\bJ+i\mathsf{P}_A^{\mathrm{T}}\boldsymbol{\vartheta}$. The trace over the field is then given by \autoref{eq:linear_trace} with $\bJ\to\tilde{\bJ}$:
\begin{multline}\label{eq:HS_after_field}
    \frac{1}{Z_{\mathrm{ph}}}\int\mathcal{D}[\bar{\vec{f}},\vec{f}]\,e^{-\bar{\vec{f}}\cdot M_0\vec{f}+\frac1\hbar\tilde{\bJ}\cdot\bF}
    \\
    =e^{\frac1{2\hbar}\bJ\cdot\cW\cdot\bJ+\frac{i}{\hbar}\boldsymbol{\vartheta}\cdot\mathsf{P}_A\cW\cdot\bJ-\frac1{2\hbar}\boldsymbol{\vartheta}\cdot\cW_{AA}\cdot\boldsymbol{\vartheta}},
\end{multline}
where $\mathsf{P}_A\cW$ is the $A$ row of $\cW$ and $\cW_{AA}\equiv\mathsf{P}_A\cW\mathsf{P}_A^{\mathrm{T}}=\cW_T^p$. The remaining integral over $\boldsymbol{\vartheta}$ is a real Gaussian with kernel $(\bLam^{-1}+\cW_{AA})/\hbar$ and source $(i/\hbar)\mathsf{P}_A\cW\cdot\bJ$:
\begin{multline}\label{eq:chi_integral}
    \frac{1}{\mathcal{N}_\vartheta}\int\mathcal{D}\boldsymbol{\vartheta}\,e^{-\frac{1}{2\hbar}\boldsymbol{\vartheta}\cdot(\bLam^{-1}+\cW_{AA})\cdot\boldsymbol{\vartheta}+\frac{i}{\hbar}\boldsymbol{\vartheta}\cdot\mathsf{P}_A\cW\cdot\bJ}
    \\
    =\det\big(\mathbb{I}+\bLam\cW_{AA}\big)^{-1/2}
    \\
    \times\exp\Big[-\frac{1}{2\hbar}\bJ\cdot\cW\mathsf{P}_A^{\mathrm{T}}\big(\bLam^{-1}+\cW_{AA}\big)^{-1}\mathsf{P}_A\cW\cdot\bJ\Big].
\end{multline}
The determinant is the ratio $\det(\bLam^{-1}+\cW_{AA})^{-1/2}/\det(\bLam^{-1})^{-1/2}$. Using the push-through identity $(\bLam^{-1}+\cW_{AA})^{-1}=\bLam(\mathbb{I}+\cW_{AA}\bLam)^{-1}$, $\bLam^{-1}$ disappears from the final result. Combining \autoref{eq:HS_dia}, \autoref{eq:HS_after_field} and \autoref{eq:chi_integral}, the trace over the field of $e^{-S_{\mathrm{f}}/\hbar}$, where
\begin{equation}\label{eq:S_field}
    \frac{S_{\mathrm{f}}}{\hbar}=\bar{\vec{f}}\cdot M_0\vec{f}+\frac{1}{2\hbar}\vec{A}^\perp\cdot\bLam\cdot\vec{A}^\perp-\frac1\hbar\bJ\cdot\bF
\end{equation}
is the field-dependent part of \autoref{eq:full_action}, is
\begin{equation}\label{eq:field_trace_final}
    \frac{1}{Z_{\mathrm{ph}}}\int\mathcal{D}[\bar{\vec{f}},\vec{f}]\,e^{-S_{\mathrm{f}}/\hbar}
    =\det\big(\mathbb{I}+\cW_{AA}\bLam\big)^{-1/2}\;e^{\frac1{2\hbar}\bJ\cdot\cW^\Lambda\cdot\bJ},
\end{equation}
with the dressed kernel
\begin{multline}\label{eq:dressed_kernel}
    \cW^{\Lambda}=\cW-\cW\mathsf{P}_A^{\mathrm{T}}\,\bLam\big(\mathbb{I}+\cW_{AA}\bLam\big)^{-1}\mathsf{P}_A\cW
    \\
    =\big(\mathbb{I}+\cW\mathsf{P}_A^{\mathrm{T}}\bLam\mathsf{P}_A\big)^{-1}\cW.
\end{multline}
The second form follows from the Woodbury (push-through) identity $(\mathbb{I}+UV)^{-1}=\mathbb{I}-U(\mathbb{I}+VU)^{-1}V$, which can be checked by multiplying both sides by $\mathbb{I}+UV$, with $U=\cW\mathsf{P}_A^{\mathrm{T}}$ and $V=\bLam\mathsf{P}_A$, together with $(\mathbb{I}+\bLam\cW_{AA})^{-1}\bLam=\bLam(\mathbb{I}+\cW_{AA}\bLam)^{-1}$. The matrix $\mathsf{P}_A^{\mathrm{T}}\bLam\mathsf{P}_A$ has a single nonzero block, $\bLam$, in the $\hat{\vec{j}}_{\mathrm{p}}$--$\hat{\vec{j}}_{\mathrm{p}}$ entry: the diamagnetic response of the microscopic system acts as a mass term for the transverse field and modifies only the blocks of the kernel that involve it. Since all kernels are diagonal in Matsubara space (see below), \autoref{eq:dressed_kernel} holds for every Matsubara frequency, with $\cW\to\cW(i\nu_m)$.

All kernels are invariant under translations in imaginary time and are therefore diagonal in Matsubara space: the determinant factorizes as $\prod_m\det[\mathbb{I}+\cW_{AA}(i\nu_m)\bLam]$, and products of two fields with a kernel read $X\cdot K\cdot Y=(\hbar\beta)^{-1}\sum_mX(-i\nu_m)\cdot K(i\nu_m)\cdot Y(i\nu_m)$. One subtlety concerns the first-order term of the logarithm of the determinant, $\frac12\mathrm{Tr}[\cW_{AA}\bLam]\propto\int\nd\,\langle\vec{A}^\perp(\tau)\cdot\vec{A}^\perp(\tau)\rangle_0$, an equal-time contraction. In the time-sliced path integral it takes its normal-ordered value (thermal photons only), whereas the symmetric Matsubara sum, $(\hbar\beta)^{-1}\sum_m2\omega/(\omega^2+\nu_m^2)=1+2n_B(\omega)$, also contains the vacuum contribution. Writing the determinant with symmetric Matsubara sums thus requires subtracting the vacuum term explicitly, which leads to $S_{\mathrm{det}}$ in \autoref{eq:Sdet} below.

\emph{Diamagnetic contributions to the effective action.} Collecting \autoref{eq:full_action} and \autoref{eq:field_trace_final}, and writing $\det(\mathbb{I}+\cW_{AA}\bLam)^{-1/2}=e^{-S_{\mathrm{det}}/\hbar}$, we arrive at \autoref{eq:partition} and \autoref{eq:Seff_general}, with the cavity-mediated action
\begin{equation}\label{eq:full_cavity_interaction}
    S_{\mathrm{cav}}^{\mathrm{int}} = -\frac{1}{2\hbar\beta}\sum_{m}\bJ_{-m}\cdot\cW^{\Lambda}_m\cdot\bJ_{m}+S_{\mathrm{dia}}.
\end{equation}
The diamagnetic coupling thus dresses the interaction kernel, \autoref{eq:dressed_kernel}, and adds the contribution
\begin{equation}\label{eq:Sdia}
    S_{\mathrm{dia}}=S_{\mathrm{ren}}+S_{\mathrm{det}},
\end{equation}
which collects the diamagnetic terms that do not involve the generalized current. It contains two terms. The first is the action of the one-body operator $\hat V_{\mathrm{ren}}$, \autoref{eq:Vren},
\begin{equation}\label{eq:Sren}
    S_{\mathrm{ren}}=\int_0^{\hbar\beta}d\tau\,V_{\mathrm{ren}}(\tau),
\end{equation}
where $V_{\mathrm{ren}}(\tau)$ follows from \autoref{eq:Vren} by replacing $\hat n_{\mathrm{d}}(\vec{r})$ with the corresponding field $n_{\mathrm{d}}(\vec{r},\tau)$ of the microscopic system. It is generated by normal ordering, is proportional to the vacuum fluctuations of the vector potential, \autoref{eq:A2_vacuum}, and renormalizes the energy of the individual charges. The second is the field determinant,
\begin{multline}\label{eq:Sdet}
    S_{\mathrm{det}}=\frac{\hbar}{2}\sum_m\mathrm{Tr}\ln\!\big[\mathbb{I}+\cW_T^{p}(i\nu_m)\bLam\big]
    \\
    -\hbar\beta\!\int\! d^3r\,\nd(\vec{r})\,\lbra{\mathrm{ph}}{0}\big[\hat{\vec{A}}^\perp(\vec{r})\big]^2\ket{0}_{\mathrm{ph}},
\end{multline}
where the trace includes spatial integration and Cartesian indices. The logarithmic term represents the change of the free energy of the field induced by the diamagnetic response of the microscopic system, reducing to the corresponding zero-point-energy contribution at zero temperature. The subtraction removes the vacuum contribution already included in $S_{\mathrm{ren}}$: the first-order term of the logarithm, evaluated with the symmetric Matsubara sum, is $\hbar\beta\int d^3r\,\nd\,\langle[\hat{\vec{A}}^\perp]^2\rangle_{T}$, the thermal expectation value of the non-normal-ordered operator, so that, to first order in $\bLam$, $S_{\mathrm{det}}=\hbar\beta\int d^3r\,\nd\,\langle{:}[\hat{\vec{A}}^\perp]^2{:}\rangle_{T}$, which vanishes at $T=0$. Hence, if the normal-ordered part of the diamagnetic term is neglected ($\bLam\to0$), $\cW^\Lambda\to\cW$ and $S_{\mathrm{det}}\to0$, but $S_{\mathrm{dia}}\to S_{\mathrm{ren}}$ survives: the vacuum part of the diamagnetic term is not removed by this approximation. More generally, $S_{\mathrm{dia}}=S_{\mathrm{ren}}+\mathcal{O}(\bLam^2)$ at $T=0$. The diamagnetic dressing leaves the instantaneous longitudinal term unchanged, since $\cW\mathsf{P}_A^{\mathrm{T}}$ and $\mathsf{P}_A\cW$ do not contain the $EE$ block, so that the cancellation of the bare Coulomb interaction also holds for the full action:
\begin{equation}\label{eq:Seff_cancel}
    S_{\mathrm{q}}^{\mathrm{int}}+S_{\mathrm{cav}}^{\mathrm{int}}=-\frac{1}{2\hbar\beta}\sum_{m}\bJ_{-m}\cdot\bar{\cW}^{\Lambda}_m\cdot\bJ_{m}+S_{\mathrm{dia}}.
\end{equation}
Here, $\bar{\cW}^{\Lambda}=(\mathbb{I}+\bar{\cW}\mathsf{P}_A^{\mathrm{T}}\bLam\mathsf{P}_A)^{-1}\bar{\cW}$ is obtained from $\cW^{\Lambda}$ by removing the same instantaneous longitudinal term as in \autoref{eq:Seff_linear_cancel}. Without the diamagnetic coupling, $S_{\mathrm{dia}}=0$ and $\cW^\Lambda=\cW$, and \autoref{eq:full_cavity_interaction} reduces to the result of the linear coupling (\autoref{app:B-lin}).

\subsection{\label{app:B-3}Kernels of the effective action in closed form}

Here we evaluate the frequency integral in \autoref{eq:W_spectral} in closed form. Throughout, $z$ denotes a complex frequency, $\omega$ a real frequency, and $\nu$ a real number that labels the points $z=i\nu$ of the imaginary axis. The derivation relies on the analytic properties of the Green tensor~\cite{CarlosJ2024}: (P1) $\vec{G}(\vec{r},\vec{r}',z)$ is analytic in the upper half of the complex frequency plane; (P2) it obeys the Schwarz reflection principle, $\vec{G}(\vec{r},\vec{r}',-z^*)=\vec{G}^*(\vec{r},\vec{r}',z)$, so that $\vec{G}(i\nu)$ is real for $\nu>0$; (P3) its only possible singularity on the real axis is at $\omega=0$, where ${}^\parallel\vec{G}^\parallel$ has a second-order pole, ${}^\parallel\vec{G}^\perp$ and ${}^\perp\vec{G}^\parallel$ have at most first-order poles, and ${}^\perp\vec{G}^\perp$ is regular; and (P4) the medium becomes transparent at high frequencies, $\lim_{|z|\to\infty}z^2\vec{G}(\vec{r},\vec{r}',z)/c^2=-\boldsymbol{\delta}(\vec{r}-\vec{r}')$ in the upper half-plane.

Because of (P3), the naive Kramers--Kronig relation $\vec{G}(z)=\pi^{-1}\int d\omega\,\GAH(\omega)/(\omega-z)$ does not hold; for ${}^\parallel\vec{G}^\parallel$ the integrand is not even integrable at $\omega=0$. However, every block in \autoref{eq:Gamma_table} has the form $\boldsymbol{\Gamma}_{ab}(\omega)=\kappa_{ab}\,c_{ab}(\omega)\,\mathcal{P}_a\GAH(\omega)\mathcal{P}_b^{\prime}$, with $\mathcal{P}_E={}^\parallel$, $\mathcal{P}_A={}^\perp$ and $\mathcal{P}_B=\overrightarrow\nabla\times$ acting on the first argument, and $\mathcal{P}_b^{\prime}$ the corresponding operations acting on the second argument, ${}^\parallel$, ${}^\perp$ and $\times\nablaR$. Here,
\begin{equation}\label{eq:kappa}
    \kappa_{ab}=\begin{cases} i & (EA,\,EB),\\ -i & (AE,\,BE),\\ 1 & \text{otherwise},\end{cases}
\end{equation}
and
\begin{equation}\label{eq:regularizers}
    c_{ab}(z)=\begin{cases} z^2 & (EE),\\ z & (EA,\,EB,\,AE,\,BE),\\ 1 & (AA,\,AB,\,BA,\,BB).\end{cases}
\end{equation}
The factors $c_{ab}(z)$ cancel precisely the poles of the corresponding projections of $\vec{G}$, so that the functions $\Phi_{ab}(z)\equiv\kappa_{ab}c_{ab}(z)\,\mathcal{P}_a\vec{G}(z)\mathcal{P}_b^{\prime}$ and $\tilde\Phi_{ab}(z)\equiv\kappa_{ab}c_{ab}(z)\,\mathcal{P}_a\vec{G}(z^*)^\ddagger\mathcal{P}_b^{\prime}$ are analytic in the upper and lower half-planes, respectively, continuous up to the real axis including $\omega=0$, and tend to constants at infinity. The analyticity of $\tilde\Phi_{ab}$ follows from (P2), which gives $[\vec{G}(\vec{r},\vec{r}',z^*)]^\ddagger=\vec{G}^{\mathrm{T}}(\vec{r}',\vec{r},-z)$. By (P4), the only nonzero asymptotes are $\Phi_{EE,\infty}=\tilde\Phi_{EE,\infty}=-c^2\boldsymbol{\delta}^\parallel$. On the real axis, $z^*=z=\omega$, and the definition of $\GAH$ gives
\begin{equation}\label{eq:GAH_blocks}
    \boldsymbol{\Gamma}_{ab}(\omega)=\frac{1}{2i}\big[\Phi_{ab}(\omega)-\tilde\Phi_{ab}(\omega)\big].
\end{equation}

\emph{Lemma.} Let $\Phi$ and $\tilde\Phi$ be analytic in the upper and lower half-planes, respectively, continuous up to the real axis including $\omega=0$, and tend to constants $\Phi_\infty$ and $\tilde\Phi_\infty$ at infinity. Then, for real $\nu\neq0$,
\begin{multline}\label{eq:lemma}
    \frac{1}{2\pi i}\int_{-\infty}^\infty d\omega\,\frac{\Phi(\omega)-\tilde\Phi(\omega)}{\omega-i\nu}
    \\
    =\Theta(\nu)\Phi(i\nu)+\Theta(-\nu)\tilde\Phi(i\nu)-\tfrac12\big(\Phi_{\infty}+\tilde\Phi_{\infty}\big),
\end{multline}
and the average of the values for $\nu\to0^+$ and $\nu\to0^-$ at $\nu=0$. \emph{Proof:} close the contour of the $\Phi$ term in the upper half-plane and that of the $\tilde\Phi$ term in the lower half-plane, where each of them is analytic. Cauchy's formula gives the pole contributions at $\omega=i\nu$, while the large semicircles contribute $-i\pi\Phi_{\infty}$ and $-i\pi\tilde\Phi_{\infty}$, respectively. For $\nu=0$, the pole lies on the real axis and the integral is understood as a principal value. The pole is then excluded by a small semicircle around $\omega=0$, in the upper half-plane for the $\Phi$ term and in the lower half-plane for the $\tilde\Phi$ term, and each of these semicircles contributes half of the corresponding residue, $\frac12\Phi(0)$ and $\frac12\tilde\Phi(0)$, i.e., the average of both lines. Continuity at $\omega=0$ is essential: a pole at the origin would add residue terms, and a second-order pole would make the integral ill-defined. $\square$

We start from the integral over the whole real axis in \autoref{eq:W_spectral}, $\cW_{ab}(i\nu)=(\pi\varepsilon_0c^2)^{-1}\int_{-\infty}^\infty d\omega\,\boldsymbol{\Gamma}_{ab}(\omega)/(\omega-i\nu)$. Applying the lemma with $\Phi=\Phi_{ab}$ and $\tilde\Phi=\tilde\Phi_{ab}$, and introducing the Matsubara Green tensor
\begin{equation}\label{eq:matsubara_G}
    \fG(\vec{r},\vec{r}';i\nu)=\begin{cases}\vec{G}(\vec{r},\vec{r}';i\nu), & \nu>0,\\ \vec{G}^{\mathrm{T}}(\vec{r}',\vec{r};-i\nu), & \nu<0,\end{cases}
\end{equation}
(with the average of both lines at $\nu=0$, understood after multiplication by $c_{ab}$), where $\vec{G}^{\mathrm{T}}(\vec{r}',\vec{r};-i\nu)=[\vec{G}(\vec{r},\vec{r}';-i\nu)]^\ddagger$ since $\vec{G}(-i\nu)$ is real for $\nu<0$, we obtain the uniform result $\cW_{ab}(i\nu)=(\varepsilon_0c^2)^{-1}\kappa_{ab}c_{ab}(i\nu)\,\mathcal{P}_a\fG(i\nu)\mathcal{P}_b^{\prime}+\delta_{aE}\delta_{bE}\,\boldsymbol{\delta}^\parallel/\varepsilon_0$, i.e.,
\begin{subequations}\label{eq:effective_couplings}
    \begin{align}
        \cW_L(\vec{r},\vec{r}';i\nu) &= \frac{1}{\varepsilon_0}\boldsymbol{\delta}^{\parallel}(\vec{r}-\vec{r}')-\frac{\nu^2}{\varepsilon_0c^2}\,{}^\parallel\fG^\parallel(\vec{r},\vec{r}';i\nu),
        \\
        \cW_T^{p}(\vec{r},\vec{r}';i\nu) &= \frac{1}{\varepsilon_0c^2}\,{}^\perp\fG^\perp(\vec{r},\vec{r}';i\nu),
        \\
        \cW_T^{s}(\vec{r},\vec{r}';i\nu) &= \frac{1}{\varepsilon_0c^2}\,\overrightarrow\nabla\times\fG(\vec{r},\vec{r}';i\nu)\times\nablaR,
        \\
        \cW_{LT}^{p}(\vec{r},\vec{r}';i\nu) &= -\frac{\nu}{\varepsilon_0c^2}\,{}^\parallel\fG^\perp(\vec{r},\vec{r}';i\nu),
        \\
        \cW_{TL}^{p}(\vec{r},\vec{r}';i\nu) &= +\frac{\nu}{\varepsilon_0c^2}\,{}^\perp\fG^\parallel(\vec{r},\vec{r}';i\nu),
        \\
        \cW_{LT}^{s}(\vec{r},\vec{r}';i\nu) &= -\frac{\nu}{\varepsilon_0c^2}\,{}^\parallel\fG(\vec{r},\vec{r}';i\nu)\times\nablaR,
        \\
        \cW_{TL}^{s}(\vec{r},\vec{r}';i\nu) &= +\frac{\nu}{\varepsilon_0c^2}\,\overrightarrow\nabla\times\fG^\parallel(\vec{r},\vec{r}';i\nu),
        \\
        \cW_{T}^{ps}(\vec{r},\vec{r}';i\nu) &= \frac{1}{\varepsilon_0c^2}\,{}^\perp\fG(\vec{r},\vec{r}';i\nu)\times\nablaR,
        \\
        \cW_{T}^{sp}(\vec{r},\vec{r}';i\nu) &= \frac{1}{\varepsilon_0c^2}\,\overrightarrow\nabla\times\fG^\perp(\vec{r},\vec{r}';i\nu).
    \end{align}
\end{subequations}
These expressions hold for general nonreciprocal media, for which the components with $\nu>0$ and $\nu<0$ involve $\vec{G}(\vec{r},\vec{r}')$ and $\vec{G}^{\mathrm{T}}(\vec{r}',\vec{r})$, respectively; this is the origin of the combinations $\vec{G}\pm\vec{G}^{\mathrm{T}}$ found in the static couplings of Ref.~\cite{CarlosJ2024}. In reciprocal media, $\fG(i\nu)=\vec{G}(i|\nu|)$, the diagonal blocks are even in $\nu$ and the mixed blocks are odd. By construction, $\cW_{ab}(\vec{r},\vec{r}';i\nu)=\cW_{ba}^{\mathrm{T}}(\vec{r}',\vec{r};-i\nu)$, as required by the symmetrized form of the action. The only instantaneous term in any block is $\boldsymbol{\delta}^\parallel/\varepsilon_0$ in $\cW_L$, which stems from the large-frequency arcs of the lemma and is thus the high-frequency limit (P4) of the Green tensor. It is the counterpart of the term $i\pi c^2\boldsymbol{\delta}$ that cancels the polarization self-energy in the multipolar treatment of Ref.~\cite{CarlosJ2024}, and, in the present minimal-coupling picture, it cancels the bare Coulomb interaction, as discussed in the main text. The zero-frequency components reproduce the electrostatic and magnetostatic couplings of Ref.~\cite{CarlosJ2024}; for example, $\frac12\cW_L(0)=\frac{1}{4\varepsilon_0c^2}[\omega^2\vec{G}+\omega^2\vec{G}^{\mathrm{T}}]^\parallel_{\omega=0}+\frac{1}{2\varepsilon_0}\boldsymbol{\delta}^\parallel$, with $\vec{G}^{\mathrm{T}}$ evaluated at transposed positions.

\emph{Near-field scaling of the kernel blocks.} In the main text (Sec.~\ref{sec:2C}), we keep only the longitudinal block of the kernel for subwavelength cavities. Here we justify this approximation by estimating the relative size of the blocks of \autoref{eq:effective_couplings}. We denote by $d$ the characteristic length of the problem, i.e., the distance between the charges and the cavity materials or the length scale on which the charge density varies, and by $\lambdabar_\nu=c/\nu$ the reduced wavelength of a cavity excitation of frequency $\nu$. The subwavelength, or near-field, regime is $d\ll\lambdabar_\nu/\sqrt{\varepsilon}$, i.e., $\sqrt{\varepsilon}\,\nu d/c\ll1$, with $\varepsilon$ the permittivity of the medium that hosts the charges. In this regime, the longitudinal projection of the Green tensor is enhanced: it describes the electrostatic field of a point dipole, ${}^\parallel\vec{G}^\parallel(i\nu)\sim c^2/(\varepsilon\nu^2d^3)$ [for a homogeneous medium, this follows from \autoref{eq:connection_bulk}; see \autoref{app:B-4} for general media]. In contrast, the transverse and mixed projections, ${}^\perp\vec{G}^\perp$, ${}^\parallel\vec{G}^\perp$ and ${}^\perp\vec{G}^\parallel$, are at most of order $1/d$, as for the vector potential of a quasistatic current distribution, and each curl adds a factor $1/d$. The mixed projections vanish in homogeneous isotropic media, but not in general: they are nonzero in the presence of interfaces and also in homogeneous anisotropic media. Hence
\begin{gather}
    \cW_L\sim\frac{1}{\varepsilon_0\varepsilon d^3},\quad\cW^p_T\sim\frac{1}{\varepsilon_0c^2d},\quad\cW^s_T\sim\frac{1}{\varepsilon_0c^2d^3},\nonumber
    \\
    \cW^p_{LT},\cW^p_{TL}\sim\frac{\nu}{\varepsilon_0c^2d},\qquad\cW^s_{LT},\cW^s_{TL}\sim\frac{\nu}{\varepsilon_0c^2d^2},\nonumber
    \\
    \cW^{ps}_T,\cW^{sp}_T\sim\frac{1}{\varepsilon_0c^2d^2}.\label{eq:block_scaling}
\end{gather}
These blocks couple different components of the generalized current. For a charge density $\rho$ that fluctuates on the length scale $d$ at frequency $\nu$, the longitudinal polarization follows from $\overrightarrow\nabla\cdot\vec{P}^\parallel=-\rho$, $|\vec{P}^\parallel|\sim\rho d$, while charge conservation, $\partial_t\rho+\overrightarrow\nabla\cdot\vec{j}=0$, fixes the current, $|\vec{j}_{\mathrm{p}}|\sim\nu|\vec{P}^\parallel|\sim\rho v$, with $v\sim\nu d$ the typical velocity of the charges. The spin current, i.e., the curl-free source of the magnetization, is $|\vec{j}_{\mathrm{s}}|\sim\frac{|g|}{4}\rho\hbar/m=\frac{|g|}{4}\rho\,c\,\lambdabar_C$, with $\lambdabar_C=\hbar/mc$ the reduced Compton wavelength and $g$ the spin $g$ factor. For conduction electrons in a crystal, the spin moment is $g^*\mu_B/2$, with the band $g$ factor $g^*$ and the bare Bohr magneton $\mu_B=e\hbar/2m_e$~\cite{RothLaxZwerdling1959}, so that $m=m_e$ in $\lambdabar_C$ even when the orbital motion is described by an effective mass $m^*$. With the volume integrals contributing equally to all terms, the ratios to the longitudinal contribution, $\vec{P}^\parallel\cdot\cW_L\cdot\vec{P}^\parallel\sim\rho^2/(\varepsilon_0\varepsilon d)$ per unit volume (here $\cW_L$ stands for the total longitudinal interaction, i.e., the bare Coulomb interaction plus the cavity-mediated term, which together give the Coulomb interaction screened by the medium), are $\varepsilon(\nu d/c)^2\sim\varepsilon(v/c)^2=\varepsilon(d/\lambdabar_\nu)^2$ for the paramagnetic blocks, $\varepsilon(g\lambdabar_C/4d)^2$ for the spin block, and products of these two small factors for the mixed spin blocks. For the paramagnetic blocks,
\begin{multline}\label{eq:transverse_estimate}
    \frac{\vec{j}_{\mathrm{p}}\cdot\cW^p_T\cdot\vec{j}_{\mathrm{p}}}{\vec{P}^\parallel\cdot\cW_L\cdot\vec{P}^\parallel}\lesssim\frac{\vec{P}^\parallel\cdot\cW^p_{LT}\cdot\vec{j}_{\mathrm{p}}}{\vec{P}^\parallel\cdot\cW_L\cdot\vec{P}^\parallel}
    \\
    \sim\varepsilon\Big(\frac{\nu d}{c}\Big)^2\sim\varepsilon\Big(\frac{v}{c}\Big)^2 ,
\end{multline}
i.e., the total longitudinal interaction exceeds the mixed and transverse ones by a factor of order $c^2/(\varepsilon\nu^2d^2)$. The suppression thus has two origins: the near field of the Green tensor is dominated by its longitudinal part, \autoref{eq:block_scaling}, and the transverse and mixed blocks couple currents, which are smaller than the corresponding polarizations by the velocity of the charges. As for the Breit interaction between charges in free space~\cite{Breit1929}, the magnetic interaction between currents is suppressed with respect to the Coulomb interaction between the corresponding charges by the square of their velocity over $c$, and each spin acts as a current loop of size $\sim\lambdabar_C$. The transverse couplings are therefore small because $d$ lies between two lengths, $\lambdabar_C\ll d\ll\lambdabar_\nu/\sqrt{\varepsilon}$. Both small parameters are squares of a velocity over $c$: $v\sim\nu d$ for the orbital currents, and $\hbar/md=c\lambdabar_C/d$, the velocity scale of a charge confined to $d$, for the spins. For the 2DEG of Sec.~\ref{sec:3}, with $d\sim30$~nm, $\hbar\nu\lesssim10$~meV, $v\sim v_F\approx2\times10^5$~m/s, $\varepsilon\simeq\varepsilon_{0,b}=12.9$ for the GaAs background, $\lambdabar_C=3.86\times10^{-4}$~nm and $|g^*|\simeq0.44$, we find $\varepsilon_{0,b}(\nu d/c)^2\sim3\times10^{-5}$, $\varepsilon_{0,b}(v_F/c)^2\sim6\times10^{-6}$ and $\varepsilon_{0,b}(g^*\lambdabar_C/4d)^2\sim3\times10^{-11}$. At the largest distance considered, $z_0=100$~nm, i.e., $d\sim200$~nm, and for the same $\hbar\nu=10$~meV, which lies above the relevant 2D plasmon energy at this distance ($\approx3$~meV), $\varepsilon_{0,b}(\nu d/c)^2\sim1.3\times10^{-3}$, since $\lambdabar_\nu\approx20~\mu$m: the 2DEG remains deep in the subwavelength regime.

These estimates are upper bounds, and the actual ratios can contain additional geometric factors. In particular, the estimate for $\cW^p_T$ applies to its bulk part, which is cavity independent and renormalizes the mass of the charges as outside the cavity. Its cavity-induced (scattering) part can be much smaller than the mixed block. For a planar interface between nonmagnetic media of permittivities $\varepsilon$ and $\varepsilon_s$, the scattering part of the transverse block is proportional to the near-field reflection coefficient of $s$-polarized waves, $r_s\simeq(\varepsilon-\varepsilon_s)\nu^2/(4q_\parallel^2c^2)$, so that $\vec{j}_{\mathrm{p}}\cdot\cW^{p(s)}_T\cdot\vec{j}_{\mathrm{p}}/\vec{P}^\parallel\cdot\cW^{(s)}_L\cdot\vec{P}^\parallel\sim\varepsilon(\nu d/c)^2|r_s|$, i.e., of fourth order in $\nu d/c$. We have verified these estimates with an exact solution of the planar Maxwell problem of Sec.~\ref{sec:3} at $q_\parallel=1/2z_0$, $z_0=15$~nm and $\hbar\nu=10$~meV, for all substrates considered there: relative to the cavity-induced longitudinal term, the mixed term is $\approx1.5\times10^{-5}$, while the transverse term ranges from $\sim10^{-10}$ for the polar substrates to $\sim3\times10^{-7}$ for the metallic substrate, where eddy currents increase $|r_s|$ to a few percent. The general hierarchy of the subwavelength regime is thus: the total longitudinal interaction exceeds the mixed one by a factor $\sim c^2/(\varepsilon\nu^2d^2)$, and the cavity-induced transverse one by at least this factor. In magnetoelectric media, the mixed projections acquire a pole at $\omega=0$~\cite{CarlosJ2024}, which is absent otherwise (\autoref{app:B-4}), and the mixed blocks contain magnetoelectric contributions that remain finite for $\nu\to0$. Their ratio to the longitudinal interaction is of order $|\boldsymbol{\zeta}|\nu d/c$, i.e., they are suppressed by a single power of the velocity of the charges over $c$, times the magnetoelectric susceptibility.

\emph{Size of the diamagnetic contributions in the subwavelength regime.} The diamagnetic dressing of the longitudinal block, $\cW^{\Lambda}_L-\cW_L=-\cW_{LT}^p\bLam(\mathbb{I}+\cW_T^p\bLam)^{-1}\cW_{TL}^p$ [\autoref{eq:field_trace_final}], requires the conversion of longitudinal into transverse fields and back, which only the cavity boundaries can provide, since a homogeneous isotropic medium does not mix both sectors. A quasistatic estimate gives
\begin{equation}\label{eq:dia_estimate}
    \frac{\big|\cW^{\Lambda}_L-\cW_L\big|}{|\cW_L|}\sim\varepsilon\Big(\frac{\nu d}{c}\Big)^{2}\frac{d}{\ell_{\mathrm{d}}},
\end{equation}
where, for a 2D system of carrier density $n_{\mathrm{el}}$ and effective mass $m^*$, $\ell_{\mathrm{d}}=\varepsilon_0m^*c^2/(n_{\mathrm{el}}e^2)$ is the length scale on which the electrons dress the transverse field (the 2D analogue of the London penetration depth).   In a homogeneous isotropic medium, ${}^\parallel\vec{G}^{(0)\perp}=0$, so the correction is of second order in the scattering Green tensor. With the scalings of \autoref{eq:block_scaling}, for a 2D electron gas, $\bLam=(n_{\mathrm{el}}e^2/m^*)\delta(z-z_0)$, and an integral over the sheet contributes an area $\sim d^2$, which leads to \autoref{eq:dia_estimate} with $\cW^p_T\bLam\sim d/\ell_{\mathrm{d}}$. For $n_{\mathrm{el}}=2\times10^{11}$~cm$^{-2}$ and $m^*=0.067m_e$, $\ell_{\mathrm{d}}\approx0.95$~mm. For $d=30$~nm and $\varepsilon\simeq\varepsilon_{0,b}$, $\varepsilon(\nu d/c)^2d/\ell_{\mathrm{d}}\approx9\times10^{-10}$ at $\hbar\nu=10$~meV and $9\times10^{-8}$ at $\hbar\nu=0.1$~eV, whereas the response of the 2DEG is appreciable only for $\hbar\nu\lesssim$ tens of meV. In magnetoelectric media, the factor $\varepsilon(\nu d/c)^2$ is replaced by a factor of the order of the square of the magnetoelectric susceptibility, but the suppression $d/\ell_{\mathrm{d}}$ remains.

\subsection{\label{app:B-4} On the connection between the dyadic Green tensor and the scalar Green function}

In this appendix, we connect the purely longitudinal part of the dyadic Green tensor, which dominates the quasistatic (nonretarded, $c\to\infty$) limit relevant for subwavelength cavities, to the scalar Green function $\mathrm{g}$ that solves the frequency-dependent Poisson equation. We consider general media, including cross magnetoelectric susceptibilities, with the conductivity tensor of \autoref{eq:Q_ME}. Recall that we use the Coulomb gauge, $\overrightarrow\nabla\cdot\vec{A}(\vec{r})=0$.

The derivation relies on an elementary property of longitudinal fields. For a vector field $\vec{v}(\vec{r})$ that decays at infinity, the longitudinal part is fixed by the divergence, $\vec{v}^\parallel=\overrightarrow\nabla\Delta^{-1}(\overrightarrow\nabla\cdot\vec{v})$, where $\Delta^{-1}$ is the inverse Laplacian with decaying boundary conditions, $\Delta^{-1}\delta(\vec{r}-\vec{r}')=-1/(4\pi|\vec{r}-\vec{r}'|)$, and the transverse part is $\vec{v}^\perp=\vec{v}-\vec{v}^\parallel$. Equivalently, in reciprocal space, $\vec{v}^\parallel(\vec{k})=\hat{\vec{k}}\,[\hat{\vec{k}}\cdot\vec{v}(\vec{k})]$ and $\vec{v}^\perp(\vec{k})=\vec{v}(\vec{k})-\hat{\vec{k}}\,[\hat{\vec{k}}\cdot\vec{v}(\vec{k})]$, with $\hat{\vec{k}}=\vec{k}/k$: the longitudinal (transverse) part is the component of the Fourier transform parallel (perpendicular) to the wavevector, and the longitudinal delta function is the inverse Fourier transform of $\hat{\vec{k}}\otimes\hat{\vec{k}}$. In real space, it reads
\begin{equation}\label{eq:delta_long}
    \boldsymbol{\delta}^\parallel(\vec{r}-\vec{r}')=\overrightarrow\nabla\otimes\overrightarrow\nabla'\,\frac{1}{4\pi|\vec{r}-\vec{r}'|}.
\end{equation}
Applying this property to the first index of a tensor kernel, the left divergence of an equation determines its left-longitudinal projection.

\subsubsection{Connection in bulk media}

We start with an infinitely extended homogeneous medium of scalar permittivity $\varepsilon(\omega)$ and permeability $\mu(\omega)$, where only the bulk Green tensor contributes, $\vec{G}=\vec{G}^{(0)}$. In this case, the Coulomb gauge eliminates the vector potential from Gauss's law, $\overrightarrow\nabla\cdot[\varepsilon(\omega)\vec{E}]=\rho_{\mathrm{ext}}/\varepsilon_0$, since $\overrightarrow\nabla\cdot[\varepsilon(\omega)i\omega\vec{A}]=i\omega\varepsilon(\omega)\overrightarrow\nabla\cdot\vec{A}=0$. The scalar potential then obeys the Poisson equation $\overrightarrow\nabla\cdot[\varepsilon(\omega)\overrightarrow\nabla\phi]=-\rho_{\mathrm{ext}}/\varepsilon_0$, whose Green function is defined by
\begin{equation}\label{eq:Poisson_bulk}
    \overrightarrow\nabla\cdot\left[\varepsilon\left(\omega\right)\overrightarrow\nabla \mathrm{g}^{(0)}\left(\vec{r},\vec{r}^{\prime},\omega\right)\right]=-\delta\left(\vec{r}-\vec{r}^{\prime}\right),
\end{equation}
i.e., $\mathrm{g}^{(0)}(\vec{r},\vec{r}',\omega)=1/[4\pi\varepsilon(\omega)|\vec{r}-\vec{r}'|]$. On the other hand, \autoref{eq:helmholtz} reads for bulk media
\begin{multline}\label{eq:helmholtz_bulk}
  \Biggl[\overrightarrow\nabla \times \frac{1}{\mu(\omega)}\overrightarrow\nabla \times
  \\
  -\frac{\omega^2}{c^2}\varepsilon(\omega)\Biggr] \mathbf{G}^{(0)}(\vec{r},\vec{r}',\omega) = \boldsymbol{\delta}(\vec{r}-\vec{r}^\prime ).
\end{multline}
Taking the left divergence of \autoref{eq:helmholtz_bulk}, the curl term vanishes and the homogeneous permittivity can be moved outside the divergence, $-(\omega^2/c^2)\,\varepsilon(\omega)\,\overrightarrow\nabla\cdot\vec{G}^{(0)}=\overrightarrow\nabla\cdot\boldsymbol{\delta}$. By the property above, this fixes the left-longitudinal projection, $-(\omega^2/c^2)\,\varepsilon(\omega)\,{}^\parallel\vec{G}^{(0)}=\boldsymbol{\delta}^\parallel$, which is already longitudinal in its second index. Using \autoref{eq:delta_long} and the explicit form of $\mathrm{g}^{(0)}$, we obtain
\begin{multline}\label{eq:connection_bulk}
    \frac{\omega^2}{c^2}\ ^{\parallel}\vec{G}^{(0)\parallel}\left(\vec{r},\vec{r}^{\prime},\omega\right) =-\frac{\boldsymbol{\delta}^\parallel(\vec{r}-\vec{r}')}{\varepsilon(\omega)}
    \\
    = - \overrightarrow\nabla\otimes\overrightarrow\nabla' \mathrm{g}^{(0)}\left(\vec{r},\vec{r}^{\prime},\omega\right).
\end{multline}
This relation is \emph{exact}: in a homogeneous isotropic medium, the longitudinal and transverse sectors are decoupled, and the longitudinal Green tensor is entirely determined by the scalar Green function. The same argument applies to homogeneous, spatially dispersive media in reciprocal space, with $\varepsilon(\omega)$ replaced by the longitudinal permittivity $\varepsilon_L(\vec{k},\omega)$, and to homogeneous isotropic magnetoelectric media with scalar $\xi$ and $\zeta$, with $\varepsilon(\omega)$ replaced by $\varepsilon-\xi\zeta/\mu$, since the magnetoelectric terms of the Helmholtz equation do not contribute to the longitudinal sector in this case (see \autoref{eq:eps_ME} below).

\subsubsection{Connection in general media}

We now consider general inhomogeneous, nonlocal, anisotropic, nonreciprocal and magnetoelectric media, characterized by $\boldsymbol{\varepsilon}$, $\boldsymbol{\mu}$, $\boldsymbol{\xi}$ and $\boldsymbol{\zeta}$. Inserting \autoref{eq:Q_ME} into \autoref{eq:helmholtz}, the Green tensor obeys~\cite{Buhmann2012}
\begin{equation}\label{eq:helmholtz_ME}
    \Big[\overrightarrow\nabla\times\boldsymbol{\mu}^{-1}\star\overrightarrow\nabla\times-\frac{\omega^2}{c^2}\,\boldsymbol{\mathcal{E}}\Big]\star\vec{G}=\boldsymbol{\delta} ,
\end{equation}
where we have introduced the generalized permittivity operator
\begin{equation}\label{eq:eps_ME}
    \boldsymbol{\mathcal{E}}=\tilde{\boldsymbol{\varepsilon}}+\frac{ic}{\omega}\Big[\overrightarrow\nabla\times\boldsymbol{\mu}^{-1}\star\boldsymbol{\zeta}-\boldsymbol{\xi}\star\boldsymbol{\mu}^{-1}\star\overrightarrow\nabla\times\Big],
\end{equation}
with $\tilde{\boldsymbol{\varepsilon}}=\boldsymbol{\varepsilon}-\boldsymbol{\xi}\star\boldsymbol{\mu}^{-1}\star\boldsymbol{\zeta}$. The second term of $\boldsymbol{\mathcal{E}}$ accounts for the polarization induced by the magnetic field, $\boldsymbol{\xi}\star\boldsymbol{\mu}^{-1}\star\vec{B}$ with $\vec{B}=\overrightarrow\nabla\times\vec{E}/i\omega$, and for the current $\overrightarrow\nabla\times(\boldsymbol{\mu}^{-1}\star\boldsymbol{\zeta}\star\vec{E})$ of the magnetization induced by the electric field. For media without magnetoelectric response, $\boldsymbol{\mathcal{E}}=\tilde{\boldsymbol{\varepsilon}}=\boldsymbol{\varepsilon}$. Since the curl of a longitudinal field vanishes, the longitudinal block of $\boldsymbol{\mathcal{E}}$ is ${}^\parallel\boldsymbol{\mathcal{E}}^\parallel={}^\parallel\tilde{\boldsymbol{\varepsilon}}^\parallel$: $\tilde{\boldsymbol{\varepsilon}}$ is the permittivity that relates the displacement field to a longitudinal electric field at fixed magnetic field, $\vec{D}=\varepsilon_0\tilde{\boldsymbol{\varepsilon}}\star\vec{E}+\varepsilon_0c\,\boldsymbol{\xi}\star\boldsymbol{\mu}^{-1}\star\vec{B}$. The scalar Green function is defined by the frequency-dependent Poisson equation obtained from Gauss's law for the longitudinal field,
\begin{equation}\label{eq:Poisson_general}
    \overrightarrow\nabla\cdot\left[\tilde{\boldsymbol{\varepsilon}}\star\overrightarrow\nabla \mathrm{g}\right]\left(\vec{r},\vec{r}^{\prime},\omega\right)=-\delta\left(\vec{r}-\vec{r}^{\prime}\right).
\end{equation}
Applying $\overrightarrow\nabla'$ to \autoref{eq:Poisson_general} gives $\overrightarrow\nabla\cdot[\tilde{\boldsymbol{\varepsilon}}\star\overrightarrow\nabla\otimes\overrightarrow\nabla'\mathrm{g}]=-\overrightarrow\nabla'\delta(\vec{r}-\vec{r}')$, which fixes the left-longitudinal projection of $\tilde{\boldsymbol{\varepsilon}}\star\overrightarrow\nabla\otimes\overrightarrow\nabla'\mathrm{g}$. Since $\overrightarrow\nabla\otimes\overrightarrow\nabla'\mathrm{g}$ is longitudinal in both indices, we find, with \autoref{eq:delta_long},
\begin{equation}\label{eq:poisson_general_mod}
    {}^\parallel\boldsymbol{\mathcal{E}}^\parallel\star\overrightarrow\nabla\otimes\overrightarrow\nabla'\mathrm{g}=\boldsymbol{\delta}^\parallel .
\end{equation}
In other words, $\overrightarrow\nabla\otimes\overrightarrow\nabla'\mathrm{g}$ is the inverse of ${}^\parallel\boldsymbol{\mathcal{E}}^\parallel={}^\parallel\tilde{\boldsymbol{\varepsilon}}^\parallel$ on the longitudinal subspace.

For the dyadic Green tensor, we split $\vec{G}={}^\parallel\vec{G}+{}^\perp\vec{G}$ according to its first index. The left divergence of \autoref{eq:helmholtz_ME} annihilates the curl term but, in contrast to the bulk case, not the term $\boldsymbol{\mathcal{E}}\star{}^\perp\vec{G}$, since an inhomogeneous or anisotropic medium, or a magnetoelectric response, mixes the longitudinal and transverse sectors. Projecting onto the longitudinal subspace on both sides, we obtain the \emph{exact} relation
\begin{equation}\label{eq:helmholtz_general_mod}
    -\frac{\omega^2}{c^2}\Big[{}^\parallel\boldsymbol{\mathcal{E}}^\parallel\star{}^\parallel\vec{G}^\parallel+{}^\parallel\boldsymbol{\mathcal{E}}^\perp\star{}^\perp\vec{G}^\parallel\Big]=\boldsymbol{\delta}^\parallel ,
\end{equation}
with ${}^\parallel\boldsymbol{\mathcal{E}}^\perp={}^\parallel\tilde{\boldsymbol{\varepsilon}}^\perp-(ic/\omega)\,{}^\parallel(\boldsymbol{\xi}\star\boldsymbol{\mu}^{-1}\star\overrightarrow\nabla\times)^\perp$. The second term describes the conversion of a longitudinal field into a transverse one, and back, by the inhomogeneities of the medium and by its magnetoelectric response. It is treated exactly below, where it gives rise to the correction $\delta\mathrm{g}$ of \autoref{eq:gL_split}. In the quasistatic limit and for media without magnetoelectric response, the near-field expansion of the Green tensor used in \autoref{app:B-3} gives ${}^\parallel\vec{G}^\parallel\sim c^2/(\omega^2d^3)$ and ${}^\perp\vec{G}^\parallel=\mathcal{O}(d^{-1})$, with $d$ the characteristic length, so that, in the absence of inductive resonances, this term is suppressed by a factor $(\omega d/c)^2$ and can be neglected, consistently with the neglect of the transverse sector in Sec.~\ref{sec:2}. For magnetoelectric media, in contrast, ${}^\perp\vec{G}^\parallel$ acquires a pole at $\omega=0$~\cite{CarlosJ2024}. It stems from the term of ${}^\perp\boldsymbol{\mathcal{E}}^\parallel$ proportional to $c/\omega$, \autoref{eq:eps_ME}, as follows from the expression of ${}^\perp\vec{G}^\parallel$ in \autoref{app:B-4c}; without magnetoelectric response, ${}^\perp\vec{G}^\parallel$ is finite at $\omega=0$, unless the permittivity contains a dissipationless static Hall response, which acts in the same way. The second term then contains a static contribution of relative order $|\boldsymbol{\xi}\boldsymbol{\zeta}|/|\boldsymbol{\varepsilon}\boldsymbol{\mu}|$, which is not suppressed in the quasistatic limit (see below). The quasistatic connection derived next then requires, in addition, a weak magnetoelectric response, $|\boldsymbol{\xi}\boldsymbol{\zeta}|\ll|\boldsymbol{\varepsilon}\boldsymbol{\mu}|$. Subtracting \autoref{eq:poisson_general_mod} from \autoref{eq:helmholtz_general_mod}, we then find
\begin{equation}\label{eq:connection_general}
    {}^{\parallel}\boldsymbol{\mathcal{E}}^{\parallel}\star\left[\frac{\omega^2}{c^2}\,{}^{\parallel}\vec{G}^{\parallel}+\overrightarrow\nabla\otimes\overrightarrow\nabla'\mathrm{g}\right]=0 .
\end{equation}

\emph{Invertibility of the longitudinal permittivity.} Equation~\ref{eq:connection_general} implies the desired connection if ${}^\parallel\boldsymbol{\mathcal{E}}^\parallel$ is invertible on the longitudinal subspace. We show this for media without magnetoelectric response, ${}^\parallel\boldsymbol{\mathcal{E}}^\parallel={}^\parallel\boldsymbol{\varepsilon}^\parallel$. The bound derived below follows from the passivity of $\boldsymbol{\varepsilon}$ and does not apply to the subtracted term of $\tilde{\boldsymbol{\varepsilon}}=\boldsymbol{\varepsilon}-\boldsymbol{\xi}\star\boldsymbol{\mu}^{-1}\star\boldsymbol{\zeta}$; it ensures the invertibility of ${}^\parallel\tilde{\boldsymbol{\varepsilon}}^\parallel$ only if this term is small enough, $\|\boldsymbol{\xi}\star\boldsymbol{\mu}^{-1}\star\boldsymbol{\zeta}\|<1$ at imaginary frequencies. At real frequencies, this is not guaranteed in general: the positivity of the absorptive part of the permittivity is not strict in vacuum regions or lossless dielectrics, and it vanishes for $\omega\to0$ in insulators. However, the effective action only requires the Green tensor at imaginary frequencies, $\omega=i\nu$, where invertibility holds for any passive medium. To see this, write $\boldsymbol{\varepsilon}=\boldsymbol{\delta}+\boldsymbol{\chi}$, with $\boldsymbol{\delta}$ the identity kernel of \autoref{eq:helmholtz} and $\boldsymbol{\chi}$ the electric susceptibility, and define the Hermitian and anti-Hermitian parts $\boldsymbol{\chi}_{\mathrm{H}}=(\boldsymbol{\chi}+\boldsymbol{\chi}^\ddagger)/2$ and $\boldsymbol{\chi}_{\mathrm{AH}}=(\boldsymbol{\chi}-\boldsymbol{\chi}^\ddagger)/2i$. Passivity requires $\omega\,\boldsymbol{\chi}_{\mathrm{AH}}(\omega)\geq0$ for all real $\omega$ (absorption for $\omega>0$, and the Schwarz reflection principle for $\omega<0$). Causality, i.e., the analyticity of $\boldsymbol{\chi}$ in the upper half of the complex frequency plane, together with $\boldsymbol{\chi}\to0$ for $|\omega|\to\infty$, gives the spectral representation
\begin{equation}\label{eq:chi_spectral}
    \frac{1}{\pi}\int_{-\infty}^{\infty}d\omega\,\frac{\boldsymbol{\chi}_{\mathrm{AH}}(\omega)}{\omega-i\nu}=\begin{cases}\boldsymbol{\chi}(i\nu), & \nu>0,\\ \boldsymbol{\chi}(-i\nu)^\ddagger, & \nu<0,\end{cases}
\end{equation}
which follows from the lemma of \autoref{app:B-3} with $\Phi(z)=\boldsymbol{\chi}(z)$, $\tilde\Phi(z)=\boldsymbol{\chi}(z^*)^\ddagger$ and vanishing asymptotes. As for the Matsubara Green tensor, the integral reproduces $\boldsymbol{\chi}$ itself only on the positive imaginary axis, which is the case needed here. For conductors, $\boldsymbol{\chi}$ has a simple pole at $\omega=0$, $\boldsymbol{\chi}\simeq i\boldsymbol{\sigma}_0/(\varepsilon_0\omega)$ with $\boldsymbol{\sigma}_0$ the static conductivity, so that $\boldsymbol{\chi}_{\mathrm{AH}}\simeq\boldsymbol{\sigma}_{0,\mathrm{H}}/(\varepsilon_0\omega)$ is not continuous at the origin. In this case, \autoref{eq:chi_spectral} still holds with the integral understood as a principal value, as can be checked directly for the pole term, whose contribution for $\nu>0$ is $\boldsymbol{\sigma}_{0}/(\varepsilon_0\nu)$. For $\nu>0$, the Hermitian part of \autoref{eq:chi_spectral} gives
\begin{equation}\label{eq:eps_imag_positive}
    \boldsymbol{\varepsilon}_{\mathrm{H}}(i\nu)=\boldsymbol{\delta}+\frac{1}{\pi}\int_{-\infty}^{\infty}d\omega\,\frac{\omega\,\boldsymbol{\chi}_{\mathrm{AH}}(\omega)}{\omega^2+\nu^2}\;\geq\;\boldsymbol{\delta},\qquad\nu>0 .
\end{equation}
Here, $\omega\boldsymbol{\chi}_{\mathrm{AH}}(\omega)\geq0$ is regular at $\omega=0$ also for conductors, where it tends to $\boldsymbol{\sigma}_{0,\mathrm{H}}/\varepsilon_0\geq0$, so the bound holds for metals as well; for a Drude metal, $\varepsilon(i\nu)=1+\omega_p^2/[\nu(\nu+\gamma)]>1$. Consequently, for any longitudinal test function $\vec{f}$,
\begin{multline}\label{eq:coercive}
    \mathrm{Re}\int d^3r\int d^3r'\,\vec{f}^{*}(\vec{r})\cdot{}^\parallel\boldsymbol{\varepsilon}^\parallel(\vec{r},\vec{r}',i\nu)\cdot\vec{f}(\vec{r}')
    \\
    \geq\int d^3r\,|\vec{f}(\vec{r})|^2 ,
\end{multline}
i.e., ${}^\parallel\boldsymbol{\varepsilon}^\parallel(i\nu)$ is coercive on the longitudinal subspace. By the Lax--Milgram theorem~\cite{LaxMilgram1954}, it is invertible with a bounded inverse of norm at most one. This bound holds for any passive medium, including vacuum regions, lossless dielectrics, metals, and nonlocal or nonreciprocal materials. Hence, for all $\nu>0$,
\begin{equation}\label{eq:connection_general_final}
    -\frac{\nu^2}{c^2}\ ^{\parallel}\vec{G}^{\parallel}\left(\vec{r},\vec{r}^{\prime},i\nu\right) = - \overrightarrow\nabla\otimes\overrightarrow\nabla'\mathrm{g}\left(\vec{r},\vec{r}^{\prime},i\nu\right),
\end{equation}
within the quasistatic approximation. Since the Matsubara Green tensor at $\nu<0$ follows from its values at $\nu>0$, \autoref{eq:matsubara_G}, this relation determines the longitudinal kernel at all Matsubara frequencies. If needed at real frequencies, \autoref{eq:connection_general_final} follows by analytic continuation, since both sides are analytic in the upper half-plane and coincide on the positive imaginary axis. Introducing the splits $\vec{G}=\vec{G}^{(0)}+\vec{G}^{(s)}$ and $\mathrm{g}=\mathrm{g}^{(0)}+\mathrm{g}^{(s)}$ and using the exact bulk relation, \autoref{eq:connection_bulk}, an analogous connection holds for the scattering contributions:
\begin{equation}\label{eq:connection_general_final_s}
    \frac{\omega^2}{c^2}\ ^{\parallel}\vec{G}^{(s)\parallel}\left(\vec{r},\vec{r}^{\prime},\omega\right) = - \overrightarrow\nabla\otimes\overrightarrow\nabla'\mathrm{g}^{(s)}\left(\vec{r},\vec{r}^{\prime},\omega\right).
\end{equation}
The approximation made in \autoref{eq:connection_general_final} is therefore entirely contained in the scattering part.

\emph{Static limit.} For $\omega\to0$, the factor $(\omega d/c)^2$ vanishes and the neglected term in \autoref{eq:helmholtz_general_mod} disappears, so that
\begin{equation}\label{eq:connection_general_static}
    \lim_{\omega\rightarrow 0}\frac{\omega^2}{c^2}\ ^{\parallel}\vec{G}^{\parallel}\left(\vec{r},\vec{r}^{\prime},\omega\right) = - \overrightarrow\nabla\otimes\overrightarrow\nabla' \mathrm{g}\left(\vec{r},\vec{r}^{\prime},\omega=0\right)
\end{equation}
holds without approximation for media without magnetoelectric response, as can also be derived by taking the zero-frequency limit of the complete Gauss law and Helmholtz equation. For insulators, $\boldsymbol{\varepsilon}_{\mathrm{H}}(0)\geq\boldsymbol{\delta}$ remains bounded and the argument above applies directly. For conductors, ${}^\parallel\boldsymbol{\varepsilon}^\parallel$ diverges inside the metal as $\nu\to0$; \autoref{eq:connection_general_static} must then be understood as the limit $\nu\to0^+$, in which the field is expelled from the conductor and the perfect-conductor boundary conditions are recovered, as in the static limit $R(0)=-1$ of the Drude substrate in Sec.~\ref{sec:3}.

\subsubsection{\label{app:B-4c}Exact longitudinal scalar function: inductive and magnetoelectric corrections}

The quasistatic connection, \autoref{eq:connection_general_final}, neglects the second term of \autoref{eq:helmholtz_general_mod}. This term can be included exactly. Projecting \autoref{eq:helmholtz_ME} on the transverse subspace on the left and on the longitudinal one on the right gives ${}^\perp\vec{G}^\parallel=\frac{\omega^2}{c^2}\,\vec{D}_\perp\star{}^\perp\boldsymbol{\mathcal{E}}^\parallel\star{}^\parallel\vec{G}^\parallel$, with ${}^\perp\boldsymbol{\mathcal{E}}^\parallel={}^\perp\tilde{\boldsymbol{\varepsilon}}^\parallel+(ic/\omega)(\overrightarrow\nabla\times\boldsymbol{\mu}^{-1}\star\boldsymbol{\zeta})^\parallel$ and
\begin{equation}\label{eq:GT_alone}
    \vec{D}_\perp=\Big[{}^\perp\big(\overrightarrow\nabla\times\boldsymbol{\mu}^{-1}\star\overrightarrow\nabla\times\big)^\perp-\frac{\omega^2}{c^2}\,{}^\perp\boldsymbol{\mathcal{E}}^\perp\Big]^{-1}
\end{equation}
the propagator of the transverse sector alone, inverted on the transverse subspace. Inserting this into \autoref{eq:helmholtz_general_mod} gives $-\frac{\omega^2}{c^2}\big[{}^\parallel\boldsymbol{\mathcal{E}}^\parallel+\boldsymbol{\Xi}\big]\star{}^\parallel\vec{G}^\parallel=\boldsymbol{\delta}^\parallel$, with
\begin{equation}\label{eq:Sigma_LT}
    \boldsymbol{\Xi}(\omega)=\frac{\omega^2}{c^2}\,{}^\parallel\boldsymbol{\mathcal{E}}^\perp\star\vec{D}_\perp\star{}^\perp\boldsymbol{\mathcal{E}}^\parallel .
\end{equation}
Hence, exactly,
\begin{equation}\label{eq:gL_exact}
    \frac{\omega^2}{c^2}\,{}^\parallel\vec{G}^\parallel=-\overrightarrow\nabla\otimes\overrightarrow\nabla'\mathrm{g}_L,\qquad
    \overrightarrow\nabla\otimes\overrightarrow\nabla'\mathrm{g}_L=\big[{}^\parallel\boldsymbol{\mathcal{E}}^\parallel+\boldsymbol{\Xi}\big]^{-1},
\end{equation}
with the inverse taken on the longitudinal subspace. Comparing with \autoref{eq:poisson_general_mod}, $\mathrm{g}_L$ is the Green function of a Poisson equation in which the permittivity is renormalized by $\boldsymbol{\Xi}$, $\overrightarrow\nabla\cdot[(\tilde{\boldsymbol{\varepsilon}}+\boldsymbol{\Xi})\star\overrightarrow\nabla\mathrm{g}_L]=-\delta(\vec{r}-\vec{r}')$: a longitudinal field is converted into a transverse one (${}^\perp\boldsymbol{\mathcal{E}}^\parallel$), propagates in the transverse sector ($\vec{D}_\perp$), and is converted back (${}^\parallel\boldsymbol{\mathcal{E}}^\perp$). By the resolvent identity $A^{-1}-B^{-1}=A^{-1}(B-A)B^{-1}$, applied on the longitudinal subspace to $A={}^\parallel\boldsymbol{\mathcal{E}}^\parallel$ and $B={}^\parallel\boldsymbol{\mathcal{E}}^\parallel+\boldsymbol{\Xi}$, whose inverses are $\overrightarrow\nabla\otimes\overrightarrow\nabla'\mathrm{g}$ and $\overrightarrow\nabla\otimes\overrightarrow\nabla'\mathrm{g}_L$, the correction $\delta\mathrm{g}=\mathrm{g}_L-\mathrm{g}$ obeys
\begin{multline}\label{eq:dg_exact}
    \overrightarrow\nabla\otimes\overrightarrow\nabla'\delta\mathrm{g}=-\big(\overrightarrow\nabla\otimes\overrightarrow\nabla'\mathrm{g}\big)\star\boldsymbol{\Xi}\star\big(\overrightarrow\nabla\otimes\overrightarrow\nabla'\mathrm{g}_L\big)
    \\
    =\frac{\omega^2}{c^2}\big(\overrightarrow\nabla\otimes\overrightarrow\nabla'\mathrm{g}\big)\star{}^\parallel\boldsymbol{\mathcal{E}}^\perp\star{}^\perp\vec{G}^\parallel .
\end{multline}
The second line follows from $\boldsymbol{\Xi}\star\overrightarrow\nabla\otimes\overrightarrow\nabla'\mathrm{g}_L=-\frac{\omega^2}{c^2}\,{}^\parallel\boldsymbol{\mathcal{E}}^\perp\star{}^\perp\vec{G}^\parallel$, which combines \autoref{eq:Sigma_LT}, \autoref{eq:gL_exact} and the expression of ${}^\perp\vec{G}^\parallel$ above. Neglecting ${}^\perp\vec{G}^\parallel$, or equivalently $\boldsymbol{\Xi}$, gives $\mathrm{g}_L=\mathrm{g}$, \autoref{eq:connection_general_final}. The longitudinal kernel of \autoref{eq:effective_couplings} is exact; only its expression through $\mathrm{g}$ is approximate.

\emph{Inductive and magnetoelectric contributions.} Inserting \autoref{eq:eps_ME} into \autoref{eq:Sigma_LT}, the loop splits into three terms with different powers of $\omega$, $\boldsymbol{\Xi}=\boldsymbol{\Xi}_{\mathrm{ind}}+\boldsymbol{\Xi}_{\times}+\boldsymbol{\Xi}_{\mathrm{me}}$, with
\begin{subequations}\label{eq:Xi_split}
\begin{align}
    \boldsymbol{\Xi}_{\mathrm{ind}}&=\frac{\omega^2}{c^2}\,{}^\parallel\tilde{\boldsymbol{\varepsilon}}^\perp\star\vec{D}_\perp\star{}^\perp\tilde{\boldsymbol{\varepsilon}}^\parallel,\label{eq:Xi_ind}
    \\
    \boldsymbol{\Xi}_{\times}&=\frac{i\omega}{c}\Big[{}^\parallel\tilde{\boldsymbol{\varepsilon}}^\perp\star\vec{D}_\perp\star(\overrightarrow\nabla\times\boldsymbol{\mu}^{-1}\star\boldsymbol{\zeta})^\parallel\nonumber
    \\
    &\qquad-{}^\parallel(\boldsymbol{\xi}\star\boldsymbol{\mu}^{-1}\star\overrightarrow\nabla\times)\star\vec{D}_\perp\star{}^\perp\tilde{\boldsymbol{\varepsilon}}^\parallel\Big],\label{eq:Xi_cross}
    \\
    \boldsymbol{\Xi}_{\mathrm{me}}&={}^\parallel(\boldsymbol{\xi}\star\boldsymbol{\mu}^{-1}\star\overrightarrow\nabla\times)\star\vec{D}_\perp\star(\overrightarrow\nabla\times\boldsymbol{\mu}^{-1}\star\boldsymbol{\zeta})^\parallel .\label{eq:Xi_me}
\end{align}
\end{subequations}
The first term is the inductive correction, the only one present without magnetoelectric response. In a homogeneous isotropic medium, local or nonlocal, a longitudinal field induces only a longitudinal (curl-free) polarization current, which generates no magnetic field: both sectors decouple, ${}^\parallel\tilde{\boldsymbol{\varepsilon}}^\perp=0$, and $\boldsymbol{\Xi}_{\mathrm{ind}}=0$. At an interface, or in an anisotropic medium, the induced polarization is not parallel to the wavevector of the field, the induced current acquires a transverse (divergence-free) part, and its magnetic field acts back on the charges. In homogeneous anisotropic media, in particular, ${}^\parallel\tilde{\boldsymbol{\varepsilon}}^\perp\neq0$ for wavevectors that are not along a principal axis, and $\delta\mathrm{g}$ does not vanish in general. Since the induced currents are proportional to the rate of change of the polarization, $\boldsymbol{\Xi}_{\mathrm{ind}}$ vanishes in the static limit. The last term, $\boldsymbol{\Xi}_{\mathrm{me}}$, is of magnetoelectric origin: the longitudinal field induces, through $\boldsymbol{\zeta}$, a magnetization, whose curl is a transverse current; this current generates a magnetic field, described by $\vec{D}_\perp$, which reduces to the magnetostatic propagator for $\omega\to0$; and this field induces, through $\boldsymbol{\xi}$, a polarization that acts back on the charges. In contrast to $\boldsymbol{\Xi}_{\mathrm{ind}}$, it does not vanish in the static limit and carries no factor $(\omega d/c)^2$: it is of relative order $|\boldsymbol{\xi}\boldsymbol{\zeta}|/|\boldsymbol{\varepsilon}\boldsymbol{\mu}|$. It is nevertheless dynamical: it depends on frequency through the dispersion of $\boldsymbol{\xi}$, $\boldsymbol{\zeta}$ and $\boldsymbol{\mu}$ and through the retardation of $\vec{D}_\perp$, the latter being of relative order $\varepsilon(\omega d/c)^2$ and thus negligible in the subwavelength regime. Only its zero-frequency value describes the static magnetoelectric images of the charges, such as the image magnetic monopole induced by a charge near a topological magnetoelectric insulator~\cite{Qi2009}. The cross term $\boldsymbol{\Xi}_\times$, linear in $\omega$, combines one inductive and one magnetoelectric conversion. In a homogeneous isotropic medium with scalar $\boldsymbol{\xi}$ and $\boldsymbol{\zeta}$, the magnetoelectric conversions vanish as well, since the curl of a longitudinal field vanishes, so that $\delta\mathrm{g}=0$ also in this case. For reciprocal media without magnetoelectric response, $\vec{D}_\perp(i\nu)$ is positive at imaginary frequencies, so that $\boldsymbol{\Xi}(i\nu)=-\frac{\nu^2}{c^2}{}^\parallel\boldsymbol{\varepsilon}^\perp\star\vec{D}_\perp(i\nu)\star{}^\perp\boldsymbol{\varepsilon}^\parallel\le0$: the transverse loop always weakens the screening of the longitudinal interaction, and ${}^\parallel\boldsymbol{\varepsilon}^\parallel+\boldsymbol{\Xi}$, the Schur complement of a positive operator, remains invertible.

\emph{Scaling without inductive resonances.} We now consider media without magnetoelectric response, for which $\delta\mathrm{g}$ is purely inductive. For a local and isotropic permittivity, ${}^\parallel\boldsymbol{\varepsilon}^\perp$ involves only the inhomogeneous part of the permittivity, of the order of its contrast $\Delta\varepsilon$. Acting on fields that vary on the scale $d$, $\overrightarrow\nabla\otimes\overrightarrow\nabla'\mathrm{g}\sim1/\varepsilon$ and $\vec{D}_\perp\sim d^2/[1+\varepsilon_{\mathrm{loc}}(\nu d/c)^2]$, where the denominator accounts for the screening of the transverse field by eddy currents in regions of large local permittivity $\varepsilon_{\mathrm{loc}}$. Hence
\begin{equation}\label{eq:dg_scaling}
    \frac{\delta\mathrm{g}}{\mathrm{g}}\sim\frac{(\Delta\varepsilon)^2}{\varepsilon}\,\frac{(\nu d/c)^2}{1+\varepsilon_{\mathrm{loc}}(\nu d/c)^2}.
\end{equation}
For dielectric structures, $\Delta\varepsilon\sim\varepsilon$, and $\delta\mathrm{g}/\mathrm{g}\sim\varepsilon(\nu d/c)^2$, the same order as the mixed block, \autoref{eq:transverse_estimate}: $\delta\mathrm{g}$ is the longitudinal part of the first inductive correction to electrostatics. We have verified this for the planar geometry of Sec.~\ref{sec:3} with the exact solution described in \autoref{app:B-3}. At $q_\parallel=1/2z_0$, $z_0=15$~nm and $\hbar\nu=10$~meV, $|\vec{P}^\parallel\cdot\cW_L[\delta\mathrm{g}]\cdot\vec{P}^\parallel|/|\vec{P}^\parallel\cdot\cW_L[\mathrm{g}^{(s)}]\cdot\vec{P}^\parallel|$ ranges from $1\times10^{-6}$ (MAPbI$_3$) to $1.5\times10^{-5}$ (metallic substrate), comparable to the mixed term ($\approx1.5\times10^{-5}$) and much larger than the cavity-induced transverse term. The hierarchy of the planar problem is therefore $\cW_L[\mathrm{g}]\gg\cW_L[\delta\mathrm{g}]\sim\cW^p_{LT}\gg\cW^{p(s)}_T$, and neglecting $\delta\mathrm{g}$ together with the mixed and transverse blocks is consistent. For the metallic substrate, $|\varepsilon_s|(\nu d/c)^2$ is not small, but $\delta\mathrm{g}$ remains negligible, since the field is expelled from the metal and a half-space supports no low-frequency inductive mode.

\emph{LC resonators.} The estimate \eqref{eq:dg_scaling} fails for structures with an inductive resonance in the spectral range of the matter, such as split-ring resonators. Consider a lumped model of a conducting ring of size $D$ with a gap of width $s$, capacitance $C$ across the gap, inductance $L$ around the ring, and $\omega_{\mathrm{LC}}=1/\sqrt{LC}$. Two kinds of charge motion are possible in the ring: local rearrangements within each side of the gap, which produce the images of nearby charges and follow them on all relevant time scales, and the transfer of a charge $Q$ from one side of the gap to the other, which requires a current around the whole ring and hence stores magnetic energy. A charge distribution $\rho$ near the gap induces a voltage $V_\rho$ across it, which drives this transfer. On the imaginary-frequency axis, the impedances of the capacitor and of the inductor are real, $1/\nu C$ and $\nu L$, so that the transferred charge is $Q(i\nu)=CV_\rho(i\nu)\,\omega_{\mathrm{LC}}^2/(\omega_{\mathrm{LC}}^2+\nu^2)$. The frequency-dependent Poisson equation, \autoref{eq:Poisson_general}, contains no inductance: with a metallic permittivity, it describes the ring as a single equipotential conductor at all frequencies, which corresponds to the full transfer $Q=CV_\rho$, i.e., to the limit $L\to0$. Since $L\propto\mu_0=1/\varepsilon_0c^2$, this is the $c\to\infty$ limit of the circuit. In the language of \autoref{eq:Sigma_LT}, the current around the ring is a transverse current, converted from and into the longitudinal field at the surfaces of the metal, and $L$ is the transverse propagator $\vec{D}_\perp$ restricted to this current. The correction $\delta\mathrm{g}$ is therefore the electrostatic interaction mediated by the charge that the inductance prevents from flowing, $Q-CV_\rho=-CV_\rho\,\nu^2/(\nu^2+\omega_{\mathrm{LC}}^2)$. It vanishes in the static limit, so that the LC resonance has no static counterpart, and it is controlled by the parameter $\nu^2/\omega_{\mathrm{LC}}^2$, which, because of the large capacitance of the resonator, is much larger than $(\nu d/c)^2$. For $\nu\ll\omega_{\mathrm{LC}}$, the transferred charge follows the charge distribution, $\delta\mathrm{g}$ is small, and the ring acts as the connected conductor described by $\mathrm{g}$. For $\nu\gtrsim\omega_{\mathrm{LC}}$, the inductance blocks the charge transfer, and $\delta\mathrm{g}$ is of the order of the difference between the electrostatics of a ring whose two sides of the gap are floating and of a connected ring, i.e., comparable to $\mathrm{g}^{(s)}$ for charges near the gap. Since $\hbar\omega_{\mathrm{LC}}\approx4.1$~meV$\times(\omega_{\mathrm{LC}}/2\pi\,\mathrm{THz})$, the LC resonance of sub-THz and THz resonators lies in the spectral range of 2D electron systems. The transverse and mixed blocks remain suppressed in this case. In the Coulomb gauge, the field of the LC mode in the gap is mostly longitudinal, $E^\parallel\sim V/s$, generated by the charges on both sides of the gap, whereas the transverse field generated by the ring current is spread over the perimeter, $E^\perp\sim V/D$. For charges close to the gap, the contributions of the LC mode to the longitudinal, mixed and transverse blocks therefore scale as $1:s/D:(s/D)^2$, and the LC mode couples to them mainly through $\delta\mathrm{g}$.

\section{\label{app:C}Cavity-mediated effective action in the multipolar coupling representation}

We take as a starting point the full light--matter Hamiltonian in \autoref{eq:total_H}, represented in the minimal-coupling scheme and in the Coulomb gauge. By using the unitary Power--Zienau--Woolley (PZW) transformation~\cite{Buhmann2012DispersionForcesI}
\begin{equation}\label{eq:PZW}
    \hat U_{\mathrm{PZW}} = \exp\left[\frac{i}{\hbar}\int d^3r\ \hat{\vec{P}}^{\perp}\left(\vec{r}\right)\cdot\hat{\vec{A}}^{\perp}\left(\vec{r}\right)\right],
\end{equation}
we find the multipolar-coupling representation of the total Hamiltonian:
\begin{equation}
    \hat H^{\prime}=\hat U_{\mathrm{PZW}}\hat H\hat U_{\mathrm{PZW}}^{\dagger}=\hat H_{\mathrm{q}}^{\prime} + \hat H_{\mathrm{ph}}^{\prime} + \hat V^{\prime}.
\end{equation}
Here, we have grouped the different terms as in the minimal-coupling representation: free contributions $(\hat H_{\mathrm{q}}^{\prime} + \hat H_{\mathrm{ph}}^{\prime})$ plus interactions $(\hat V^{\prime})$, although this arrangement does not arise directly from the PZW transformation, which mixes the minimal-coupling structure. The operators $\hat{\vec{A}}^{\perp}\left(\vec{r}\right)$ and $\hat{\vec{r}}_i$ (and all operators constructed from them) are unchanged by $\hat U_{\mathrm{PZW}}$, while their canonically conjugate momenta are not. The free microscopic Hamiltonian $\hat H_{\mathrm{q}}^{\prime}$ contains, apart from the kinematics of the charges, the transverse polarization self-energy
\begin{equation}\label{eq:Pperp_self}
    \frac{1}{2\varepsilon_0}\int d^3r\ \left[\hat{\vec{P}}^{\prime\perp}\left(\vec{r}\right)\right]^2.
\end{equation}
In analogy with the minimal-coupling structure, we write the interaction as
\begin{equation}
    \hat V^{\prime} = \hat V^{\prime}_{q}+\hat V^{\prime}_{\mathrm{linear}}+\hat V^{\prime}_{\mathrm{dia}},
\end{equation}
with $\hat V^{\prime}_{\mathrm{linear}}=\hat V^{\prime}_{\mathrm{electric}}+\hat V^{\prime}_{\mathrm{magnetic}}$. The bare Coulomb interaction is unchanged, $\hat V^{\prime}_{q}=\hat V_{q}$. The linear and diamagnetic couplings, however, are crucially different: the degrees of freedom of the microscopic system now couple to the electric and magnetic fields instead of the potentials. The diamagnetic term scales with $\hat{\vec{B}}^{\prime\,2}$~\cite{Buhmann2012DispersionForcesI}, while the longitudinal, paramagnetic and spin couplings are replaced by
\begin{subequations}
    \begin{align}
        \hat V^{\prime}_{\mathrm{electric}} &= -\int d^3r\ \hat{\vec{P}}^{\prime}\left(\vec{r}\right)\cdot\hat{\mathbf{E}}^{\prime}\left(\mathbf{r}\right),
        \\
        \hat V^{\prime}_{\mathrm{magnetic}} &= -\int d^3r\ \hat{\boldsymbol{\mathcal{M}}}^{\prime}\left(\vec{r}\right)\cdot\hat{\mathbf{B}}^{\prime}\left(\mathbf{r}\right).
    \end{align}
\end{subequations}
The spin contribution is absorbed in the magnetic term, since the generalized magnetization $\hat{\boldsymbol{\mathcal{M}}}^{\prime}\left(\vec{r}\right)=\hat{\vec{M}}^{\prime}\left(\vec{r}\right)+\hat{\vec{j}}^{\prime}_s$ includes both the orbital and spin magnetizations of the microscopic system. The orbital magnetization is~\cite{Buhmann2012DispersionForcesI}
\begin{equation}
    \hat{\vec{M}}^{\prime}\left(\vec{r}\right)=\sum_i\frac{q_i}{2m_i}\int_0^1 d\eta\,\eta\,\mathcal{S}\Bigl[\hat{\vec{x}}^{\prime}_i\times\hat{\vec{p}}^{\prime}_i\,\delta\left(\vec{r}-\vec{r}_0-\eta\hat{\vec{x}}^{\prime}_i\right)\Bigr],
\end{equation}
where $\hat{\vec{x}}^{\prime}_i=\hat{\vec{r}}^{\prime}_i-\vec{r}_0$ and $\mathcal{S}$ is the symmetrization operator. The linear coupling again takes the compact form $\hat V'_{\mathrm{linear}}=-\int d^3r\,\hat{\bJ}'\cdot\hat{\bF}'$, now with $\hat{\bJ}'=(\hat{\vec{P}}',\hat{\boldsymbol{\mathcal{M}}}')$ and $\hat{\bF}'=(\hat{\vec{E}}',\hat{\vec{B}}')$.

The effective action follows from the same procedure as in \autoref{app:B-2}. The diamagnetic term is normal ordered, its normal-ordered part is treated at Gaussian level with the average diamagnetic density, and the medium-assisted field is traced out exactly. We find
\begin{equation}
    S^{\prime}_{\mathrm{eff}} = S^{\prime}_{\mathrm{q}} + S^{\prime\,\mathrm{int}}_{\mathrm{q}} + S^{\prime\,\mathrm{int}}_{\mathrm{cav}},
\end{equation}
where $S^{\prime}_{\mathrm{q}}$ includes the transverse self-energy \autoref{eq:Pperp_self}, $S^{\prime\,\mathrm{int}}_{\mathrm{q}}=S^{\mathrm{int}}_{\mathrm{q}}$, and
\begin{multline}
    S^{\prime\,\mathrm{int}}_{\mathrm{cav}} = -\frac{1}{2\hbar\beta}\sum_m\bJ^{\prime}_{-m}\cdot\cW^{\prime\Lambda}_m\cdot\bJ^{\prime}_{m}+S'_{\mathrm{dia}}.
\end{multline}
The diamagnetic contribution $S'_{\mathrm{dia}}=S'_{\mathrm{ren}}+S'_{\mathrm{det}}$ and the dressing of the kernel now arise from the $\hat{\vec{B}}^{\prime\,2}$ term and affect the magnetic block. The kernel is
\begin{equation}\label{eq:kernel_multipolar}
    \cW^{\prime} = \begin{pmatrix}
        \cW_{\mathrm{ee}}^{\prime} & \cW_{\mathrm{em}}^{\prime}
        \\
        \cW_{\mathrm{me}}^{\prime} & \cW_{\mathrm{mm}}^{\prime}
    \end{pmatrix},
\end{equation}
whose entries are labeled by the electric $(\mathrm{e})$, magnetic $(\mathrm{m})$ or mixed nature of the coupling. Their spectral representation follows from \autoref{eq:W_spectral} with $\boldsymbol{\Gamma}'_{\mathrm{ee}}=\omega^2\GAH$, $\boldsymbol{\Gamma}'_{\mathrm{em}}=i\omega\GAH\times\nablaR$, $\boldsymbol{\Gamma}'_{\mathrm{me}}=-i\omega\overrightarrow\nabla\times\GAH$ and $\boldsymbol{\Gamma}'_{\mathrm{mm}}=\overrightarrow\nabla\times\GAH\times\nablaR$, i.e., the blocks of \autoref{eq:Gamma_table} without the longitudinal and transverse projections. Applying the lemma of \autoref{app:B-3}, we find
\begin{subequations}
    \begin{align}
        \cW_{\mathrm{ee}}^{\prime}(\vec{r},\vec{r}';i\nu) &= \frac{1}{\varepsilon_0}\boldsymbol{\delta}(\vec{r}-\vec{r}')-\frac{\nu^2}{\varepsilon_0c^2}\fG(\vec{r},\vec{r}';i\nu),
        \\
        \cW_{\mathrm{mm}}^{\prime}(\vec{r},\vec{r}';i\nu) &= \frac{1}{\varepsilon_0c^2}\,\overrightarrow\nabla\times\fG(\vec{r},\vec{r}';i\nu)\times\nablaR,
        \\
        \cW_{\mathrm{em}}^{\prime}(\vec{r},\vec{r}';i\nu) &= -\frac{\nu}{\varepsilon_0c^2}\,\fG(\vec{r},\vec{r}';i\nu)\times\nablaR,
        \\
        \cW_{\mathrm{me}}^{\prime}(\vec{r},\vec{r}';i\nu) &= +\frac{\nu}{\varepsilon_0c^2}\,\overrightarrow\nabla\times\fG(\vec{r},\vec{r}';i\nu).
    \end{align}
\end{subequations}
The instantaneous term of the electric block now involves the full delta function, $\boldsymbol{\delta}=\boldsymbol{\delta}^\parallel+\boldsymbol{\delta}^\perp$. Its longitudinal part cancels the bare Coulomb action, exactly as in the minimal-coupling picture, while its transverse part cancels the transverse polarization self-energy \autoref{eq:Pperp_self}. Together, they remove the whole polarization self-energy $\frac{1}{2\varepsilon_0}\int d^3r\,[\hat{\vec{P}}']^2$, in agreement with Ref.~\cite{CarlosJ2024}. In the subwavelength limit only the purely longitudinal part ${}^\parallel\cW'_{\mathrm{ee}}{}^\parallel=\cW_L$ survives, and, since $\hat{\vec{P}}'^{\parallel}=\hat{\vec{P}}^\parallel$, \autoref{eq:H_sub_1} is recovered. In the general case, however, the multipolar representation lacks a clean interpretation of the effective interactions in terms of the individual charges and orbital currents of the condensed-matter system, and it is better suited when the latter can be described in terms of a common polarization and magnetization.

\section{\label{app:D}RPA ground-state energy from the effective action}

In this appendix, we derive the RPA ground-state energy of the 2DEG, \autoref{eq:u_correction}, by coupling-constant integration~\cite{LangrethPerdew1977}, and we then generalize the result to the full effective action of Sec.~\ref{sec:2}.

\subsection{\label{app:D1}RPA ground-state energy in the subwavelength limit}

\emph{Step 1: scaled action and exact formula.} We consider the effective action \autoref{eq:H2DEG_sub} with the interaction scaled by a coupling constant $\lambda\in[0,1]$,
\begin{equation}\label{eq:S_lambda}
    S_\lambda=S_{\mathrm{2DEG}}+\lambda S_{\mathrm{int}},\qquad S_{\mathrm{int}}=S_L^{(0)}+S_L^{(s)},
\end{equation}
with $S_{\mathrm{int}}$ given by \autoref{eq:VL_0_2deg}. The grand potential is $\Omega_\lambda=-\beta^{-1}\ln Z_\lambda$, with $Z_\lambda=\int\mathcal{D}[\bar c,c]\,e^{-S_\lambda/\hbar}$. Since $S_\lambda$ depends linearly on $\lambda$ and contains no energy-dependent operator, differentiation under the path integral gives
\begin{equation}\label{eq:dOmega}
    \frac{d\Omega_\lambda}{d\lambda}=-\frac{1}{\beta Z_\lambda}\frac{dZ_\lambda}{d\lambda}=\frac{1}{\hbar\beta}\langle S_{\mathrm{int}}\rangle_\lambda,
\end{equation}
where $\langle\cdots\rangle_\lambda$ denotes the average with weight $e^{-S_\lambda/\hbar}$. Integrating from $\lambda=0$ to $\lambda=1$,
\begin{equation}\label{eq:Omega_exact}
    \Omega-\Omega_0=\frac{1}{\hbar\beta}\int_0^1d\lambda\,\langle S_{\mathrm{int}}\rangle_\lambda,
\end{equation}
with $\Omega_0$ the grand potential of the noninteracting 2DEG. Equation~\ref{eq:Omega_exact} is exact.

\emph{Step 2: fluctuation--dissipation relation.} Since $S_{\mathrm{int}}$, \autoref{eq:VL_0_2deg}, is already written in terms of the Matsubara components $n_{\vec{q}_\parallel,m}$ of the density, its average reads
\begin{multline}\label{eq:Sint_avg}
    \langle S_{\mathrm{int}}\rangle_\lambda=\frac{1}{2A\hbar\beta}\sum_{\vec{q}_\parallel\neq0}\sum_mU(q_\parallel,i\nu_m)
    \\
    \times\big\langle n_{\vec{q}_\parallel,-m}\,n_{-\vec{q}_\parallel,m}\big\rangle_\lambda,
\end{multline}
with $U=U_0+U_s$. We define the density response function of the interacting system with coupling $\lambda$,
\begin{equation}\label{eq:chi_def}
    \chi_\lambda(q_\parallel,i\nu_m)=-\frac{1}{\hbar A}\int_0^{\hbar\beta}d\tau\,e^{i\nu_m\tau}\big\langle n_{\vec{q}_\parallel}(\tau) n_{-\vec{q}_\parallel}(0)\big\rangle_\lambda,
\end{equation}
where $\langle n_{\vec{q}_\parallel}\rangle_\lambda=0$ for $\vec{q}_\parallel\neq0$, so that the correlation function is connected. Its analytic continuation $i\nu_m\to\omega+i0^+$ gives the retarded density response. Using the invariance of the correlation function under translations in imaginary time,
\begin{multline}\label{eq:FDT}
    \big\langle n_{\vec{q}_\parallel,-m}\,n_{-\vec{q}_\parallel,m}\big\rangle_\lambda
    \\
    =\int_0^{\hbar\beta}\!\!d\tau\int_0^{\hbar\beta}\!\!d\tau'\,e^{-i\nu_m(\tau-\tau')}\big\langle n_{\vec{q}_\parallel}(\tau) n_{-\vec{q}_\parallel}(\tau')\big\rangle_\lambda
    \\
    =-\hbar^2\beta A\,\chi_\lambda(q_\parallel,-i\nu_m)
    \\
    =-\hbar^2\beta A\,\chi_\lambda(q_\parallel,i\nu_m),
\end{multline}
where the last equality holds because $\chi_\lambda(\vec{q}_\parallel,-i\nu_m)=\chi_\lambda(-\vec{q}_\parallel,i\nu_m)$, as follows from \autoref{eq:chi_def}, and the 2DEG is isotropic, so that $\chi_\lambda$ depends only on $q_\parallel=|\vec{q}_\parallel|$. Inserting \autoref{eq:FDT} into \autoref{eq:Sint_avg} and \autoref{eq:dOmega},
\begin{equation}\label{eq:ACFD}
    \frac{d\Omega_\lambda}{d\lambda}=-\frac{1}{2\beta}\sum_{\vec{q}_\parallel\neq0}\sum_mU(q_\parallel,i\nu_m)\,\chi_\lambda(q_\parallel,i\nu_m).
\end{equation}
Equations~\eqref{eq:Omega_exact} and~\eqref{eq:ACFD} constitute the adiabatic-connection fluctuation--dissipation formula~\cite{LangrethPerdew1977}, here with a retarded interaction. All approximations enter only through $\chi_\lambda$.

\emph{Step 3: RPA response.} In the RPA, the irreducible (proper) polarization is approximated by the bubble of noninteracting electrons, $\chi_0$, and the response is obtained by summing the chain of bubbles connected by the interaction $\lambda U$, which corresponds to the Dyson equation $\chi_\lambda=\chi_0+\chi_0\,\lambda U\,\chi_\lambda$:
\begin{equation}\label{eq:chi_RPA}
    \chi_\lambda(q_\parallel,i\nu_m)=\frac{\chi_0(q_\parallel,i\nu_m)}{1-\lambda U(q_\parallel,i\nu_m)\,\chi_0(q_\parallel,i\nu_m)}.
\end{equation}
Equivalently, \autoref{eq:chi_RPA} is the linear response of the electrons to the self-consistent (time-dependent Hartree) potential. The RPA neglects vertex corrections (local-field effects), and becomes exact for the ground-state energy in the high-density limit, where ring diagrams dominate at every order~\cite{BohmPines1953,GellMannBrueckner1957}.

\emph{Step 4: integration over the coupling constant.} With \autoref{eq:chi_RPA},
\begin{equation}\label{eq:lambda_integral}
    \int_0^1d\lambda\,\frac{U\chi_0}{1-\lambda U\chi_0}=-\ln\big(1-U\chi_0\big),
\end{equation}
which is well defined because $U(q_\parallel,i\nu)>0$ and $\chi_0(q_\parallel,i\nu)<0$ (see below). Therefore,
\begin{multline}\label{eq:Omega_RPA}
    \Omega_{\mathrm{RPA}}-\Omega_0
    \\
    =\frac{1}{2\beta}\sum_{\vec{q}_\parallel\neq0}\sum_m\ln\big[1-U(q_\parallel,i\nu_m)\chi_0(q_\parallel,i\nu_m)\big].
\end{multline}
The first-order term of the logarithm, $-\frac{1}{2\beta}\sum U\chi_0$, is the exchange energy together with the (dynamical) self-interaction contained in the non-normal-ordered action; the higher orders are the ring contributions to the correlation energy.

\emph{Step 5: zero-temperature limit.} For $T\to0$, $\beta^{-1}\sum_m f(i\nu_m)\to\hbar\int_{-\infty}^\infty\frac{d\nu}{2\pi}f(i\nu)$, and $A^{-1}\sum_{\vec{q}_\parallel}\to\int\frac{d^2q_\parallel}{(2\pi)^2}$. The grand potential becomes the ground-state energy at fixed density, and the energy density reads
\begin{multline}\label{eq:u_RPA_total}
    u_{\mathrm{RPA}}=u_0+\frac{\hbar}{2}\int\frac{d^2q_\parallel}{(2\pi)^2}\int_{-\infty}^{\infty}\frac{d\nu}{2\pi}
    \\
    \times\ln\big[1-U(q_\parallel,i\nu)\chi_0(q_\parallel,i\nu)\big].
\end{multline}

\emph{Step 6: cavity-induced correction.} The cavity-induced correction is the difference between \autoref{eq:u_RPA_total} with $U=U_0+U_s$ and with $U=U_0$:
\begin{multline}\label{eq:u_RPA_diff}
    \Delta u^{(s)}=\frac{\hbar}{2}\int\frac{d^2q_\parallel}{(2\pi)^2}\int_{-\infty}^{\infty}\frac{d\nu}{2\pi}\ln\frac{1-(U_0+U_s)\chi_0}{1-U_0\chi_0}
    \\
    =\frac{\hbar}{2}\int\frac{d^2q_\parallel}{(2\pi)^2}\int_{-\infty}^{\infty}\frac{d\nu}{2\pi}\ln\big[1-U_s\chit\big],
\end{multline}
with $\chit=\chi_0/(1-U_0\chi_0)$, which is \autoref{eq:u_correction}. The cavity-independent contributions, such as the divergent self-energy of point charges contained in $U_0$, cancel in this difference. The same result is obtained by keeping $U_0$ fully switched on and scaling only $U_s\to\lambda U_s$. Repeating steps 1 and 2 gives the exact expression
\begin{multline}\label{eq:u_exact_cavity}
    \Delta u^{(s)}=-\frac{\hbar}{2}\int_0^1d\lambda\int\frac{d^2q_\parallel}{(2\pi)^2}\int_{-\infty}^{\infty}\frac{d\nu}{2\pi}
    \\
    \times U_s(q_\parallel,i\nu)\,\chi^{(s)}_\lambda(q_\parallel,i\nu),
\end{multline}
where $\chi^{(s)}_\lambda$ is the response of the 2DEG with interaction $U_0+\lambda U_s$. Equation~\ref{eq:u_exact_cavity} organizes the approximations used in the main text: $\chi^{(s)}_\lambda\to\chi_0$ gives the unscreened first-order correction \autoref{eq:u_first}; $\chi^{(s)}_\lambda\to\chit$ gives the screened first-order correction; and the RPA response $\chi^{(s)}_\lambda=\chi_0/[1-(U_0+\lambda U_s)\chi_0]=\chit/(1-\lambda U_s\chit)$ gives \autoref{eq:u_RPA_diff}. Expanding the logarithm,
\begin{multline}\label{eq:log_expansion}
    \Delta u^{(s)}=-\frac{\hbar}{2}\int\frac{d^2q_\parallel}{(2\pi)^2}\int\frac{d\nu}{2\pi}U_s\chit
    \\
    -\frac{\hbar}{4}\int\frac{d^2q_\parallel}{(2\pi)^2}\int\frac{d\nu}{2\pi}\big(U_s\chit\big)^2-\dots,
\end{multline}
the second term describes the screening of the cavity-mediated interaction by the 2DEG, i.e., the multiple reflection of density fluctuations between the electron gas and the cavity. Expanding $\chit$ in powers of $U_0$ is not useful, since $|U_0\chi_0|\simeq q_{\mathrm{TF}}/q_\parallel$ at $\nu=0$, with $q_{\mathrm{TF}}=2/a_B^*\approx0.2$~nm$^{-1}$ the Thomas--Fermi screening wavevector, while the relevant wavevectors are $q_\parallel\sim1/2z_0\approx0.03$~nm$^{-1}$.

\emph{Step 7: Lindhard function at imaginary frequency.} The density response of the noninteracting 2DEG, including spin, is
\begin{multline}\label{eq:chi0_closed}
    \chi_0(q_\parallel,i\nu)=\frac{1}{A}\sum_{\vec{k}_\parallel,\sigma}\frac{n_{\vec{k}_\parallel}-n_{\vec{k}_\parallel+\vec{q}_\parallel}}{\varepsilon_{\vec{k}_\parallel}-\varepsilon_{\vec{k}_\parallel+\vec{q}_\parallel}+i\hbar\nu}
    \\
    =-\frac{m^*}{\pi\hbar^2}\left[1-\mathrm{Re}\sqrt{\Big(1-i\frac{2m^*\nu}{\hbar q_\parallel^2}\Big)^2-\frac{4k_F^2}{q_\parallel^2}}\;\right],
\end{multline}
with $n_{\vec{k}_\parallel}=\Theta(k_F-k_\parallel)$, $k_F=\sqrt{2\pi n_{\mathrm{el}}}$, and the principal branch of the square root. It is real and negative, it equals $-m^*/\pi\hbar^2$ for $\nu=0$ and $q_\parallel<2k_F$, and it decays as $-n_{\mathrm{el}}q_\parallel^2/(m^*\nu^2)$ for large $\nu$. Rearranging the occupation factors, it can also be written as
\begin{equation}\label{eq:chi0_ph}
    \chi_0(q_\parallel,i\nu)=-\frac{1}{A}\sum_{\vec{k}_\parallel,\sigma}n_{\vec{k}_\parallel}\big(1-n_{\vec{k}_\parallel+\vec{q}_\parallel}\big)\frac{2\Delta_{\vec{k}_\parallel\vec{q}_\parallel}}{\Delta_{\vec{k}_\parallel\vec{q}_\parallel}^2+\hbar^2\nu^2},
\end{equation}
with $\Delta_{\vec{k}_\parallel\vec{q}_\parallel}=\varepsilon_{\vec{k}_\parallel+\vec{q}_\parallel}-\varepsilon_{\vec{k}_\parallel}>0$ the energy of a particle--hole excitation, which makes explicit that $\chi_0$ is a superposition of particle--hole excitations.

\emph{Step 8: asymptotic behavior.} For a perfectly reflecting substrate ($R=-1$) at large distances, the relevant wavevectors satisfy $q_\parallel\ll k_F$, the relevant frequencies $\nu\gg v_Fq_\parallel$, and $\varepsilon_b(i\nu)\simeq\varepsilon_{0,b}$. Then $\chit\simeq-(n_{\mathrm{el}}q_\parallel^2/m^*)/(\nu^2+\Omega_{\mathrm{2D}}^2)$, with $\Omega_{\mathrm{2D}}^2(q_\parallel)=n_{\mathrm{el}}e^2q_\parallel/(2\varepsilon_0\varepsilon_{0,b}m^*)$ the long-wavelength 2D plasmon, and the frequency integral in \autoref{eq:u_RPA_diff} can be performed analytically, $\frac{\hbar}{2}\int\frac{d\nu}{2\pi}\ln\frac{\nu^2+\Omega_{\mathrm{2D}}^2(1-e^{-2q_\parallel z_0})}{\nu^2+\Omega_{\mathrm{2D}}^2}=\frac{\hbar}{2}\Omega_{\mathrm{2D}}\big(\sqrt{1-e^{-2q_\parallel z_0}}-1\big)$. This is the shift of the zero-point energy of the plasmon coupled to its image, and it yields
\begin{equation}\label{eq:asymptotic}
    \Delta u^{(s)}\simeq\frac{\hbar}{4\pi}\sqrt{\frac{n_{\mathrm{el}}e^2}{2\varepsilon_0\varepsilon_{0,b}m^*}}\,\frac{\mathcal{J}}{(2z_0)^{5/2}},
\end{equation}
with $\mathcal{J}=\int_0^\infty dx\,x^{3/2}\big(\sqrt{1-e^{-x}}-1\big)\simeq-0.702$.
The decay $\propto z_0^{-5/2}$, characteristic of the nonadditive dispersion interaction between 2D metals~\cite{Dobson2006}, contrasts with the $z_0^{-2}$ decay of the first-order correction. Our numerical results converge to \autoref{eq:asymptotic} at large $z_0$ (within $1\%$ for $z_0=200$--$800$~nm, and within $0.2\%$ for $z_0\geq400$~nm).

\emph{Step 9: compressibility.} $\Delta u^{(s)}$ depends on $n_{\mathrm{el}}$ only through $\chi_0$, i.e., through $k_F$. We evaluate \autoref{eq:kappa_correction} with a central finite difference in $n_{\mathrm{el}}$ ($\pm4\%$) on a fixed $(q_\parallel,\nu)$ grid. This thermodynamic (energy-route) compressibility is the quantity accessed in capacitance measurements of $\partial\mu/\partial n_{\mathrm{el}}$~\cite{Eisenstein1992}. The alternative response route, based on the compressibility sum rule $\lim_{q_\parallel\to0}\chi_{\mathrm{proper}}(q_\parallel,0)=-n_{\mathrm{el}}^2\kappa$, is not useful within RPA, where the proper response is $\chi_0$ and would return the noninteracting value.

\emph{Numerical implementation.} The integrals in \autoref{eq:u_RPA_diff} are evaluated with the trapezoidal rule on logarithmic grids, $q_\parallel\in[10^{-5},60]\,k_F$ and $\hbar\nu\in[10^{-7},3\times10^4]$~meV, with $1400\times1400$ points ($1200\times1200$ for the density scans of \autoref{fig:polar}), using the closed form \autoref{eq:chi0_closed}, which we verified against a brute-force $\vec{k}_\parallel$ integration. The static interactions are evaluated at $\hbar\nu=10^{-9}$~meV. Increasing the grid to $2200\times2200$ points and $q_\parallel\le100\,k_F$ changes the energies by less than $10^{-6}$ and the compressibilities by less than $10^{-3}$ in relative terms (less than $2\times10^{-3}$ for the $1200\times1200$ grids).

\subsection{Generalization to the full effective action}

The derivation above extends to the full effective action \autoref{eq:Seff_general}, including all blocks of the kernel and the diamagnetic term. After the cancellation of the bare Coulomb interaction, \autoref{eq:Seff_cancel}, the interaction between the generalized currents is described by the kernel $\bar{\cW}^\Lambda$, and the diamagnetic term adds $S_{\mathrm{dia}}$, which we treat at Gaussian order, consistently with \autoref{eq:Vdia_approx}, i.e., we replace it by its average $\langle S_{\mathrm{dia}}\rangle_{\mathrm{q}}=\langle S_{\mathrm{ren}}\rangle_{\mathrm{q}}+S_{\mathrm{det}}$ in the free microscopic system. We define the generalized current--current response of the noninteracting microscopic system,
\begin{equation}\label{eq:Pi0}
    \Pi_0^{ab}(\vec{r},\vec{r}';i\nu)=-\frac{1}{\hbar}\int_0^{\hbar\beta}d\tau\,e^{i\nu\tau}\big\langle J_a(\vec{r},\tau)J_b(\vec{r}',0)\big\rangle_{\mathrm{q},c},
\end{equation}
where $\langle\cdots\rangle_{\mathrm{q}}$ denotes the average with the weight $e^{-S_{\mathrm{q}}/\hbar}$ and the subscript $c$ the connected correlation function, $\langle J_aJ_b\rangle_{\mathrm{q},c}=\langle J_aJ_b\rangle_{\mathrm{q}}-\langle J_a\rangle_{\mathrm{q}}\langle J_b\rangle_{\mathrm{q}}$, i.e., the second cumulant. It generalizes $\chi_0$, \autoref{eq:chi_def} at $\lambda=0$.

\emph{Coupling-constant integration.} As in \autoref{eq:S_lambda}, we scale the cavity-mediated interaction by $\lambda\in[0,1]$, $S_\lambda=S_{\mathrm{q}}-\frac{\lambda}{2\hbar\beta}\sum_m\bJ_{-m}\cdot\bar{\cW}^\Lambda_m\cdot\bJ_m$. Following steps 1 and 2 above, with $\Pi_\lambda$ defined as in \autoref{eq:Pi0} with the average $\langle\cdots\rangle_\lambda$, the relation $\langle J_a(\vec{r},-i\nu_m)J_b(\vec{r}',i\nu_m)\rangle_{\lambda,c}=-\hbar^2\beta\,\Pi_\lambda^{ba}(\vec{r}',\vec{r};i\nu_m)$, the analogue of \autoref{eq:FDT}, gives
\begin{equation}\label{eq:dOmega_general}
    \frac{d\Omega_\lambda}{d\lambda}=\frac{1}{2\beta}\sum_m\mathrm{Tr}\big[\bar{\cW}^\Lambda(i\nu_m)\,\Pi_\lambda(i\nu_m)\big],
\end{equation}
where the trace runs over positions and components. Comparing with \autoref{eq:ACFD}, $-\bar{\cW}^\Lambda$ plays the role of $U$ and $\Pi_\lambda$ that of $\chi_\lambda$. In the RPA, $\Pi_\lambda$ is the chain of bubbles connected by the interaction, $\Pi_\lambda=\Pi_0-\lambda\Pi_0\bar{\cW}^\Lambda\Pi_\lambda=(\mathbb{I}+\lambda\Pi_0\bar{\cW}^\Lambda)^{-1}\Pi_0$, the generalization of \autoref{eq:chi_RPA}, and the integral over $\lambda$ gives, as in \autoref{eq:lambda_integral}, $\int_0^1d\lambda\,\mathrm{Tr}[\bar{\cW}^\Lambda(\mathbb{I}+\lambda\Pi_0\bar{\cW}^\Lambda)^{-1}\Pi_0]=\mathrm{Tr}\ln(\mathbb{I}+\bar{\cW}^\Lambda\Pi_0)$. Therefore,
\begin{multline}\label{eq:Omega_general_1}
    \Omega_{\mathrm{RPA}}=\Omega_0+\frac{\langle S_{\mathrm{dia}}\rangle_{\mathrm{q}}}{\hbar\beta}
    \\
    +\frac{1}{2\beta}\sum_m\mathrm{Tr}\ln\big[\mathbb{I}+\bar{\cW}^\Lambda(i\nu_m)\Pi_0(i\nu_m)\big],
\end{multline}
with $\Omega_0$ the grand potential of the free microscopic system.

\emph{Simplification of the diamagnetic terms.} Three facts simplify \autoref{eq:Omega_general_1}: (i) by \autoref{eq:dressed_kernel}, $\mathbb{I}+\bar{\cW}^\Lambda\Pi_0=(\mathbb{I}+\bar{\cW}\mathsf{P}_A^{\mathrm{T}}\bLam\mathsf{P}_A)^{-1}[\mathbb{I}+\bar{\cW}(\Pi_0+\mathsf{P}_A^{\mathrm{T}}\bLam\mathsf{P}_A)]$; (ii) by Sylvester's identity, $\det(\mathbb{I}+XY)=\det(\mathbb{I}+YX)$, $\det(\mathbb{I}+\bar{\cW}\mathsf{P}_A^{\mathrm{T}}\bLam\mathsf{P}_A)=\det(\mathbb{I}+\cW_T^p\bLam)$, which cancels the logarithm in $S_{\mathrm{det}}$; and (iii) at Gaussian order, $\langle S_{\mathrm{ren}}\rangle_{\mathrm{q}}/\hbar\beta=\int d^3r\,\nd\,\lbra{\mathrm{ph}}{0}[\hat{\vec{A}}^\perp]^2\ket{0}_{\mathrm{ph}}$ cancels the vacuum term subtracted in $S_{\mathrm{det}}$. Therefore,
\begin{multline}\label{eq:Omega_general}
    \Omega_{\mathrm{RPA}}=\Omega_0
    \\
    +\frac{1}{2\beta}\sum_m\mathrm{Tr}\ln\Big[\mathbb{I}+\bar{\cW}(i\nu_m)\big(\Pi_0(i\nu_m)+\mathsf{P}_A^{\mathrm{T}}\bLam\mathsf{P}_A\big)\Big].
\end{multline}
The renormalization term, the diamagnetic dressing of the kernel and the field determinant all collapse into the replacement of the paramagnetic response by the gauge-invariant combination $\Pi_0^{pp}+\bLam$, the paramagnetic response plus the diamagnetic contact term. For a homogeneous electron gas, the transverse part of this combination vanishes for static, long-wavelength fields, so no spurious instability arises, in agreement with the no-go theorems for superradiant ground-state transitions~\cite{NatafCiuti2010,Andolina2019}. This is the reason why the diamagnetic terms must be kept or dropped together with the paramagnetic and transverse contributions (Sec.~\ref{sec:2}). For the 2DEG in the subwavelength limit, only the longitudinal block contributes, $\mathrm{Tr}\ln[\mathbb{I}+\bar{\cW}\Pi_0]\to\sum_{\vec{q}_\parallel}\ln[1-U\chi_0]$, and \autoref{eq:Omega_RPA} is recovered. The cavity-induced part of \autoref{eq:Omega_general} reads
\begin{equation}\label{eq:Omega_general_cav}
    \Delta\Omega^{(s)}_{\mathrm{RPA}}=\frac{1}{2\beta}\sum_m\mathrm{Tr}\ln\Big[\mathbb{I}+\big(\mathbb{I}+\bar{\cW}^{(0)}\tilde\Pi\big)^{-1}\cW^{(s)}\tilde\Pi\Big],
\end{equation}
with $\tilde\Pi\equiv\Pi_0+\mathsf{P}_A^{\mathrm{T}}\bLam\mathsf{P}_A$. This is the direct generalization of \autoref{eq:u_RPA_diff} to all light--matter couplings, with $\bar{\cW}^{(0)}$ and $\cW^{(s)}$ the bulk and scattering parts of $\bar{\cW}$.

\section{\label{app:E}Connection with an energy-dependent effective Hamiltonian}

In this appendix, we compare the effective action with an alternative route to cavity-induced interactions, in which the field is eliminated at the level of the Hamiltonian rather than of the partition function. Projecting the Schr\"odinger equation onto the subspace without photons yields an energy-dependent effective Hamiltonian for the microscopic system. We show that both approaches give the same energy at lowest order (\autoref{app:E1}) and explain why the effective Hamiltonian cannot be used in a controlled way beyond this order, where the effective action remains applicable (\autoref{app:E2}).

\subsection{\label{app:E1}Equivalence at lowest order}

\emph{Energy-dependent effective Hamiltonian.} The Feshbach--Fano partitioning approach~\cite{Feshbach1964,Fano1961}, widely used in the literature~\cite{Gallinet2011,Jing2012,Shamshutdinova2008,Lentrodt2020,Rotter2009} and recently applied to cavity-induced current--current interactions in the context of superconductivity~\cite{Andolina2024}, projects the Schr\"odinger equation $\hat H\ket{\Psi}=E\ket{\Psi}$ onto the subspace without photons, $\hat P=\hat I_{\mathrm{q}}\otimes\ket{0}_{\mathrm{ph}}\lbra{\mathrm{ph}}{0}$. Eliminating the component of $\ket{\Psi}$ in the complementary subspace, $\hat Q=\hat I-\hat P$, gives the exact equation $\hat H_P(E)\,\hat P\ket{\Psi}=E\,\hat P\ket{\Psi}$, with the energy-dependent effective Hamiltonian
\begin{equation}\label{eq:HP_exact}
    \hat H_P(E)=\hat P\hat H\hat P+\hat P\hat H\hat Q\,\big(E-\hat Q\hat H\hat Q\big)^{-1}\hat Q\hat H\hat P .
\end{equation}
For the Hamiltonian of \autoref{eq:total_H}, $\hat P\hat H\hat P=\hat H_{\mathrm{q}}+\hat V_{\mathrm{q}}+\hat V_{\mathrm{ren}}$ on the matter Hilbert space, where $\hat V_{\mathrm{ren}}$ is the vacuum expectation value of the diamagnetic term (\autoref{app:B-2}), while the linear coupling $-\int d^3r\,\hat{\bJ}\cdot\hat{\bF}$ connects $\hat P$ only to the one-photon sector of $\hat Q$. Keeping only this sector and replacing $\hat Q\hat H\hat Q$ by $\hat Q(\hat H_{\mathrm{q}}+\hat H_{\mathrm{ph}})\hat Q$, which is exact to second order in the light--matter coupling, we obtain
\begin{equation}\label{eq:Heff_general}
    \hat H_{\mathrm{eff}}(E) = \hat H_{\mathrm{q}} + \hat V_{\mathrm{q}} + \hat{V}_{\mathrm{cav}}\left(E\right),
\end{equation}
with
\begin{multline}\label{eq:Vcav_E}
    \hat V_{\mathrm{cav}}(E) = \hat V_{\mathrm{ren}}
    \\
    + \int d^3r\int d^3r'\,\hat{\bJ}\left(\vec{r}\right)\cdot\hat{\boldsymbol{\mathcal{K}}}(\vec{r},\vec{r}';E)\cdot\hat{\bJ}^{\dagger}\left(\vec{r}'\right),
\end{multline}
whose kernel blocks follow from \autoref{eq:F_linear} and \autoref{eq:Gamma_def},
\begin{equation}\label{eq:K_E}
    \hat{\boldsymbol{\mathcal{K}}}_{ab}(\vec{r},\vec{r}';E) = \frac{\hbar}{\pi\varepsilon_0c^2}\int_{0}^{\infty}d\omega\ \frac{\boldsymbol{\Gamma}_{ab}\left(\vec{r},\vec{r}^{\prime},\omega\right)}{E - \hat H_{\mathrm{q}} -\hbar\omega},
\end{equation}
with $\boldsymbol{\Gamma}_{ab}$ given in \autoref{eq:Gamma_table}. The dependence on the unknown total energy $E$ reflects the dynamical nature of the coupling between both subspaces; in practice, $E$ is replaced by the unperturbed ground-state energy $E_0$ of $\hat H_{\mathrm{q}}$. Throughout this appendix, ``lowest order'' refers to first order in $\hat V_{\mathrm{cav}}$, i.e., to second order in the light--matter coupling.

\emph{Cancellation of the bare Coulomb interaction.} As in the action formalism, the bare Coulomb interaction $\hat V_{\mathrm{q}}$ in \autoref{eq:Heff_general} is canceled by part of $\hat V_{\mathrm{cav}}(E)$. Writing $(E-\hat H_{\mathrm{q}}-\hbar\omega)^{-1}=-(\hbar\omega)^{-1}+(E-\hat H_{\mathrm{q}})[\hbar\omega(E-\hat H_{\mathrm{q}}-\hbar\omega)]^{-1}$, the energy-independent first term gives, for the longitudinal block of reciprocal media, $-(\pi\varepsilon_0c^2)^{-1}\int_0^\infty d\omega\,\omega\,{}^\parallel\GAH^\parallel=-\frac12\cW_L(i\nu\to0)$, as follows from the contour integration of \autoref{app:B-3} with the high-frequency limit (P4)~\cite{CarlosJ2024}. This is the static coupling of Refs.~\cite{Pantazopoulos2024,CarlosJ2024}. Its instantaneous term, $-\boldsymbol{\delta}^\parallel/2\varepsilon_0$, contributes $-(1/2\varepsilon_0)\int d^3r\,[\hat{\vec{P}}^\parallel]^2=-\hat V_{\mathrm{q}}$ to $\hat V_{\mathrm{cav}}(E)$, and the effective Hamiltonian becomes $\hat H_{\mathrm{eff}}(E)=\hat H_{\mathrm{q}}+\bar V_{\mathrm{cav}}(E)$, where $\bar V_{\mathrm{cav}}$ is obtained from $\hat V_{\mathrm{cav}}$ by removing this term from $\hat{\boldsymbol{\mathcal{K}}}_{EE}$. This is the Hamiltonian counterpart of \autoref{eq:Seff_linear_cancel}. Since $\hat{\vec{P}}^\parallel$ depends only on the positions of the charges, the ordering of the operators plays no role in this term.

\emph{Energy shift in both formalisms.} At lowest order, the energy shift predicted by the effective Hamiltonian is the first-order Rayleigh--Schr\"odinger correction, $\Delta E_H=\langle\psi_0|\bar V_{\mathrm{cav}}(E_0)|\psi_0\rangle$, with $\ket{\psi_0}$ the ground state of $\hat H_{\mathrm{q}}$. In the action formalism, expanding $Z=Z_{\mathrm{ph}}\int\mathcal{D}[\mathrm{matter}]\,e^{-S_{\mathrm{eff}}/\hbar}$ to first order in the interaction gives the free-energy shift $\Delta F=\langle S_{\mathrm{q}}^{\mathrm{int}}+S^{\mathrm{int}}_{\mathrm{cav}}\rangle_{\mathrm{q}}/\hbar\beta$, where $\langle\cdots\rangle_{\mathrm{q}}$ denotes, as in \autoref{app:D}, the path-integral average with the weight $e^{-S_{\mathrm{q}}/\hbar}$ of the free microscopic system. The contact term of $\cW_L$ cancels $S_{\mathrm{q}}^{\mathrm{int}}$ in this average exactly as above, so that both formalisms can be compared with the full kernels. Path-integral averages of products of matter fields are imaginary-time-ordered expectation values of the corresponding operators~\cite{NegeleOrland1988},
\begin{equation}\label{eq:action_average}
    \langle\bJ(1)\cdots\bJ(k)\rangle_{\mathrm{q}}=\frac{1}{Z_{\mathrm{q}}}\mathrm{Tr}_{\mathrm{q}}\Big[e^{-\beta\hat H_{\mathrm{q}}}\,\mathcal{T}_\tau\,\hat{\bJ}(1)\cdots\hat{\bJ}(k)\Big],
\end{equation}
with $j\equiv(\vec{r}_j,\tau_j)$, $\hat{\bJ}(\vec{r},\tau)=e^{\hat H_{\mathrm{q}}\tau/\hbar}\hat{\bJ}(\vec{r})e^{-\hat H_{\mathrm{q}}\tau/\hbar}$ and $\mathcal{T}_\tau$ the imaginary-time ordering. To compare with \autoref{eq:Vcav_E}, we write the cavity-mediated action of the linear coupling in imaginary time without symmetrization. Inserting \autoref{eq:covariance} into $-\frac12\bJ\cdot\cW\cdot\bJ$, both terms give the same contribution, since $\boldsymbol{\Gamma}^*_{ab}(\vec{r},\vec{r}',\omega)=[\boldsymbol{\Gamma}_{ba}(\vec{r}',\vec{r},\omega)]^{\mathrm{T}}$, and $S^{\mathrm{int}}_{\mathrm{cav}}=-\int d\tau\int d\tau'\int d^3r\int d^3r'\,\bJ(\vec{r},\tau)\cdot\boldsymbol{\mathcal{K}}(\vec{r},\vec{r}';\tau-\tau')\cdot\bJ(\vec{r}',\tau')$, with $\boldsymbol{\mathcal{K}}_{ab}(\vec{r},\vec{r}';\tau)=(\pi\varepsilon_0c^2)^{-1}\int_0^\infty d\omega\,\boldsymbol{\Gamma}_{ab}(\vec{r},\vec{r}',\omega)\mathcal{D}_\omega(\tau)$. At this order, the diamagnetic term adds $S_{\mathrm{dia}}\to S_{\mathrm{ren}}$ (\autoref{app:B-dia}). Hence
\begin{multline}\label{eq:first_order_action}
    \Delta F=\frac{\langle S_{\mathrm{ren}}+S_{\mathrm{q}}^{\mathrm{int}}\rangle_{\mathrm{q}}}{\hbar\beta}
    \\
    -\frac{1}{\hbar\beta}\int_0^{\hbar\beta}\!d\tau\int_0^{\hbar\beta}\!d\tau'\int d^3r\int d^3r'
    \\
    \times\frac{1}{Z_{\mathrm{q}}}\mathrm{Tr}_{\mathrm{q}}\Big[e^{-\beta\hat H_{\mathrm{q}}}\mathcal{T}_\tau\,\hat{\bJ}(\vec{r},\tau)\cdot\boldsymbol{\mathcal{K}}(\vec{r},\vec{r}';\tau-\tau')\cdot\hat{\bJ}^\dagger(\vec{r}',\tau')\Big].
\end{multline}
At $T=0$, $\mathcal{D}_\omega(\tau)=\Theta(\tau)e^{-\omega\tau}$, so that only $\tau>\tau'$ contributes, where $\mathcal{T}_\tau$ places $\hat{\bJ}(\tau)$ to the left; the thermal trace becomes the ground-state expectation value, and $\langle\psi_0|\hat{\bJ}(\tau)\cdots\hat{\bJ}^\dagger(\tau')|\psi_0\rangle=\langle\psi_0|\hat{\bJ}\,e^{-(\hat H_{\mathrm{q}}-E_0)(\tau-\tau')/\hbar}\cdots\hat{\bJ}^\dagger|\psi_0\rangle$. The integral over $s=\tau-\tau'\in(0,\infty)$ then produces the resolvent through the identity $(E_0-\hat H_{\mathrm{q}}-\hbar\omega)^{-1}=-\hbar^{-1}\int_0^\infty ds\,e^{-\omega s}e^{-(\hat H_{\mathrm{q}}-E_0)s/\hbar}$, valid for $\omega>0$ since $\hat H_{\mathrm{q}}-E_0\geq0$, and the remaining integral over $\tau'$ gives a factor $\hbar\beta$: the resolvent of the effective Hamiltonian is replaced by the imaginary-time evolution of the matter. Hence
\begin{multline}\label{eq:first_order_equiv}
    \Delta F\to\langle\psi_0|\hat V_{\mathrm{q}}+\hat V_{\mathrm{ren}}|\psi_0\rangle
    \\
    +\int d^3r\int d^3r'\,\langle\psi_0|\hat{\bJ}(\vec{r})\cdot\hat{\boldsymbol{\mathcal{K}}}(\vec{r},\vec{r}';E_0)\cdot\hat{\bJ}^\dagger(\vec{r}')|\psi_0\rangle
    \\
    =\langle\psi_0|\hat V_{\mathrm{q}}+\hat V_{\mathrm{cav}}(E_0)|\psi_0\rangle=\langle\psi_0|\bar V_{\mathrm{cav}}(E_0)|\psi_0\rangle=\Delta E_H,
\end{multline}
for every block of the kernel. The noncommutativity of $\hat H_{\mathrm{q}}$ with the currents, which complicates the evaluation of \autoref{eq:K_E}, is handled automatically by the imaginary-time evolution of the currents.

\emph{Explicit check for the 2DEG.} In the subwavelength limit, only the longitudinal block contributes. With $\omega^2\,{}^\parallel\GAH^\parallel=-c^2\,\overrightarrow\nabla\otimes\overrightarrow\nabla'\,\Im\,\mathrm{g}$ for reciprocal media (\autoref{app:B-4}), two integrations by parts, $\overrightarrow\nabla\cdot\hat{\vec{P}}^\parallel=-\hat\rho$ and $\hat\rho_{\vec{q}_\parallel}=-e\,\hat n_{\vec{q}_\parallel}$, the scattering part of $\hat V_{\mathrm{cav}}(E)$ becomes
\begin{multline}\label{eq:VLs_E}
    \hat V^{(s)}_L(E)=-\frac{\hbar e^2}{\pi\varepsilon_0A}\sum_{\vec{q}_\parallel\neq0}\int_0^\infty d\omega\,\Im\tilde{\mathrm{g}}^{(s)}(q_\parallel,z_0,z_0,\omega)
    \\
    \times\hat n_{\vec{q}_\parallel}\,\frac{1}{E-\hat H_{\mathrm{q}}-\hbar\omega}\,\hat n_{-\vec{q}_\parallel},
\end{multline}
the Hamiltonian counterpart of $S_L^{(s)}$, \autoref{eq:VL_0_2deg}. On the side of the action, the lowest-order term of \autoref{eq:u_correction} with $\chit\to\chi_0$ is \autoref{eq:u_first}. We insert the spectral representation of $U_s$, which follows from \autoref{eq:kernel_VL_s_2} for reciprocal media,
\begin{equation}\label{eq:Us_spectral}
    U_s(q_\parallel,i\nu)=\frac{e^2}{\pi\varepsilon_0}\int_0^\infty d\omega\,\frac{2\omega}{\omega^2+\nu^2}\,\Im\tilde{\mathrm{g}}^{(s)}(q_\parallel,z_0,z_0,\omega),
\end{equation}
and the particle--hole representation of $\chi_0$, \autoref{eq:chi0_ph}. The frequency integral is elementary,
\begin{equation}\label{eq:nu_integral}
    \int_{-\infty}^{\infty}\frac{d\nu}{2\pi}\,\frac{2\omega}{\omega^2+\nu^2}\,\frac{2\Delta}{\Delta^2+\hbar^2\nu^2}=\frac{2}{\hbar\omega+\Delta},
\end{equation}
and, with a factor of two from the spin sum and $A^{-1}\sum_{\vec{k}_\parallel}\to\int d^2k_\parallel/(2\pi)^2$,
\begin{multline}\label{eq:u_correction_old}
    \Delta u^{(s)}_{1}=\frac{2e^2\hbar}{\pi\varepsilon_0} \int_{0}^{\infty}d\omega \int\frac{d^2 q_{\parallel}}{\left(2\pi\right)^2}\int\frac{d^2 k_{\parallel}}{\left(2\pi\right)^2}
    \\
    \times\Theta\left(\abs{\vec{k}_{\parallel}+\vec{q}_{\parallel}}-k_F\right)\Theta\left(k_F-\abs{\vec{k}_{\parallel}}\right)
    \\
    \times\frac{\Im \tilde{\mathrm{g}}^{\left(s\right)}\left(q_{\parallel},z_0,z_0,\omega\right)}{\hbar\omega+\left(\varepsilon_{\vec{k}_{\parallel}+\vec{q}_{\parallel}}-\varepsilon_{\vec{k}_{\parallel}}\right)}.
\end{multline}
This is exactly $\langle\mathrm{FS}|\hat V^{(s)}_L(E_0)|\mathrm{FS}\rangle/A$, the expectation value of \autoref{eq:VLs_E} in the noninteracting Fermi sea, $\ket{\mathrm{FS}}=\prod_{\sigma}\prod_{|\vec{k}_\parallel|<k_F}\hat c^\dagger_{\vec{k}_\parallel\sigma}\ket{\mathrm{vac}}$, with $\hat c^\dagger_{\vec{k}_\parallel\sigma}$ the creation operator of an electron in the state $\psi_{\vec{k}_\parallel,1}$ of the lowest subband with spin $\sigma$ and $\ket{\mathrm{vac}}$ the state without electrons. Indeed, $\hat n_{-\vec{q}_\parallel}\ket{\mathrm{FS}}$ is a superposition of particle--hole pairs with excitation energies $\Delta=\varepsilon_{\vec{k}_\parallel+\vec{q}_\parallel}-\varepsilon_{\vec{k}_\parallel}>0$, on which $(E_0-\hat H_{\mathrm{q}}-\hbar\omega)^{-1}=-(\hbar\omega+\Delta)^{-1}$, so that
\begin{multline}\label{eq:FS_average}
    \langle\mathrm{FS}|\hat n_{\vec{q}_\parallel}\frac{1}{E_0-\hat H_{\mathrm{q}}-\hbar\omega}\hat n_{-\vec{q}_\parallel}|\mathrm{FS}\rangle
    \\
    =-\sum_{\vec{k}_\parallel,\sigma}\frac{\Theta\big(\abs{\vec{k}_\parallel+\vec{q}_\parallel}-k_F\big)\Theta\big(k_F-\abs{\vec{k}_\parallel}\big)}{\hbar\omega+\varepsilon_{\vec{k}_\parallel+\vec{q}_\parallel}-\varepsilon_{\vec{k}_\parallel}}
\end{multline}
for $\vec{q}_\parallel\neq0$. Inserting \autoref{eq:FS_average} into \autoref{eq:VLs_E} gives \autoref{eq:u_correction_old}, which includes both the self-image and the exchange contributions, which arise from the product of the two density operators. The denominator, always positive, reflects the nonresonant nature of the interaction: the energy of a virtual cavity excitation, $\hbar\omega$, adds to that of a virtual particle--hole pair, $\Delta$. In \autoref{eq:u_correction}, by contrast, the particle--hole pairs are replaced by the collective excitations of the screened 2DEG.

\subsection{\label{app:E2}Why the effective Hamiltonian cannot be extended beyond lowest order}

The Feshbach--Fano equation $\hat H_P(E)\hat P\ket{\Psi}=E\hat P\ket{\Psi}$, \autoref{eq:HP_exact}, is exact with the full resolvent $(E-\hat Q\hat H\hat Q)^{-1}$. The effective Hamiltonian \autoref{eq:Heff_general} retains only the one-photon sector of $\hat Q$ and replaces $\hat Q\hat H\hat Q\to\hat Q\hat H_0\hat Q$, i.e., it is of second order in the light--matter coupling, and its expectation value gives the energy correction to first order in $\hat V_{\mathrm{cav}}$ (\autoref{app:E1}). Beyond this lowest order, the truncated object cannot be used in a controlled way, for three reasons.

\emph{(i) Exact energy: lack of size extensivity.} Keeping the total energy $E$ in the resolvent and solving $\hat H_{\mathrm{eff}}(E)\hat P\ket{\Psi}=E\hat P\ket{\Psi}$ self-consistently corresponds to Brillouin--Wigner perturbation theory~\cite{Brillouin1932}. With the truncated $\hat Q$ sector, this procedure is not size extensive~\cite{ShavittBartlett2009}: the energy of $N$ independent subsystems is not $N$ times that of one. Consider $N$ identical, independent subsystems, each with a ground state coupled with strength $g$ to an excited state at energy $\Delta$. The exact energy shift is $N(\Delta-\sqrt{\Delta^2+4g^2})/2\simeq-Ng^2/\Delta$, proportional to $N$. In the Feshbach approach, $\hat P$ projects on the state in which all subsystems are in their ground state, and the truncation keeps in $\hat Q$ only the $N$ singly excited states, with unperturbed energy $\Delta$. The self-consistent equation then reads $\Delta E=Ng^2/(\Delta E-\Delta)$, whose solution, $\Delta E=(\Delta-\sqrt{\Delta^2+4Ng^2})/2$, grows only as $-g\sqrt{N}$ for $N\to\infty$. Expanded in powers of $g$, it contains at fourth order the term $N^2g^4/\Delta^3$, whose unlinked part, $N(N-1)g^4/\Delta^3$, describes pairs of different subsystems excited one after the other; in the exact theory, it is canceled by the contribution $-N(N-1)g^4/\Delta^3$ of the doubly excited states removed by the truncation, which leaves the extensive result $Ng^4/\Delta^3$. For the 2DEG, the shift of the total energy, $A|\Delta u^{(s)}|$, is extensive and exceeds the microscopic energy scales in the denominators as soon as the system contains more than a few electrons; the self-consistent solution then yields a correction per unit area that vanishes in the thermodynamic limit. For the same reason, the Hellmann--Feynman theorem acquires the factor $(1-\langle\partial_E\hat V_{\mathrm{cav}}\rangle)^{-1}$, which involves the extensive photon admixture, so that the coupling-constant integration of \autoref{app:D} cannot be performed on $\hat H_{\mathrm{eff}}(E)$.

\emph{(ii) Unperturbed energy: missing processes.} Setting $E=E_0$ restores size extensivity at lowest order, but iterating $\hat V_{\mathrm{cav}}(E_0)$ in Rayleigh--Schrödinger perturbation theory does not generate the higher-order RPA terms correctly. The second ring diagram, $\propto(U_s\chi_0)^2$, contains time orderings with two virtual photons simultaneously in flight. These processes live in the two-photon sector of $\hat Q$, which was eliminated in the derivation of \autoref{eq:Heff_general}, but they are of the same order as the orderings with one photon at a time that iteration does generate. Recovering them requires the full resolvent, i.e., going back to the full light--matter problem.

\emph{(iii) Screening by the bulk interaction.} The resolvent in \autoref{eq:K_E} contains only $\hat H_{\mathrm{q}}$, so that the bulk Coulomb interaction among the charges enters the effective Hamiltonian only additively. As shown in Sec.~\ref{sec:3}, the self-screening of the 2DEG by its own bulk interaction is the dominant many-body correction, and it requires resumming $U_0$ to all orders in the response of the matter. Moreover, the effective Hamiltonian requires an adiabatic approximation to recover a static bulk Coulomb interaction, whereas the action formalism keeps the bulk interaction fully dynamical at no extra cost.

All three problems are resolved by the imaginary-time formalism. The trace over the field is exact, so all multi-photon processes generated by the linear coupling are included; the logarithm of the partition function contains only linked contributions (Goldstone's linked-cluster theorem~\cite{Goldstone1957}), so that every approximation is size extensive; and the effective action has no energy dependence, so it can be combined with the standard machinery of many-body theory, such as the coupling-constant integration and the RPA used in this work. Note that the energy dependence of the effective Hamiltonian does not disappear in the action formalism. It reappears \emph{locally}, as the Matsubara frequency carried by each interaction line, which is the correct many-body counterpart of the energy dependence of the Brillouin--Wigner effective Hamiltonian.

\section{\label{app:F}Additional details on the Results}

\subsection{\label{app:Fbg}Plasmonic substrate with a background permittivity}

\begin{figure*}
    \centering
    \includegraphics[width=\linewidth]{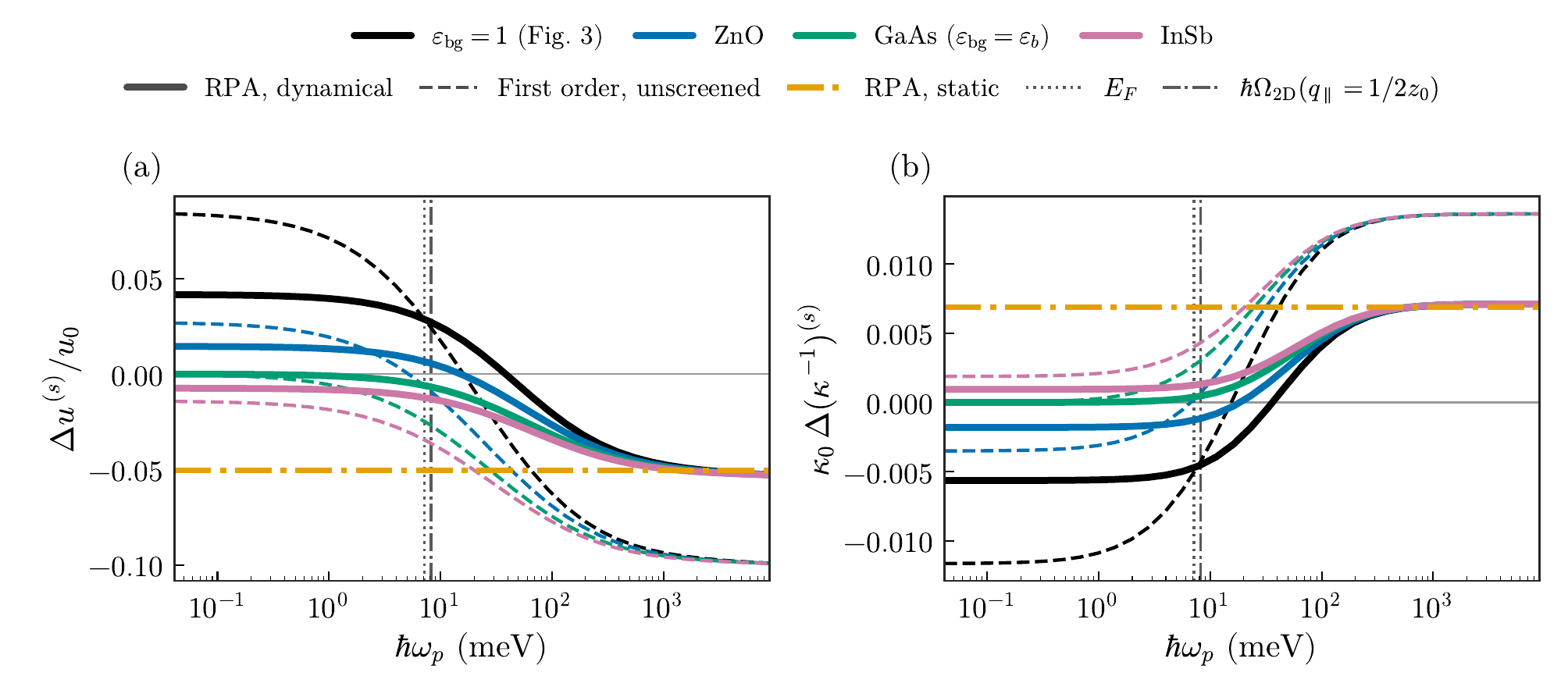}
    \caption{Cavity-induced correction to (a) the ground-state energy density and (b) the inverse compressibility of a 2DEG at $z_0=15$~nm above a plasmonic substrate with a background permittivity, \autoref{eq:eps_plasma_bg}, as a function of the plasma energy. Colors label the host: $\varepsilon_{\mathrm{bg}}=1$ as in \autoref{fig:fig2_plasmon}(c,d) (black), ZnO~\cite{Ashkenov2003} (blue), GaAs, identical to the background matter (green), and InSb~\cite{Chochol2016} (purple). Thick solid lines: dynamical RPA; thin dashed lines: unscreened first order. The dash-dotted orange line is the RPA with static interactions, which is the same for all hosts. The vertical lines mark $E_F$ (dotted) and the 2D plasmon energy $\hbar\Omega_{\mathrm{2D}}$ at $q_\parallel=1/2z_0$ (dash-dotted).}
    \label{fig:background}
\end{figure*}

The Drude model of \autoref{eq:eps_plasma} describes the free carriers of the substrate in vacuum, so that the substrate becomes transparent, $\varepsilon_s(i\nu)\to1$, for $\nu\gg\omega_p$. In a doped semiconductor, in contrast, the free carriers add their Drude response to the polarization of the host crystal, i.e., of its optical phonons, typically in the THz range, and of its interband transitions~\cite{Han2009}. Above $\omega_p$, the permittivity therefore tends to that of the undoped host: to its static lattice value $\varepsilon_0$ below the optical phonons, and to its high-frequency permittivity $\varepsilon_\infty$ between the phonons and the interband transitions. It approaches $1$ only beyond the optical range. Moreover, the plasma frequency of a given material can only be tuned over a limited range, by doping or temperature~\cite{Han2009,Law2012}, so that the sweep of \autoref{fig:fig2_plasmon}(c,d) over six orders of magnitude in $\omega_p$ corresponds to different materials. To assess the role of the host, we replace \autoref{eq:eps_plasma} by
\begin{equation}\label{eq:eps_plasma_bg}
    \varepsilon_s(\omega) = \varepsilon_{\mathrm{bg}}(\omega) - \frac{\omega_p^2}{\omega\left(\omega+i\gamma_p\right)},
\end{equation}
with $\gamma_p=0.01\,\omega_p$ and a background permittivity $\varepsilon_{\mathrm{bg}}$ of the two-Lorentz-oscillator form of \autoref{eq:eps_b}, with a polar phonon at $\omega_T$, which takes the permittivity from $\varepsilon_0$ to $\varepsilon_\infty$, and an effective interband transition at $\omega_e$, above which $\varepsilon_{\mathrm{bg}}\to1$. We consider three hosts. (i) ZnO, the host of doped transparent conducting oxides, whose high-frequency permittivity is lower than that of the GaAs background: we use the ordinary-ray parameters of Ref.~\cite{Ashkenov2003}, $\hbar\omega_T=50.8$~meV ($410$~cm$^{-1}$), $\varepsilon_0=7.7$ and $\varepsilon_\infty=3.7$, and $\hbar\omega_e=3.37$~eV, the band gap. (ii) GaAs, i.e., a doped substrate made of the same material as the background matter, with the parameters of \autoref{eq:eps_b}. (iii) InSb, the semiconductor of Ref.~\cite{Han2009}, whose high-frequency permittivity is larger than that of GaAs: we use the parameters of Ref.~\cite{Chochol2016}, $\hbar\omega_T=22.2$~meV ($179$~cm$^{-1}$), $\hbar\gamma_T=0.22$~meV, $\varepsilon_0=17.1$ and $\varepsilon_\infty=15.1$, together with an effective interband transition at $\hbar\omega_e=2$~eV, close to its $E_1$ critical point. Unless stated otherwise, the damping rates are $1\%$ of the corresponding frequencies. The results at $z_0=15$~nm are shown in \autoref{fig:background}, together with those of \autoref{fig:fig2_plasmon}(c,d) ($\varepsilon_{\mathrm{bg}}=1$).

The static limit is not affected by the host: the Drude term diverges for $\nu\to0$, so that $R(0)=-1$, and the static RPA is the same for all hosts. The metallic plateau at large $\omega_p$ is also unchanged. The host only modifies the plateau at low $\omega_p$, where $\varepsilon_s(i\nu)\simeq\varepsilon_{\mathrm{bg}}(i\nu)$ over the spectral range relevant for the 2DEG, and hence $R\simeq(\varepsilon_b-\varepsilon_{\mathrm{bg}})/(\varepsilon_b+\varepsilon_{\mathrm{bg}})$. The sign of the dynamical correction in this regime is therefore set by the permittivity of the host relative to that of the background matter. For ZnO, $\varepsilon_{\mathrm{bg}}<\varepsilon_b$, so that $R>0$ and the dynamical correction keeps the sign opposite to the static one, although reduced in magnitude ($\Delta u^{(s)}/u_0=+0.015$ in RPA, versus $+0.042$ for $\varepsilon_{\mathrm{bg}}=1$ and $-0.050$ in the static RPA). For GaAs, $R=0$ and the cavity has no effect at low $\omega_p$. For InSb, $\varepsilon_{\mathrm{bg}}>\varepsilon_b$, so that $R<0$ and the dynamical correction has the same sign as the static one, but it is almost seven times smaller ($\Delta u^{(s)}/u_0=-0.0075$). In all cases, the static approximation fails at low $\omega_p$, either in sign or in magnitude, and the compressibility follows the same trends.

The crossover, in contrast, is barely modified. In RPA, the crossover plasma energy increases from $\hbar\omega_p^*\approx49$~meV for $\varepsilon_{\mathrm{bg}}=1$ to $61$, $64$ and $67$~meV for ZnO, GaAs and InSb, respectively, because the background red-shifts the surface plasmon of the substrate, $\hbar\omega_p/(\varepsilon_{\mathrm{bg}}+\varepsilon_b)^{1/2}$. Evaluated with the permittivities at the relevant frequencies, $\hbar\nu\approx13$~meV, the surface-plasmon energy at the crossover is $12$--$14$~meV for all hosts, comparable to the 2D plasmon at $q_\parallel\sim1/2z_0$, as found for $\varepsilon_{\mathrm{bg}}=1$ in Sec.~\ref{sec:3}. The crossover is thus controlled by the ratio of the frequencies of the substrate excitations and of the 2D plasmon, independently of the host, whereas the high-frequency permittivity of the host determines the sign and the magnitude of the correction when the substrate excitations lie below those of the 2DEG.

\subsection{\label{app:F2}Larger distances and screening layer in modulation-doped heterostructures}

In this appendix, we first show the crossover of \autoref{fig:fig2_plasmon}(c,d) at a larger distance, $z_0=100$~nm, compatible with doped heterostructures. We then revisit the metallic substrate of \autoref{fig:fig1_plasmon} in the presence of a screening layer in such a heterostructure.

\begin{figure*}
    \centering
    \includegraphics[width=\linewidth]{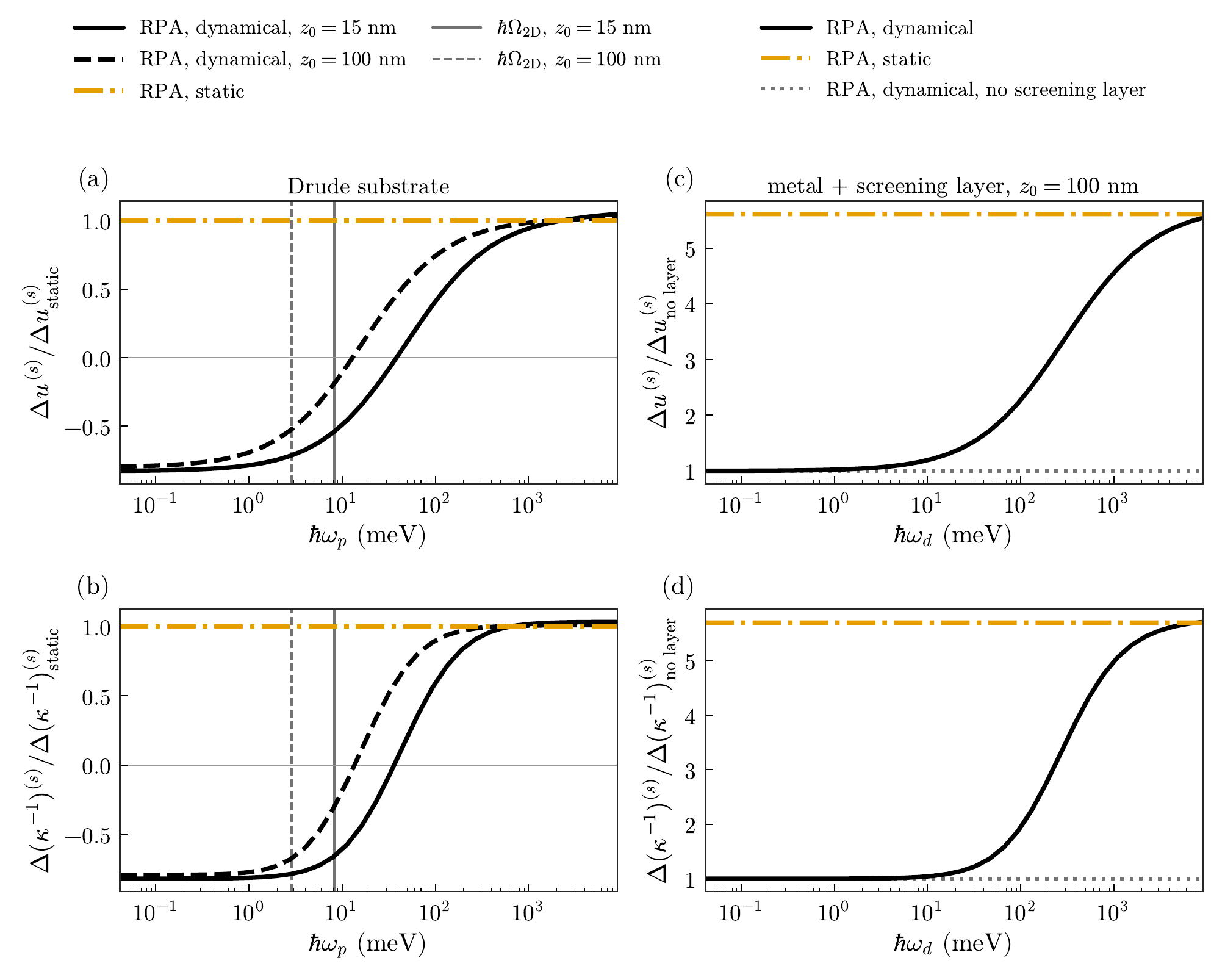}
    \caption{(a,b) Cavity-induced correction by a Drude substrate to (a) the ground-state energy density and (b) the inverse compressibility of a 2DEG at $z_0=15$~nm (solid) and $z_0=100$~nm (dashed) as a function of the plasma energy, normalized by the RPA with static interactions at the same distance (dash-dotted orange line). The vertical lines mark $\hbar\Omega_{\mathrm{2D}}(q_\parallel=1/2z_0)$ for $z_0=15$~nm (solid) and $z_0=100$~nm (dashed). (c,d) Cavity-induced correction by a metallic substrate ($\hbar\omega_p=8.95$~eV) to (c) the ground-state energy density and (d) the inverse compressibility of a 2DEG at $z_0=100$~nm in the presence of a screening layer of width $d=1$~nm located between $z=d_1=50$~nm and $z=d_2=51$~nm, as a function of the screening energy, normalized by the dynamical RPA without screening layer (layer replaced by background, dotted line). Solid black: dynamical RPA; dash-dotted orange: RPA with static interactions.}
    \label{fig:scrlayer}
\end{figure*}

\emph{Crossover at $z_0=100$~nm.} Figure~\ref{fig:scrlayer}(a,b) shows the dynamical RPA for the Drude substrate of \autoref{eq:eps_plasma} at $z_0=15$ and $100$~nm as a function of the plasma energy, normalized by the RPA with static interactions at the same distance, which does not depend on $\omega_p$. Both curves interpolate between the same plateaus: $\approx-0.8$ for a transparent substrate and $\approx1$ for a metallic one. Only the crossover shifts, from $\hbar\omega_p^*\approx49$~meV to $\approx17$~meV, in proportion to the 2D plasmon at $q_\parallel=1/2z_0$, $\hbar\Omega_{\mathrm{2D}}\approx8.2$ and $2.9$~meV. The static corrections themselves decrease from $\Delta u^{(s)}/u_0=-0.050$ to $-5.3\times10^{-4}$, and from $\kappa_0\Delta(\kappa^{-1})^{(s)}=6.9\times10^{-3}$ to $6.6\times10^{-5}$, i.e., by a factor of about $100$, close to the asymptotic $z_0^{-5/2}$ law.

\emph{Screening layer.} In doped heterostructures, not all the electrons released by the donors reach the 2DEG. Some of them remain in the vicinity of the donor layer, either in the doping layer itself or, in doping-well structures, in the X-band states of the surrounding AlAs layers~\cite{Friedland1996,Rossler2010}, where they form a low-mobility electron gas with a much larger effective mass~\cite{Reichl2014,Sammon2018} that can screen the substrate. We model this region as a layer of width $d=d_2-d_1=1$~nm located between $z=d_1$ and $z=d_2$, at mid-distance between the substrate and the 2DEG ($d_1=50$~nm, $z_0=100$~nm), with permittivity
\begin{equation}\label{eq:eps_d}
    \varepsilon_d(\omega) = \varepsilon_b(\omega) - \frac{\omega_d^2}{\omega\left(\omega+i\gamma_d\right)},
\end{equation}
where a Drude contribution added to the background permittivity accounts for the screening. Here, $\omega_d$ is the plasma frequency of the low-mobility electrons, which can be interpreted as an effective screening frequency, and $\gamma_d=0.01\,\omega_d$. The scalar Green function keeps the structure of \autoref{eq:scalar_green_function} for $z,z'>d_2$, with the scattering part $\tilde{\mathrm{g}}^{(s)}=\frac{1}{2\varepsilon_bq_\parallel}R_{\mathrm{eff}}e^{-q_\parallel(z+z'-2d_2)}$ and the effective reflection coefficient
\begin{equation}\label{eq:ref_plasma_3layers}
    R_{\mathrm{eff}}\left(q_{\parallel},\omega\right)=\frac{R_{bd}(\omega)+\tilde R(q_\parallel,\omega)\,e^{-2q_{\parallel}d}}{1+R_{bd}(\omega)\tilde R(q_\parallel,\omega)\,e^{-2q_{\parallel}d}},
\end{equation}
where
\begin{equation}\label{eq:Rtilde}
    \tilde R\left(q_{\parallel},\omega\right)=\frac{R_{db}(\omega)+R(\omega)\,e^{-2q_{\parallel}d_1}}{1+R_{db}(\omega)R(\omega)\,e^{-2q_{\parallel}d_1}}
\end{equation}
is the reflection coefficient at the lower boundary of the layer, including the background gap of width $d_1$ and the substrate [$R(\omega)$ is given by \autoref{eq:R_plasma}]. Here, $R_{bd}=(\varepsilon_b-\varepsilon_d)/(\varepsilon_b+\varepsilon_d)=-R_{db}$ is the reflection coefficient of the background--layer interface.

The results are displayed in \autoref{fig:scrlayer}(c,d). For low screening frequencies, the static RPA strongly deviates from the dynamical result: statically, the layer is a perfect conductor located only $z_0-d_2$ away from the 2DEG, and it screens the substrate completely, whereas over the relevant spectral range ($\nu\gg\omega_d$) the layer is transparent, $R_{bd}\approx0$, and plays no role. Accordingly, the dynamical RPA coincides with the result obtained without the screening layer, and the static RPA overestimates it by a factor of $5.6$ for the energy and $5.7$ for the compressibility. For large screening frequencies, the layer behaves as a metal at all relevant frequencies, and the dynamical result approaches the static one. In contrast to \autoref{fig:fig2_plasmon}(c,d), the crossover between both limits occurs at a much larger value of the screening frequency, $\hbar\omega_d\approx0.27$~eV. This does not imply that the relevant cavity excitation lies far above the excitations of the 2DEG. The parameter $\omega_d$ is the plasma frequency of the bulk material forming the layer, but a 1-nm-thick layer behaves as a 2D conducting sheet whose own plasmon is strongly red-shifted. At the wavevectors selected by the distance between the 2DEG and the layer, $q_\parallel\sim1/[2(z_0-d_2)]\approx0.01$~nm$^{-1}$, its energy is $\hbar\omega_d\,[q_\parallel d/2\varepsilon_{0,b}]^{1/2}[1-e^{-2q_\parallel d_1}]^{1/2}\approx0.016\,\hbar\omega_d$, where the last factor accounts for the screening by the metallic substrate. At the crossover, this sheet plasmon lies at $\approx4.3$~meV, comparable to the plasmon of the 2DEG at the same wavevector, $\approx4.2$~meV. As for the plasmonic substrate of \autoref{fig:fig2_plasmon}(c,d), the static picture thus breaks down when the excitation of the cavity becomes comparable to the 2D plasmon.

\subsection{\label{app:F1}Parameters for polar substrates}

In this appendix, we give the permittivity models, the parameters and the reflection coefficients of the realistic polar substrates of \autoref{fig:polar}, which support surface phonon polaritons and hyperbolic phonon polaritons. We keep the two-layer configuration of Sec.~\ref{sec:3} (substrate and GaAs background) and the 2DEG parameters, and change only the model of the substrate permittivity.

\emph{Uniaxial polar substrates: hBN and $\mathrm{Bi_2Se_3}$.} We first consider hBN and $\mathrm{Bi_2Se_3}$, the hyperbolic materials used in the cavities of Ref.~\cite{Riolo2025}. Their permittivity is the uniaxial tensor $\boldsymbol{\varepsilon}_s=\mathrm{diag}(\varepsilon_\parallel,\varepsilon_\parallel,\varepsilon_\perp)$, with in-plane ($\parallel$) and out-of-plane ($\perp$) components each described by Lorentz oscillators for the optical phonons and for the interband transitions. For a planar interface between an isotropic background and a uniaxial substrate with the optical axis along $z$, the electrostatic reflection coefficient is
\begin{equation}\label{eq:R_uniaxial}
    R(\omega)=\frac{\varepsilon_b(\omega)-\sqrt{\varepsilon_\parallel(\omega)\varepsilon_\perp(\omega)}}{\varepsilon_b(\omega)+\sqrt{\varepsilon_\parallel(\omega)\varepsilon_\perp(\omega)}},
\end{equation}
which supports hyperbolic phonon polaritons in the Reststrahlen bands where $\varepsilon_\parallel\varepsilon_\perp<0$. For hBN, we use for each component the two-Lorentz-oscillator form of \autoref{eq:eps_b} with the parameters of Ref.~\cite{Alfaromozaz2019} for natural-abundance hBN, $\varepsilon_{0,\parallel}=6.82$, $\varepsilon_{\infty,\parallel}=4.90$, $\hbar\omega_{T,\parallel}=169.36$~meV, $\hbar\gamma_{T,\parallel}=0.87$~meV, $\varepsilon_{0,\perp}=3.48$, $\varepsilon_{\infty,\perp}=2.95$, $\hbar\omega_{T,\perp}=94.23$~meV, $\hbar\gamma_{T,\perp}=0.25$~meV, and interband transitions at $\hbar\omega_{e}=6.1$~eV with $\gamma_{e}=0.01\,\omega_{e}$ for both components. These parameters agree within $2\%$ with those of Ref.~\cite{Woessner2015} used in Ref.~\cite{Riolo2025}. For $\mathrm{Bi_2Se_3}$, whose infrared response involves two phonons per component, we use
\begin{multline}\label{eq:eps_multi}
    \varepsilon_h(\omega)=1+\frac{\omega_e^2\,(\varepsilon_{\infty,h}-1)}{\omega_e^2-\omega^2-i\omega\gamma_e}
    \\
    +\sum_{j=1,2}\frac{S_{h,j}^2}{\omega_{T,h,j}^2-\omega^2-i\omega\gamma_{h,j}},\qquad h=\parallel,\perp,
\end{multline}
with the phonon parameters of Refs.~\cite{Wu2015,Pogna2021}, also used in Ref.~\cite{Riolo2025}: $\varepsilon_{\infty,\parallel}=29$, $(\hbar S_{\parallel,j},\hbar\omega_{T,\parallel,j})=(87.3,7.93)$ and $(6.82,15.5)$~meV; $\varepsilon_{\infty,\perp}=17.4$, $(\hbar S_{\perp,j},\hbar\omega_{T,\perp,j})=(35.1,16.7)$ and $(19.3,19.1)$~meV; and $\hbar\gamma_{h,j}=0.43$~meV. In contrast to the constant high-frequency permittivity of Refs.~\cite{Wu2015,Pogna2021,Riolo2025}, the first term includes the interband transitions across the narrow band gap~\cite{Martinez2017,Deshko2016}, $\hbar\omega_e=0.3$~eV, with $\gamma_e=0.01\,\omega_e$, so that $\varepsilon_h\to\varepsilon_{\infty,h}$ below the gap and $\varepsilon_h\to1$ well above it. This term lowers the response of the substrate at imaginary frequencies of a few hundred meV and increases the deviation of the static from the dynamical RPA at $n_{\mathrm{el}}=2\times10^{11}$~cm$^{-2}$ [\autoref{fig:polar}(c,d)] from about $20\%$, obtained with a constant $\varepsilon_{\infty,h}$, to about $35\%$. As in Ref.~\cite{Riolo2025}, we treat $\mathrm{Bi_2Se_3}$ as a bulk insulator and neglect its topological surface states and the free carriers of unintentional bulk doping, which would add a conducting sheet at the interface and further screen the substrate. The resulting cavity-induced corrections are discussed in Sec.~\ref{sec:3} [\autoref{fig:polar}(a--d)].

\emph{Isotropic polar substrate: $\mathrm{MAPbI_3}$.} As a realistic isotropic polar material with optical phonons in the THz range, we consider the hybrid perovskite $\mathrm{MAPbI_3}$. Its infrared permittivity is well described by a model with two polar phonons~\cite{Sendner2016},
\begin{multline}\label{eq:eps_gervais}
    \varepsilon_s(\omega)=1+\frac{\omega_e^2\,(\varepsilon_{\infty}-1)}{\omega_e^2-\omega^2-i\omega\gamma_e}
    \\
    +\varepsilon_\infty\left[\prod_{j=1,2}\frac{\omega_{L,j}^2-\omega^2-i\omega\gamma_{L,j}}{\omega_{T,j}^2-\omega^2-i\omega\gamma_{T,j}}-1\right],
\end{multline}
where the first term accounts for the interband transitions. We use the room-temperature parameters of Ref.~\cite{Sendner2016}: $\hbar\omega_{T,1}=4.0$~meV, $\hbar\omega_{L,1}=5.0$~meV, $\hbar\gamma_{T,1}=1.1$~meV, $\hbar\gamma_{L,1}=1.4$~meV, $\hbar\omega_{T,2}=7.8$~meV, $\hbar\omega_{L,2}=16.5$~meV, $\hbar\gamma_{T,2}=2.5$~meV, $\hbar\gamma_{L,2}=3.7$~meV and $\varepsilon_\infty=5.0$, together with $\hbar\omega_e=1.6$~eV, close to the band gap, and $\gamma_e=0.01\,\omega_e$. The static permittivity, $\varepsilon_s(0)\approx35$, is much larger than that of the GaAs background, whereas above the phonon resonances the substrate responds with $\varepsilon_\infty=5<\varepsilon_{\infty,b}$. On the imaginary-frequency axis, $\varepsilon_s(i\nu)$ crosses $\varepsilon_b(i\nu)$ at $\hbar\nu\approx9$~meV, so that the reflection coefficient, \autoref{eq:R_plasma}, and hence the cavity-mediated interaction, is attractive at lower and repulsive at higher frequencies. The resulting cavity-induced corrections are discussed in Sec.~\ref{sec:3} [\autoref{fig:polar}(e,f)].

\clearpage

\bibliography{references_vdef}

@book{CohenTannoudji1997,
  author = {Claude Cohen-Tannoudji and Jacques Dupont-Roc and Gilbert Grynberg},
  title = {Photons and Atoms: Introduction to Quantum Electrodynamics},
  publisher = {John Wiley \& Sons},
  year = {1997},
  edition = {1st},
  pages = {486},
  isbn = {9780471184331},
  doi = {10.1002/9783527618422},
  url = {https://onlinelibrary.wiley.com/doi/book/10.1002/9783527618422}
}

@article{Feshbach1964,
  author  = {Herman Feshbach},
  title   = {Unified Theory of Nuclear Reactions},
  journal = {Reviews of Modern Physics},
  volume  = {36},
  number  = {4},
  pages   = {1076--1078},
  year    = {1964},
  doi     = {10.1103/RevModPhys.36.1076},
  url     = {https://doi.org/10.1103/RevModPhys.36.1076}
}

@article{Hale2026,
  author    = {Hale, Lucy and Andberger, Johan and Koskas, Ethan and Lindel, Frieder and Beck, Mattias and Scalari, Giacomo and Faist, J{\'e}r{\^o}me},
  title     = {Multi-Mode Deep Strong Coupling in a Multi Quantum Well Fabry–Perot Cavity},
  journal   = {Advanced Optical Materials},
  volume    = {14},
  number    = {21},
  pages     = {e71288},
  year      = {2026},
  doi       = {10.1002/adom.71288},
  url       = {https://doi.org/10.1002/adom.71288}
}

@article{riolo2025polariton,
  title         = {Polariton-induced superconductivity in two-dimensional metals},
  author        = {Riolo, Riccardo and Koppens, Frank H. L. and Jarillo-Herrero, Pablo and Mazza, Giacomo and MacDonald, Allan H. and Polini, Marco},
  journal       = {arXiv preprint arXiv:2511.00608},
  year          = {2025},
  eprint        = {2511.00608},
  archivePrefix = {arXiv},
  primaryClass  = {cond-mat.str-el}
}

@article{carlsson2026casimir,
  title   = {Casimir stabilization of fluctuating electronic nematic order},
  author  = {Carlsson, Ola and Chattopadhyay, Sambuddha and Curtis, Jonathan B. and Lindel, Frieder and Graziotto, Lorenzo and Faist, J{\'e}r{\^o}me and Demler, Eugene},
  journal = {Nature Communications},
  volume  = {17},
  pages   = {9211},
  year    = {2026},
  doi     = {10.1038/s41467-026-75828-6}
}

@article{kotov2025casimir,
  title={Casimir-Lifshitz Theory for Cavity Modification of Ground-State Energy},
  author={Kotov, Oleg V and Feist, Johannes and Garc{\'\i}a-Vidal, Francisco J and Shegai, Timur O},
  journal={Physical Review Letters},
  volume={135},
  number={26},
  pages={263601},
  year={2025},
  doi={10.1103/v79d-tty5},
  publisher={APS}
}

@article{zhang2026cavity,
  author  = {Zhang, Hanxiang and Feng, Zexin and Lu, I-Te and Li, Zhiwei and Guo, Songhao and Shang, Qiuyu and Luan, Dening and Panmai, Mingcheng and Watanabe, Kenji and Taniguchi, Takashi and Rubio, Angel and Gao, Weibo},
  title   = {Cavity-enhanced superconductivity in the two-dimensional limit of {NbSe$_2$}},
  journal = {arXiv preprint arXiv:2606.19171},
  year    = {2026},
  eprint  = {2606.19171},
  archivePrefix = {arXiv},
  primaryClass = {cond-mat.supr-con}
}

@article{xu2026vacuum,
  author  = {Xu, Hongjing and Baydin, Andrey and Yi, Qinyan and Lu, I-Te and Zhu, Ningxu and Kritzell, T. Elijah and Doumani, Jacques and Kim, Dasom and Tay, Fuyang and Rubio, Angel and Kono, Junichiro},
  title   = {Vacuum-dressed superconductivity in {NbN} observed in a high-{Q} terahertz cavity},
  journal = {arXiv preprint arXiv:2601.08191},
  year    = {2026},
  eprint  = {2601.08191},
  archivePrefix = {arXiv},
  primaryClass = {cond-mat.supr-con}
}

@article{montanaro2026cavity,
  author  = {Montanaro, Angela and Plastovets, Vadim and Khatiwada, Nitesh and Fiore, Jacopo and Jarc, Giacomo and Alabbadi, Abdullah and Mastropasqua, Antonio and Rigoni, Enrico Maria and Mathengattil, Shahla Y. and Dal Zilio, Simone and Fassioli Olsen, Francesca and Novelli, Fabio and Winnerl, Stephan and Sentef, Michael A. and Kennes, Dante M. and Millis, Andrew J. and Piazza, Francesco and Fausti, Daniele},
  title   = {Cavity-enhanced superconducting response in an underdoped cuprate},
  journal = {arXiv preprint arXiv:2606.18084},
  year    = {2026},
  eprint  = {2606.18084},
  archivePrefix = {arXiv},
  primaryClass = {cond-mat.supr-con}
}

@misc{bretscher2026fluctuation,
  title         = {Fluctuation engineering in cavity quantum materials},
  author        = {Bretscher, Hope M. and Graziotto, Lorenzo and Michael, Marios H. and Montanaro, Angela and Lu, I-Te and Grankin, Andrey and McIver, James W. and Faist, J{\'e}r{\^o}me and Fausti, Daniele and Eckstein, Martin and Ruggenthaler, Michael and Rubio, Angel and Basov, D. N. and Hafezi, Mohammad and Claassen, Martin and Kennes, Dante M. and Sentef, Michael A.},
  year          = {2026},
  eprint        = {2604.08666},
  archivePrefix = {arXiv},
  primaryClass  = {cond-mat.mes-hall},
  doi           = {10.48550/arXiv.2604.08666},
  url           = {https://arxiv.org/abs/2604.08666}
}

@article{Fano1961,
  author  = {Ugo Fano},
  title   = {Effects of Configuration Interaction on Intensities and Phase Shifts},
  journal = {Physical Review},
  volume  = {124},
  number  = {6},
  pages   = {1866--1878},
  year    = {1961},
  doi     = {10.1103/PhysRev.124.1866},
  url     = {https://doi.org/10.1103/PhysRev.124.1866}
}

@book{Buhmann2012DispersionForcesI,
  author    = {Stefan Yoshi Buhmann},
  title     = {Dispersion Forces I: Macroscopic Quantum Electrodynamics and Ground-State Casimir, Casimir–Polder and van der Waals Forces},
  series    = {Springer Tracts in Modern Physics},
  volume    = {247},
  publisher = {Springer Berlin Heidelberg},
  year      = {2012},
  doi       = {10.1007/978-3-642-32484-0},
  isbn      = {978-3-642-32484-0},
  url       = {https://doi.org/10.1007/978-3-642-32484-0}
}

@article{Scheel2008,
  author  = {Scheel, S. and Buhmann, S. Y.},
  title   = {Macroscopic quantum electrodynamics -- concepts and applications},
  journal = {Acta Physica Slovaca},
  volume  = {58},
  number  = {5},
  pages   = {675--809},
  year    = {2008},
  doi     = {10.2478/v10155-010-0092-x}
}

@article{CarlosJ2024,
  title        = {General theory of cavity-mediated interactions between low-energy matter excitations},
  author       = {S{\'a}nchez Mart{\'\i}nez, Carlos J. and Lindel, Frieder and Garc{\'\i}a-Vidal, Francisco J. and Feist, Johannes},
  journal      = {The Journal of Chemical Physics},
  volume       = {161},
  number       = {19},
  pages        = {194303},
  year         = {2024},
  doi          = {10.1063/5.0231058},
}

@article{Andolina2024,
  author  = {Andolina, G. and De Pasquale, A. and Pellegrino, F. M. D. and Torre, I. and Koppens, F. H. L. and Polini, M.},
  title   = {Amperean superconductivity cannot be induced by deep subwavelength cavities in a two-dimensional material},
  journal = {Physical Review B},
  volume   = {109},
  number   = {10},
  pages    = {104513},
  year    = {2024},
  doi     = {10.1103/PhysRevB.109.104513},
  publisher = {American Physical Society}
}

@article{Riolo2025,
  author  = {Riccardo Riolo and Andrea Tomadin and Giacomo Mazza and
             Reza Asgari and Allan H. MacDonald and Marco Polini},
  title   = {Tuning Fermi liquids with polaritonic cavities},
  journal = {Proceedings of the National Academy of Sciences},
  volume  = {122},
  number  = {32},
  pages   = {e2407995122},
  year    = {2025},
  doi     = {10.1073/pnas.2407995122}
}

@article{Andolina2026,
  author = {Andolina, Gian Marcello and Ceccanti, Matteo and
            Turini, Bianca and Riolo, Riccardo and
            Polini, Marco and Schir{\'o}, Marco and
            Koppens, Frank H. L.},
  title = {Quantum electrodynamics of graphene Landau levels in a deep-subwavelength hyperbolic phonon-polariton cavity},
  journal = {Physical Review Research},
  volume = {8},
  number = {2},
  pages = {023044},
  year = {2026},
  doi = {10.1103/69jg-sq8r}
}

@book{GiulianiVignale2005,
  author    = {Gabriele F. Giuliani and Giovanni Vignale},
  title     = {Quantum Theory of the Electron Liquid},
  publisher = {Cambridge University Press},
  year      = {2005},
  address   = {Cambridge},
  isbn      = {978-0-521-82112-4},
  doi       = {10.1017/CBO9780511619915},
  url       = {https://doi.org/10.1017/CBO9780511619915}
}

@article{Buhmann2012,
  author  = {Buhmann, Stefan Yoshi and Butcher, David T. and Scheel, Stefan},
  title   = {Macroscopic quantum electrodynamics in nonlocal and nonreciprocal media},
  journal = {New Journal of Physics},
  volume  = {14},
  number  = {8},
  pages   = {083034},
  year    = {2012},
  doi     = {10.1088/1367-2630/14/8/083034}
}

@article{CasimirPolder1948,
    author  = {Casimir, H. B. G. and Polder, D.},
    title   = {The Influence of Retardation on the London-van der Waals Forces},
    journal = {Physical Review},
    volume  = {73},
    number  = {4},
    pages   = {360--372},
    year    = {1948},
    month   = {feb},
    doi     = {10.1103/PhysRev.73.360}
}

@article{Galego2019,
    author  = {Galego, Javier and Climent, Cl{\`a}udia and Garcia-Vidal, Francisco J. and Feist, Johannes},
    title   = {Cavity Casimir-Polder Forces and Their Effects in Ground-State Chemical Reactivity},
    journal = {Physical Review X},
    volume  = {9},
    pages   = {021057},
    year    = {2019},
    doi     = {10.1103/PhysRevX.9.021057}
}

@article{Maissen2014,
    author  = {Maissen, Curdin and Scalari, Giacomo and Valmorra, Federico and Beck, Mattias and Faist, J{\'e}r{\^o}me and Cibella, Sara and Leoni, Roberto and Reichl, Christian and Charpentier, Christophe and Wegscheider, Werner},
    title   = {Ultrastrong coupling in the near field of complementary split-ring resonators},
    journal = {Physical Review B},
    volume  = {90},
    pages   = {205309},
    year    = {2014},
    doi     = {10.1103/PhysRevB.90.205309}
}

@article{Scalari2012,
    author  = {Scalari, Giacomo and Maissen, Curdin and Tur{\v c}inkov{\'a}, Dana and Hagenm{\"u}ller, David and De Liberato, Simone and Ciuti, Cristiano and Reichl, Christian and Schuh, Dieter and Wegscheider, Werner and Beck, Mattias and Faist, J{\'e}r{\^o}me},
    title   = {Ultrastrong Coupling of the Cyclotron Transition of a 2D Electron Gas to a THz Metamaterial},
    journal = {Science},
    volume  = {335},
    number  = {6074},
    pages   = {1323--1326},
    year    = {2012},
    doi     = {10.1126/science.1216022}
}

@article{DeBernardis2018,
    author  = {De Bernardis, Daniele and Jaako, Tuomas and Rabl, Peter},
    title   = {Cavity quantum electrodynamics in the nonperturbative regime},
    journal = {Physical Review A},
    volume  = {97},
    number  = {4},
    pages   = {043820},
    year    = {2018},
    doi     = {10.1103/PhysRevA.97.043820}
}

@article{Bardeen1957,
  author  = {Bardeen, John and Cooper, Leon N. and Schrieffer, J. Robert},
  title   = {Theory of Superconductivity},
  journal = {Physical Review},
  volume  = {108},
  number  = {5},
  pages   = {1175--1200},
  year    = {1957},
  doi     = {10.1103/PhysRev.108.1175}
}

@article{Weiss1907,
  author  = {Weiss, Pierre},
  title   = {L'hypoth{\`e}se du champ mol{\'e}culaire et la propri{\'e}t{\'e} ferromagn{\'e}tique},
  journal = {Journal de Physique Th{\'e}orique et Appliqu{\'e}e},
  volume  = {6},
  pages   = {661--690},
  year    = {1907},
  doi     = {10.1051/jphystap:019070060066100}
}

@article{Klitzing1980,
  author  = {von Klitzing, Klaus and Dorda, Gerhard and Pepper, Michael},
  title   = {New Method for High-Accuracy Determination of the Fine-Structure Constant Based on Quantized Hall Resistance},
  journal = {Physical Review Letters},
  volume  = {45},
  number  = {6},
  pages   = {494--497},
  year    = {1980},
  doi     = {10.1103/PhysRevLett.45.494}
}

@book{Chaikin1995,
  author    = {Chaikin, Paul M. and Lubensky, T. C.},
  title     = {Principles of Condensed Matter Physics},
  publisher = {Cambridge University Press},
  year      = {1995},
  doi       = {10.1017/CBO9780511813467}
}

@article{Bao2022,
  author  = {Bao, Changhua and Tang, Peizhe and Sun, Dong and Zhou, Shuyun},
  title   = {Light-induced emergent phenomena in 2D materials and topological materials},
  journal = {Nature Reviews Physics},
  volume  = {4},
  pages   = {33--48},
  year    = {2022},
  doi     = {10.1038/s42254-021-00388-1}
}

@article{Oka2019,
  author  = {Oka, Takashi and Kitamura, Sota},
  title   = {Floquet Engineering of Quantum Materials},
  journal = {Annual Review of Condensed Matter Physics},
  volume  = {10},
  pages   = {387--408},
  year    = {2019},
  doi     = {10.1146/annurev-conmatphys-031218-013423}
}

@article{GarciaVidal2021,
author = {Francisco J. Garc\'{\i}a-Vidal  and Cristiano Ciuti  and Thomas W. Ebbesen },
title = {Manipulating matter by strong coupling to vacuum fields},
journal = {Science},
volume = {373},
number = {6551},
pages = {eabd0336},
year = {2021},
doi = {10.1126/science.abd0336},
}

@article{Schlawin2022,
    author = {Schlawin, F. and Kennes, D. M. and Sentef, M. A.},
    title = "{Cavity quantum materials}",
    journal = {Applied Physics Reviews},
    volume = {9},
    number = {1},
    pages = {011312},
    year = {2022},
    month = {02},
    issn = {1931-9401},
    doi = {10.1063/5.0083825},
}

@article{Purcell1946,
 author = {Purcell, E. M.},
 doi = {10.1103/PhysRev.69.674.2},
 journal = {Phys. Rev.},
 month = jun,
 number = {11-12},
 pages = {681},
 title = {{Spontaneous {{Emission Probabilities}} at {{Radio Frequencies}}}},
 urldate = {2019-11-08},
 volume = {69},
 year = {1946}
}

@article{GonzalezTudela2024,
author = {González-Tudela, Alejandro and Reiserer, Andreas and Garc\'{\i}a-Ripoll, Juan Jos\'{\e} and Garc\'{\i}a-Vidal, Francisco J.},
title = {Light–matter interactions in quantum nanophotonic devices},
journal = {Nature Reviews Physics},
volume = {6},
issue = {3},
pages = {166--179},
year = {2024},
doi = {10.1038/s42254-023-00681-1},
}

@article{Baydin2025,
  author    = {Baydin, Andrey and Zhu, Hanyu and Bamba, Motoaki and Hazzard, Kaden R. A. and Kono, Junichiro},
  title     = {Perspective on the quantum vacuum in matter},
  journal   = {Optical Materials Express},
  volume    = {15},
  number    = {8},
  pages     = {1833--1846},
  year      = {2025},
  doi       = {10.1364/OME.569339},
}

@article{Hutchison2012,
 author = {Hutchison, James A. and Schwartz, Tal and Genet, Cyriaque and Devaux, Elo{\"i}se and Ebbesen, Thomas W.},
 doi = {10.1002/anie.201107033},
 issn = {1521-3773},
 journal = {Angew. Chem. Int. Ed.},
 month = feb,
 number = {7},
 pages = {1592},
 title = {{Modifying {{Chemical Landscapes}} by {{Coupling}} to {{Vacuum Fields}}}},
 urldate = {2021-08-25},
 volume = {51},
 year = {2012}
}

@article{JFeist2015,
  title = {Extraordinary Exciton Conductance Induced by Strong Coupling},
  author = {Feist, Johannes and Garcia-Vidal, Francisco J.},
  journal = {Phys. Rev. Lett.},
  volume = {114},
  issue = {19},
  pages = {196402},
  numpages = {5},
  year = {2015},
  month = {May},
  publisher = {American Physical Society},
  doi = {10.1103/PhysRevLett.114.196402},
  url = {https://link.aps.org/doi/10.1103/PhysRevLett.114.196402}
}

@article{JSchachenmayer2015,
  title = {Cavity-Enhanced Transport of Excitons},
  author = {Schachenmayer, Johannes and Genes, Claudiu and Tignone, Edoardo and Pupillo, Guido},
  journal = {Phys. Rev. Lett.},
  volume = {114},
  issue = {19},
  pages = {196403},
  numpages = {6},
  year = {2015},
  month = {May},
  publisher = {American Physical Society},
  doi = {10.1103/PhysRevLett.114.196403},
  url = {https://link.aps.org/doi/10.1103/PhysRevLett.114.196403}
}

@article{Coles2014,
 author = {Coles, David M. and Somaschi, Niccolo and Michetti, Paolo and Clark, Caspar and Lagoudakis, Pavlos G. and Savvidis, Pavlos G. and Lidzey, David G.},
 doi = {10.1038/nmat3950},
 issn = {1476-1122},
 journal = {Nat. Mater.},
 month = may,
 number = {7},
 pages = {712},
 pmid = {24793357},
 title = {{Polariton-Mediated Energy Transfer between Organic Dyes in a Strongly Coupled Optical Microcavity}},
 urldate = {2014-07-22},
 volume = {13},
 year = {2014}
}

@article{Latini2021,
  author  = {Latini, Simone and Shin, Dongbin and Sato, Shunsuke A. and Sch{\"a}fer, Christian and De Giovannini, Umberto and H{\"u}bener, Hannes and Rubio, Angel},
  title   = {The ferroelectric photo ground state of {SrTiO$_3$}: Cavity materials engineering},
  journal = {Proceedings of the National Academy of Sciences},
  volume  = {118},
  number  = {31},
  pages   = {e2105618118},
  year    = {2021},
  doi     = {10.1073/pnas.2105618118},
}

@article{Curtis2023,
  author  = {Curtis, Jonathan B. and Michael, Marios H. and Demler, Eugene},
  title   = {Local fluctuations in cavity control of ferroelectricity},
  journal = {Physical Review Research},
  volume  = {5},
  number  = {4},
  pages   = {043118},
  year    = {2023},
  doi     = {10.1103/PhysRevResearch.5.043118},
}

@article{Ashida2020,
  author  = {Ashida, Yuto and {\.I}mamo{\u{g}}lu, Ata{\c{c}} and Faist, J{\'e}r{\^o}me and Jaksch, Dieter and Cavalleri, Andrea and Demler, Eugene},
  title   = {Quantum Electrodynamic Control of Matter: Cavity-Enhanced Ferroelectric Phase Transition},
  journal = {Physical Review X},
  volume  = {10},
  number  = {4},
  pages   = {041027},
  year    = {2020},
  doi     = {10.1103/PhysRevX.10.041027},
}

@article{Kozin2025,
  title = {Cavity-enhanced superconductivity via band engineering},
  author = {Kozin, Valerii K. and Thingstad, Even and Loss, Daniel and Klinovaja, Jelena},
  journal = {Phys. Rev. B},
  volume = {111},
  issue = {3},
  pages = {035410},
  numpages = {5},
  year = {2025},
  month = {Jan},
  publisher = {American Physical Society},
  doi = {10.1103/PhysRevB.111.035410},
  url = {https://link.aps.org/doi/10.1103/PhysRevB.111.035410}
}

@article{Grankin2023,
  author  = {Grankin, Andrey and Galitski, Victor M.},
  title   = {Interplay of hyperbolic plasmons and superconductivity},
  journal = {Physical Review B},
  volume  = {108},
  number  = {9},
  pages   = {094506},
  year    = {2023},
  doi     = {10.1103/PhysRevB.108.094506},
}

@article{LeDe2022,
  author  = {Le D{\'e}, Brieuc and Eckhardt, Christian J. and Kennes, Dante M. and Sentef, Michael A.},
  title   = {Cavity engineering of {Hubbard} {$U$} via phonon polaritons},
  journal = {Journal of Physics: Materials},
  volume  = {5},
  number  = {2},
  pages   = {024006},
  year    = {2022},
  doi     = {10.1088/2515-7639/ac618e},
}

@article{Schlawin2019,
  author  = {Schlawin, Frank and Cavalleri, Andrea and Jaksch, Dieter},
  title   = {Cavity-Mediated Electron-Photon Superconductivity},
  journal = {Physical Review Letters},
  volume  = {122},
  number  = {13},
  pages   = {133602},
  year    = {2019},
  doi     = {10.1103/PhysRevLett.122.133602},
}

@article{Allocca2019,
  author  = {Allocca, Andrew A. and Raines, Zachary M. and Curtis, Jonathan B. and Galitski, Victor M.},
  title   = {Cavity superconductor-polaritons},
  journal = {Physical Review B},
  volume  = {99},
  number  = {2},
  pages   = {020504},
  year    = {2019},
  doi     = {10.1103/PhysRevB.99.020504},
}

@article{Curtis2019,
  author  = {Curtis, Jonathan B. and Raines, Zachary M. and Allocca, Andrew A. and Hafezi, Mohammad and Galitski, Victor M.},
  title   = {Cavity Quantum {Eliashberg} Enhancement of Superconductivity},
  journal = {Physical Review Letters},
  volume  = {122},
  number  = {16},
  pages   = {167002},
  year    = {2019},
  doi     = {10.1103/PhysRevLett.122.167002},
}

@article{Sentef2018,
  author  = {Sentef, Michael A. and Ruggenthaler, Michael and Rubio, Angel},
  title   = {Cavity quantum-electrodynamical polaritonically enhanced electron-phonon coupling and its influence on superconductivity},
  journal = {Science Advances},
  volume  = {4},
  number  = {11},
  pages   = {eaau6969},
  year    = {2018},
  doi     = {10.1126/sciadv.aau6969},
}

@article{VinasBostrom2023,
  author  = {Vi{\~n}as Bostr{\"o}m, Emil and Sriram, Adithya and Claassen, Martin and Rubio, Angel},
  title   = {Controlling the magnetic state of the proximate quantum spin liquid {$\alpha$-RuCl$_3$} with an optical cavity},
  journal = {npj Computational Materials},
  volume  = {9},
  pages   = {202},
  year    = {2023},
  doi     = {10.1038/s41524-023-01158-6},
}

@article{RomanRoche2021,
  title = {Photon Condensation and Enhanced Magnetism in Cavity QED},
  author = {Rom\'an-Roche, Juan and Luis, Fernando and Zueco, David},
  journal = {Phys. Rev. Lett.},
  volume = {127},
  issue = {16},
  pages = {167201},
  numpages = {6},
  year = {2021},
  month = {Oct},
  publisher = {American Physical Society},
  doi = {10.1103/PhysRevLett.127.167201},
  url = {https://link.aps.org/doi/10.1103/PhysRevLett.127.167201}
}

@article{Cheng2025,
  author  = {Cheng, Xinle and Vi{\~n}as Bostr{\"o}m, Emil and Gao, Frank Y. and Baldini, Edoardo and Kennes, Dante M. and Rubio, Angel},
  title   = {Anyonic {Chern} insulator in graphene induced by surface electromagnon vacuum fluctuations},
  journal = {arXiv preprint arXiv:2511.10836},
  year    = {2025},
  eprint  = {2511.10836},
  archivePrefix = {arXiv},
  primaryClass = {cond-mat.mes-hall}
}

@article{Graziotto2026,
  author  = {Graziotto, Lorenzo and Enkner, Josefine and Chattopadhyay, Sambuddha and Curtis, Jonathan B. and Koskas, Ethan and Reichl, Christian and Wegscheider, Werner and Scalari, Giacomo and Demler, Eugene and Faist, J{\'e}r{\^o}me},
  title   = {Cavity quantum electrodynamics control of quantum {Hall} stripes},
  journal = {Nature Physics},
  volume  = {22},
  number  = {7},
  pages   = {1094--1099},
  year    = {2026},
  doi     = {10.1038/s41567-026-03287-3},
}

@article{Enkner2025,
  author  = {Enkner, Josefine and Graziotto, Lorenzo and Bori{\c{c}}i, Dalin and Appugliese, Felice and Reichl, Christian and Scalari, Giacomo and Regnault, Nicolas and Wegscheider, Werner and Ciuti, Cristiano and Faist, J{\'e}r{\^o}me},
  title   = {Tunable vacuum-field control of fractional and integer quantum {Hall} phases},
  journal = {Nature},
  volume  = {641},
  number  = {8064},
  pages   = {884--889},
  year    = {2025},
  doi     = {10.1038/s41586-025-08894-3}
}

@article{Enkner2024,
  author  = {Enkner, Josefine and Graziotto, Lorenzo and Appugliese, Felice and Rokaj, Vasil and Wang, Jie and Ruggenthaler, Michael and Reichl, Christian and Wegscheider, Werner and Rubio, Angel and Faist, J{\'e}r{\^o}me},
  title   = {Testing the Renormalization of the von {Klitzing} Constant by Cavity Vacuum Fields},
  journal = {Physical Review X},
  volume  = {14},
  number  = {2},
  pages   = {021038},
  year    = {2024},
  doi     = {10.1103/PhysRevX.14.021038},
}

@article{Appugliese2022,
  author  = {Appugliese, Felice and Enkner, Josefine and Paravicini-Bagliani, Gian Lorenzo and Beck, Mattias and Reichl, Christian and Wegscheider, Werner and Scalari, Giacomo and Ciuti, Cristiano and Faist, J{\'e}r{\^o}me},
  title   = {Breakdown of topological protection by cavity vacuum fields in the integer quantum {Hall} effect},
  journal = {Science},
  volume  = {375},
  number  = {6584},
  pages   = {1030--1034},
  year    = {2022},
  doi     = {10.1126/science.abl5818}
}

@article{ParaviciniBagliani2019,
  author  = {Paravicini-Bagliani, Gian L. and Appugliese, Felice and Richter, Eli and Valmorra, Federico and Keller, Janine and Beck, Mattias and Bartolo, Nicola and R{\"o}ssler, Clemens and Ihn, Thomas and Ensslin, Klaus and Ciuti, Cristiano and Scalari, Giacomo and Faist, J{\'e}r{\^o}me},
  title   = {Magneto-transport controlled by {Landau} polariton states},
  journal = {Nature Physics},
  volume  = {15},
  number  = {2},
  pages   = {186--190},
  year    = {2019},
  doi     = {10.1038/s41567-018-0346-y},
}

@article{Thomas2021,
  author  = {Thomas, Anoop and Devaux, Elo{\"i}se and Nagarajan, Kalaivanan and Rogez, Guillaume and Seidel, Marcus and Richard, Fanny and Genet, Cyriaque and Drillon, Marc and Ebbesen, Thomas W.},
  title   = {Large Enhancement of Ferromagnetism under a Collective Strong Coupling of {YBCO} Nanoparticles},
  journal = {Nano Letters},
  volume  = {21},
  number  = {10},
  pages   = {4365--4370},
  year    = {2021},
  doi     = {10.1021/acs.nanolett.1c00973},
}

@article{Thomas2025,
  author  = {Thomas, A. and Devaux, E. and Nagarajan, K. and Chervy, T. and Seidel, M. and Rogez, G. and Robert, J. and Drillon, M. and Ruan, T.-T. and Schlittenhardt, S. and Ruben, M. and Hagenm{\"u}ller, D. and Sch{\"u}tz, S. and Schachenmayer, J. and Genet, C. and Pupillo, G. and Ebbesen, T. W.},
  title   = {Exploring superconductivity under strong coupling with the vacuum electromagnetic field},
  journal = {The Journal of Chemical Physics},
  volume  = {162},
  number  = {13},
  pages   = {134701},
  year    = {2025},
  doi     = {10.1063/5.0231202},
}

@article{Keren2026,
  author  = {Keren, Itai and Webb, Tatiana A. and Zhang, Shuai and Xu, Jikai and Sun, Dihao and Kim, Brian S. Y. and Shin, Dongbin and Zhang, Songtian S. and Zhang, Junhe and Pereira, Giancarlo and Yao, Juntao and Okugawa, Takuya and Michael, Marios H. and Vi{\~n}as Bostr{\"o}m, Emil and Edgar, James H. and Wolf, Stuart and Julian, Matthew and Prasankumar, Rohit P. and Miyagawa, Kazuya and Kanoda, Kazushi and Gu, Genda and Cothrine, Matthew and Mandrus, David and Buzzi, Michele and Cavalleri, Andrea and Dean, Cory R. and Kennes, Dante M. and Millis, Andrew J. and Li, Qiang and Sentef, Michael A. and Rubio, Angel and Pasupathy, Abhay N. and Basov, D. N.},
  title   = {Cavity-altered superconductivity},
  journal = {Nature},
  volume  = {650},
  number  = {8103},
  pages   = {864--868},
  year    = {2026},
  doi     = {10.1038/s41586-025-10062-6},
}

@article{Wang2026,
  author  = {Wang, Zheyan and Cardoso, Gabriel and Yang, Liu and Gong, Xun and Zhang, Chi and Zhu, Yufei and Zhang, Dongbo and Pan, Nan and Cai, Hongbing and Chen, Yong P. and Jiang, Qing-Dong and Cheng, Guanghui and Wilczek, Frank and Zeng, Changgan},
  title   = {Evidence for vacuum-enhanced superconductivity in {NbSe$_2$}},
  journal = {Nature},
  volume  = {657},
  pages   = {912--917},
  year    = {2026},
  doi     = {10.1038/s41586-026-11037-x}
}

@article{SaezBlazquez2023,
  title = {Can We Observe Nonperturbative Vacuum Shifts in Cavity QED?},
  author = {S\'aez-Bl\'azquez, Roc\'io and de Bernardis, Daniele and Feist, Johannes and Rabl, Peter},
  journal = {Physical Review Letters},
  volume = {131},
  issue = {1},
  pages = {013602},
  numpages = {6},
  year = {2023},
  month = {Jul},
  publisher = {American Physical Society},
  doi = {10.1103/PhysRevLett.131.013602},
  url = {https://link.aps.org/doi/10.1103/PhysRevLett.131.013602}
}

@article{RomanRoche2022,
  title     = {Effective theory for matter in non-perturbative cavity {QED}},
  author    = {Rom{\'a}n-Roche, Juan and Zueco, David},
  journal   = {SciPost Physics Lecture Notes},
  pages     = {050},
  year      = {2022},
  publisher = {SciPost},
  doi       = {10.21468/SciPostPhysLectNotes.50},
  url       = {https://scipost.org/SciPostPhysLectNotes.50}
}

@article{Pantazopoulos2024,
  title = {Electrostatic nature of cavity-mediated interactions between low-energy matter excitations},
  author = {Pantazopoulos, Petros-Andreas and Feist, Johannes and Kamra, Akashdeep and Garc\'{\i}a-Vidal, Francisco J.},
  journal = {Phys. Rev. B},
  volume = {109},
  issue = {20},
  pages = {L201408},
  numpages = {5},
  year = {2024},
  month = {May},
  publisher = {American Physical Society},
  doi = {10.1103/PhysRevB.109.L201408},
  url = {https://link.aps.org/doi/10.1103/PhysRevB.109.L201408}
}

@misc{AndolinaArXiv,
  title         = {Electrostatics-induced breakdown of the integer quantum Hall effect in cavity QED},
  author        = {Gian Marcello Andolina and Zeno Bacciconi and Alberto Nardin and Marco Schirò and Peter Rabl and Daniele De Bernardis},
  year          = {2025},
  eprint        = {2511.04744},
  archivePrefix = {arXiv},
  primaryClass  = {cond-mat.mes-hall},
  doi           = {10.48550/arXiv.2511.04744},
  url           = {https://arxiv.org/abs/2511.04744}
}

@article{Moore1996,
  author     = {Moore, W. J. and Holm, R. T.},
  title      = {Infrared dielectric constant of gallium arsenide},
  journal    = {Journal of Applied Physics},
  volume     = {80},
  number     = {12},
  pages     = {6939--6944},
  year      = {1996},
  doi       = {10.1063/1.363818},
  publisher = {AIP Publishing}
}

@book{Novotny2012,
  author    = {Novotny, Lukas and Hecht, Bert},
  title     = {Principles of Nano-Optics},
  edition   = {2nd},
  publisher = {Cambridge University Press},
  address   = {Cambridge},
  year      = {2012},
  isbn      = {978-1-107-00546-4},
  doi       = {10.1017/CBO9780511794193}
}

@article{Sendner2016,
  author    = {Sendner, Michael and Nayak, Pabitra K. and Egger, David A. and Beck, Sebastian and M{\"u}ller, Christian and Epding, Bernd and Kowalsky, Wolfgang and Kronik, Leeor and Snaith, Henry J. and Pucci, Annemarie and Lovrin{\v{c}}i{\'c}, Robert},
  title     = {Optical phonons in methylammonium lead halide perovskites and implications for charge transport},
  journal   = {Materials Horizons},
  volume    = {3},
  pages     = {613--620},
  year      = {2016},
  doi       = {10.1039/C6MH00275G}
}

@article{Alfaromozaz2019,
  author = {Alfaro-Mozaz, F. J. and Rodrigo, S. G. and Alonso-Gonz{\'a}lez, P. and V{\'e}lez, S. and Dolado, I. and Casanova, F. and Hueso, L. E. and Mart{\'i}n-Moreno, L. and Hillenbrand, R. and Nikitin, A. Y.},
  title = {Deeply subwavelength phonon-polaritonic crystal made of a van der Waals material},
  journal = {Nature Communications},
  volume = {10},
  number = {1},
  pages = {42},
  year = {2019},
  doi = {10.1038/s41467-018-07795-6},
  publisher = {Nature Publishing Group}
}

@article{Deshko2016,
  author    = {Deshko, Yuriy and Krusin-Elbaum, Lia and Menon, Vinod and Khanikaev, Alexander and Trevino, Jorge},
  title     = {Surface plasmon polaritons in topological insulator nano-films and superlattices},
  journal   = {Optics Express},
  volume    = {24},
  number    = {7},
  pages     = {7398--7410},
  year      = {2016},
  doi       = {10.1364/OE.24.007398},
  publisher = {Optica Publishing Group}
}

@misc{Basko2026,
  title         = {Strong coupling polarons in cavity quantum materials: limits of cavity-induced electron mass renormalization},
  author        = {Basko, D. M.},
  year          = {2026},
  eprint        = {2609.25829},
  archivePrefix = {arXiv},
  primaryClass  = {cond-mat.str-el},
  doi           = {10.48550/arXiv.2609.25829},
  url           = {https://arxiv.org}
}

@article{Stormer1979,
  title   = {Two-dimensional electron gas at a semiconductor-semiconductor interface},
  author  = {St{\"{o}}rmer, H. L. and Dingle, R. and Gossard, A. C. and Wiegmann, W. and Sturge, M. D.},
  journal = {Solid State Communications},
  volume  = {29},
  number  = {10},
  pages   = {705--709},
  year    = {1979},
  doi     = {10.1016/0038-1098(79)91010-X},
  publisher = {Elsevier}
}

@article{Gallinet2011,
  title = {Ab initio theory of Fano resonances in plasmonic nanostructures and metamaterials},
  author = {Gallinet, Benjamin and Martin, Olivier J. F.},
  journal = {Phys. Rev. B},
  volume = {83},
  issue = {23},
  pages = {235427},
  numpages = {5},
  year = {2011},
  month = {Jun},
  publisher = {American Physical Society},
  doi = {10.1103/PhysRevB.83.235427},
}

@article{Jing2012,
  title = {Feshbach projection-operator partitioning for quantum open systems: Stochastic approach},
  author = {Jing, Jun and Wu, Lian-Ao and You, J. Q. and Yu, Ting},
  journal = {Phys. Rev. A},
  volume = {85},
  issue = {3},
  pages = {032123},
  numpages = {6},
  year = {2012},
  month = {Mar},
  publisher = {American Physical Society},
  doi = {10.1103/PhysRevA.85.032123},
}

@article{Shamshutdinova2008,
  title = {Feshbach projection-operator formalism applied to resonance scattering on Bargmann-type potentials},
  author = {Shamshutdinova, V. V. and Pichugin, K. N. and Rotter, I. and Samsonov, B. F.},
  journal = {Phys. Rev. A},
  volume = {78},
  issue = {6},
  pages = {062712},
  numpages = {11},
  year = {2008},
  month = {Dec},
  publisher = {American Physical Society},
  doi = {10.1103/PhysRevA.78.062712},
}

@article{Lentrodt2020,
  title = {Ab Initio Few-Mode Theory for Quantum Potential Scattering Problems},
  author = {Lentrodt, Dominik and Evers, J\"org},
  journal = {Phys. Rev. X},
  volume = {10},
  issue = {1},
  pages = {011008},
  numpages = {31},
  year = {2020},
  month = {Jan},
  publisher = {American Physical Society},
  doi = {10.1103/PhysRevX.10.011008},
}

@article{Rotter2009,
  title = {A non-Hermitian Hamilton operator and the physics of open quantum systems},
  author = {Rotter, Ingrid},
  journal = {Journal of Physics A: Mathematical and Theoretical},
  volume = {42},
  number = {15},
  pages = {153001},
  year = {2009},
  month = {Mar},
  publisher = {IOP Publishing},
  doi = {10.1088/1751-8113/42/15/153001},
  url = {https://iopscience.iop.org/article/10.1088/1751-8113/42/15/153001}
}

@article{Breit1929,
  title = {The Effect of Retardation on the Interaction of Two Electrons},
  author = {Breit, G.},
  journal = {Physical Review},
  volume = {34},
  issue = {4},
  pages = {553--573},
  numpages = {0},
  year = {1929},
  month = {Aug},
  publisher = {American Physical Society},
  doi = {10.1103/PhysRev.34.553},
  url = {https://link.aps.org/doi/10.1103/PhysRev.34.553}
}

@phdthesis{Reichl2014,
  author       = {Reichl, Christian},
  title        = {MBE growth of ultrahigh-mobility 2DEGs in GaAs/AlGaAs},
  school       = {ETH Zurich},
  year         = {2014},
  doi          = {10.3929/ethz-a-010346766},
}

@article{Sammon2018,
  title = {Mobility and quantum mobility of modern GaAs/AlGaAs heterostructures},
  author = {Sammon, M. and Zudov, M. A. and Shklovskii, B. I.},
  journal = {Phys. Rev. Materials},
  volume = {2},
  issue = {6},
  pages = {064604},
  numpages = {12},
  year = {2018},
  month = {Jun},
  publisher = {American Physical Society},
  doi = {10.1103/PhysRevMaterials.2.064604},
}

@article{Hubbard1959,
  author  = {Hubbard, J.},
  title   = {Calculation of Partition Functions},
  journal = {Phys. Rev. Lett.},
  volume  = {3},
  pages   = {77--78},
  year    = {1959},
  doi     = {10.1103/PhysRevLett.3.77},
  url     = {https://doi.org/10.1103/PhysRevLett.3.77}
}

@article{Stratonovich1957,
  author  = {Stratonovich, R. L.},
  title   = {On a Method of Calculating Quantum Distribution Functions},
  journal = {Sov. Phys. Dokl.},
  volume  = {2},
  pages   = {416},
  year    = {1957},
  url     = {https://ui.adsabs.harvard.edu/abs/1957SPhD....2..416S/abstract}
}

@book{NegeleOrland1988,
  author    = {Negele, J. W. and Orland, H.},
  title     = {Quantum Many-Particle Systems},
  publisher = {Addison-Wesley},
  address   = {Redwood City},
  year      = {1988},
  doi       = {10.1201/9780429497926},
  url       = {https://doi.org/10.1201/9780429497926}
}

@book{AltlandSimons2010,
  author    = {Altland, A. and Simons, B. D.},
  title     = {Condensed Matter Field Theory},
  edition   = {2nd},
  publisher = {Cambridge University Press},
  address   = {Cambridge},
  year      = {2010},
  doi       = {10.1017/CBO9780511789984},
  url       = {https://doi.org/10.1017/CBO9780511789984}
}

@article{BohmPines1953,
  author  = {Bohm, D. and Pines, D.},
  title   = {A Collective Description of Electron Interactions: {III}. {C}oulomb Interactions in a Degenerate Electron Gas},
  journal = {Phys. Rev.},
  volume  = {92},
  pages   = {609--625},
  year    = {1953},
  doi     = {10.1103/PhysRev.92.609},
  url     = {https://doi.org/10.1103/PhysRev.92.609}
}

@article{GellMannBrueckner1957,
  author  = {Gell-Mann, M. and Brueckner, K. A.},
  title   = {Correlation Energy of an Electron Gas at High Density},
  journal = {Phys. Rev.},
  volume  = {106},
  pages   = {364--368},
  year    = {1957},
  doi     = {10.1103/PhysRev.106.364},
  url     = {https://doi.org/10.1103/PhysRev.106.364}
}

@article{Goldstone1957,
  author  = {Goldstone, J.},
  title   = {Derivation of the {B}rueckner many-body theory},
  journal = {Proc. R. Soc. Lond. A},
  volume  = {239},
  pages   = {267--279},
  year    = {1957},
  doi     = {10.1098/rspa.1957.0037},
  url     = {https://doi.org/10.1098/rspa.1957.0037}
}

@article{LangrethPerdew1977,
  author  = {Langreth, D. C. and Perdew, J. P.},
  title   = {Exchange-correlation energy of a metallic surface: Wave-vector analysis},
  journal = {Phys. Rev. B},
  volume  = {15},
  pages   = {2884--2901},
  year    = {1977},
  doi     = {10.1103/PhysRevB.15.2884},
  url     = {https://doi.org/10.1103/PhysRevB.15.2884}
}

@article{Eisenstein1992,
  author  = {Eisenstein, J. P. and Pfeiffer, L. N. and West, K. W.},
  title   = {Negative compressibility of interacting two-dimensional electron and quasiparticle gases},
  journal = {Phys. Rev. Lett.},
  volume  = {68},
  pages   = {674--677},
  year    = {1992},
  doi     = {10.1103/PhysRevLett.68.674},
  url     = {https://doi.org/10.1103/PhysRevLett.68.674}
}

@article{Dobson2006,
  author  = {Dobson, J. F. and White, A. and Rubio, A.},
  title   = {Asymptotics of the Dispersion Interaction: Analytic Benchmarks for van der {W}aals Energy Functionals},
  journal = {Phys. Rev. Lett.},
  volume  = {96},
  pages   = {073201},
  year    = {2006},
  doi     = {10.1103/PhysRevLett.96.073201},
  url     = {https://doi.org/10.1103/PhysRevLett.96.073201}
}

@article{NatafCiuti2010,
  author  = {Nataf, P. and Ciuti, C.},
  title   = {No-go theorem for superradiant quantum phase transitions in cavity {QED} and counter-example in circuit {QED}},
  journal = {Nat. Commun.},
  volume  = {1},
  pages   = {72},
  year    = {2010},
  doi     = {10.1038/ncomms1069},
  url     = {https://doi.org/10.1038/ncomms1069}
}

@article{Andolina2019,
  author  = {Andolina, G. M. and Pellegrino, F. M. D. and Giovannetti, V. and MacDonald, A. H. and Polini, M.},
  title   = {Cavity quantum electrodynamics of strongly correlated electron systems: A no-go theorem for photon condensation},
  journal = {Phys. Rev. B},
  volume  = {100},
  pages   = {121109},
  year    = {2019},
  doi     = {10.1103/PhysRevB.100.121109},
  url     = {https://doi.org/10.1103/PhysRevB.100.121109}
}

@article{Lifshitz1956,
  author  = {Lifshitz, E. M.},
  title   = {The Theory of Molecular Attractive Forces between Solids},
  journal = {Sov. Phys. JETP},
  volume  = {2},
  pages   = {73--83},
  year    = {1956},
  url     = {http://jetp.ras.ru/cgi-bin/e/index/e/2/1/p73?a=list}
}

@phdthesis{Fernandezpradilla2025,
  author       = {Fern{\'a}ndez de la Pradilla Viso, Diego},
  title        = {From weak to ultrastrong coupling in light-matter interactions},
  school       = {Universidad Aut{\'o}noma de Madrid},
  year         = 2025,
  address      = {Madrid, Espa{\~n}a},
  url          = {https://repositorio.uam.es/entities/publication/9677a1e4-2bee-4301-9799-f05849daf923}
}

@article{Mak2010,
  author  = {Mak, W. Y. and Das Gupta, K. and Beere, H. E. and Farrer, I. and Sfigakis, F. and Ritchie, D. A.},
  title   = {Distinguishing impurity concentrations in {GaAs} and {AlGaAs}, using very shallow undoped heterostructures},
  journal = {Appl. Phys. Lett.},
  volume  = {97},
  pages   = {242107},
  year    = {2010},
  doi     = {10.1063/1.3522651},
  url     = {https://doi.org/10.1063/1.3522651}
}

@article{Kim2020,
  author  = {Kim, M. and Xu, S. G. and Berdyugin, A. I. and Principi, A. and Slizovskiy, S. and Xin, N. and Kumaravadivel, P. and Kuang, W. and Hamer, M. and Krishna Kumar, R. and Gorbachev, R. V. and Watanabe, K. and Taniguchi, T. and Grigorieva, I. V. and Fal'ko, V. I. and Polini, M. and Geim, A. K.},
  title   = {Control of electron-electron interaction in graphene by proximity screening},
  journal = {Nat. Commun.},
  volume  = {11},
  pages   = {2339},
  year    = {2020},
  doi     = {10.1038/s41467-020-15829-1},
  url     = {https://doi.org/10.1038/s41467-020-15829-1}
}

@article{Stepanov2020,
  author  = {Stepanov, P. and Das, I. and Lu, X. and Fahimniya, A. and Watanabe, K. and Taniguchi, T. and Koppens, F. H. L. and Lischner, J. and Levitov, L. and Efetov, D. K.},
  title   = {Untying the insulating and superconducting orders in magic-angle graphene},
  journal = {Nature},
  volume  = {583},
  pages   = {375--378},
  year    = {2020},
  doi     = {10.1038/s41586-020-2459-6},
  url     = {https://doi.org/10.1038/s41586-020-2459-6}
}

@article{Liu2021,
  author  = {Liu, X. and Wang, Z. and Watanabe, K. and Taniguchi, T. and Vafek, O. and Li, J. I. A.},
  title   = {Tuning electron correlation in magic-angle twisted bilayer graphene using {Coulomb} screening},
  journal = {Science},
  volume  = {371},
  pages   = {1261--1265},
  year    = {2021},
  doi     = {10.1126/science.abb8754},
  url     = {https://doi.org/10.1126/science.abb8754}
}

@article{Han2009,
  author  = {Han, J. and Lakhtakia, A.},
  title   = {Semiconductor split-ring resonators for thermally tunable, terahertz metamaterials},
  journal = {J. Mod. Opt.},
  volume  = {56},
  pages   = {554--557},
  year    = {2009},
  doi     = {10.1080/09500340802621785},
  url     = {https://doi.org/10.1080/09500340802621785}
}

@article{Law2012,
  author  = {Law, S. and Adams, D. C. and Taylor, A. M. and Wasserman, D.},
  title   = {Mid-infrared designer metals},
  journal = {Opt. Express},
  volume  = {20},
  pages   = {12155--12165},
  year    = {2012},
  doi     = {10.1364/OE.20.012155},
  url     = {https://doi.org/10.1364/OE.20.012155}
}

@article{Wu2015,
  author  = {Wu, J.-S. and Basov, D. N. and Fogler, M. M.},
  title   = {Topological insulators are tunable waveguides for hyperbolic polaritons},
  journal = {Phys. Rev. B},
  volume  = {92},
  pages   = {205430},
  year    = {2015},
  doi     = {10.1103/PhysRevB.92.205430},
  url     = {https://doi.org/10.1103/PhysRevB.92.205430}
}

@book{Jackson1999,
  author    = {Jackson, John David},
  title     = {Classical Electrodynamics},
  edition   = {3rd},
  publisher = {John Wiley \& Sons},
  address   = {New York},
  year      = {1999},
  pages     = {832},
  isbn      = {978-0-471-30932-1},
  lccn      = {97046873},
  url       = {https://www.wiley.com/en-us/Classical+Electrodynamics%2C+3rd+Edition-p-9780471309321}
}

@article{Woessner2015,
  author  = {Woessner, A. and Lundeberg, M. B. and Gao, Y. and Principi, A. and Alonso-Gonz{\'a}lez, P. and Carrega, M. and Watanabe, K. and Taniguchi, T. and Vignale, G. and Polini, M. and Hone, J. and Hillenbrand, R. and Koppens, F. H. L.},
  title   = {Highly confined low-loss plasmons in graphene--boron nitride heterostructures},
  journal = {Nat. Mater.},
  volume  = {14},
  pages   = {421--425},
  year    = {2015},
  doi     = {10.1038/nmat4169},
  url     = {https://doi.org/10.1038/nmat4169}
}

@article{Pogna2021,
  author  = {Pogna, E. A. A. and Viti, L. and Politano, A. and Brambilla, M. and Scamarcio, G. and Vitiello, M. S.},
  title   = {Mapping propagation of collective modes in {Bi$_2$Se$_3$} and {Bi$_2$Te$_{2.2}$Se$_{0.8}$} topological insulators by near-field terahertz nanoscopy},
  journal = {Nat. Commun.},
  volume  = {12},
  pages   = {6672},
  year    = {2021},
  doi     = {10.1038/s41467-021-26831-6},
  url     = {https://doi.org/10.1038/s41467-021-26831-6}
}

@article{Ashkenov2003,
  author  = {Ashkenov, N. and Mbenkum, B. N. and Bundesmann, C. and Riede, V. and Lorenz, M. and Spemann, D. and Kaidashev, E. M. and Kasic, A. and Schubert, M. and Grundmann, M. and Wagner, G. and Neumann, H. and Darakchieva, V. and Arwin, H. and Monemar, B.},
  title   = {Infrared dielectric functions and phonon modes of high-quality {ZnO} films},
  journal = {J. Appl. Phys.},
  volume  = {93},
  pages   = {126--133},
  year    = {2003},
  doi     = {10.1063/1.1526935},
  url     = {https://doi.org/10.1063/1.1526935}
}

@article{Chochol2016,
  author  = {Chochol, J. and Postava, K. and {\v{C}}ada, M. and Vanwolleghem, M. and Halaga{\v{c}}ka, L. and Lampin, J.-F. and Pi{\v{s}}tora, J.},
  title   = {Magneto-optical properties of {InSb} for terahertz applications},
  journal = {AIP Adv.},
  volume  = {6},
  pages   = {115021},
  year    = {2016},
  doi     = {10.1063/1.4968178},
  url     = {https://doi.org/10.1063/1.4968178}
}

@article{Panish1969,
  title={Temperature Dependence of the Energy Gap in GaAs and GaP},
  author={Panish, M. B. and Casey, H. C., Jr.},
  journal={Journal of Applied Physics},
  volume={40},
  number={1},
  pages={163--167},
  year={1969},
  publisher={AIP Publishing},
  doi={10.1063/1.1657024},
  url={https://doi.org/10.1063/1.1657024}
}

@article{Martinez2017,
  title={Determination of the energy band gap of {Bi}$_2${Se}$_3$},
  author={Martinez, G. and Piot, B. A. and Hakl, M. and Potemski, M. and Hor, Y. S. and Materna, A. and Strzelecka, S. G. and Hruban, A. and Caha, O. and Nov{\'a}k, J. and Dubroka, A. and Dra{\v{s}}ar, {\v{C}}. and Orlita, M.},
  journal={Scientific Reports},
  volume={7},
  number={1},
  pages={6891},
  year={2017},
  month={Jul},
  publisher={Nature Publishing Group},
  doi={10.1038/s41598-017-07211-x},
  url={https://www.nature.com/articles/s41598-017-07211-x}
}

@article{MoriAndo1989,
  author  = {Mori, N. and Ando, T.},
  title   = {Electron--optical-phonon interaction in single and double heterostructures},
  journal = {Phys. Rev. B},
  volume  = {40},
  pages   = {6175--6188},
  year    = {1989},
  doi     = {10.1103/PhysRevB.40.6175}
}

@article{Hwang2010,
  author  = {Hwang, E. H. and Sensarma, Rajdeep and Das Sarma, S.},
  title   = {Plasmon-phonon coupling in graphene},
  journal = {Phys. Rev. B},
  volume  = {82},
  pages   = {195406},
  year    = {2010},
  doi     = {10.1103/PhysRevB.82.195406}
}

@article{Aryasetiawan2004,
  author  = {Aryasetiawan, F. and Imada, M. and Georges, A. and Kotliar, G. and Biermann, S. and Lichtenstein, A. I.},
  title   = {Frequency-dependent local interactions and low-energy effective models from electronic structure calculations},
  journal = {Phys. Rev. B},
  volume  = {70},
  pages   = {195104},
  year    = {2004},
  doi     = {10.1103/PhysRevB.70.195104}
}

@article{WernerMillis2010,
  author  = {Werner, Philipp and Millis, Andrew J.},
  title   = {Dynamical Screening in Correlated Electron Materials},
  journal = {Phys. Rev. Lett.},
  volume  = {104},
  pages   = {146401},
  year    = {2010},
  doi     = {10.1103/PhysRevLett.104.146401}
}

@article{Steinke2020,
  author  = {Steinke, Christina and Wehling, Tim O. and R{\"o}sner, Malte},
  title   = {Coulomb-engineered heterojunctions and dynamical screening in transition metal dichalcogenide monolayers},
  journal = {Phys. Rev. B},
  volume  = {102},
  pages   = {115111},
  year    = {2020},
  doi     = {10.1103/PhysRevB.102.115111}
}

@article{RothLaxZwerdling1959,
  author  = {Roth, Laura M. and Lax, Benjamin and Zwerdling, Solomon},
  title   = {Theory of Optical Magneto-Absorption Effects in Semiconductors},
  journal = {Phys. Rev.},
  volume  = {114},
  pages   = {90--104},
  year    = {1959},
  doi     = {10.1103/PhysRev.114.90}
}

@article{Dingle1978,
  author  = {Dingle, R. and St{\"o}rmer, H. L. and Gossard, A. C. and Wiegmann, W.},
  title   = {Electron mobilities in modulation-doped semiconductor heterojunction superlattices},
  journal = {Appl. Phys. Lett.},
  volume  = {33},
  number  = {7},
  pages   = {665--667},
  year    = {1978},
  doi     = {10.1063/1.90457}
}

@article{Kane1993,
  author  = {Kane, B. E. and Pfeiffer, L. N. and West, K. W. and Harnett, C. K.},
  title   = {Variable density high mobility two-dimensional electron and hole gases in a gated {GaAs/Al$_x$Ga$_{1-x}$As} heterostructure},
  journal = {Appl. Phys. Lett.},
  volume  = {63},
  number  = {15},
  pages   = {2132--2134},
  year    = {1993},
  doi     = {10.1063/1.110563}
}

@article{Mak2013,
  author  = {Mak, W. Y. and Sfigakis, F. and Das Gupta, K. and Klochan, O. and Beere, H. E. and Farrer, I. and Griffiths, J. P. and Jones, G. A. C. and Hamilton, A. R. and Ritchie, D. A.},
  title   = {Ultra-shallow quantum dots in an undoped {GaAs/AlGaAs} two-dimensional electron gas},
  journal = {Appl. Phys. Lett.},
  volume  = {102},
  number  = {10},
  pages   = {103507},
  year    = {2013},
  doi     = {10.1063/1.4795613}
}

@article{Rossler2010,
  author  = {R{\"o}ssler, C. and Feil, T. and Mensch, P. and Ihn, T. and Ensslin, K. and Schuh, D. and Wegscheider, W.},
  title   = {Gating of high-mobility two-dimensional electron gases in {GaAs/AlGaAs} heterostructures},
  journal = {New J. Phys.},
  volume  = {12},
  number  = {4},
  pages   = {043007},
  year    = {2010},
  doi     = {10.1088/1367-2630/12/4/043007}
}

@article{Friedland1996,
  author  = {Friedland, K.-J. and Hey, R. and Kostial, H. and Klann, R. and Ploog, K.},
  title   = {New concept for the reduction of impurity scattering in remotely doped {GaAs} quantum wells},
  journal = {Phys. Rev. Lett.},
  volume  = {77},
  pages   = {4616--4619},
  year    = {1996},
  doi     = {10.1103/PhysRevLett.77.4616}
}

@article{Qi2009,
  author  = {Qi, Xiao-Liang and Li, Rundong and Zang, Jiadong and Zhang, Shou-Cheng},
  title   = {Inducing a Magnetic Monopole with Topological Surface States},
  journal = {Science},
  volume  = {323},
  number  = {5918},
  pages   = {1184--1187},
  year    = {2009},
  doi     = {10.1126/science.1167747}
}

@article{Trotter1959,
  author = {Trotter, H. F.},
  title = {On the product of semi-groups of operators},
  journal = {Proc. Am. Math. Soc.},
  volume = {10},
  pages = {545},
  year = {1959},
  doi = {10.1090/S0002-9939-1959-0108732-6}
}

@article{Brillouin1932,
  author = {Brillouin, L.},
  title = {Les probl\`emes de perturbations et les champs self-consistents},
  journal = {J. Phys. Radium},
  volume = {3},
  pages = {373},
  year = {1932},
  doi = {10.1051/jphysrad:0193200309037300}
}

@book{ShavittBartlett2009,
  author = {Shavitt, I. and Bartlett, R. J.},
  title = {Many-Body Methods in Chemistry and Physics: {MBPT} and Coupled-Cluster Theory},
  publisher = {Cambridge University Press},
  address = {Cambridge},
  year = {2009},
  doi = {10.1017/CBO9780511596834}
}

@article{Jackson2002,
  author  = {Jackson, J. D.},
  title   = {From {L}orenz to {C}oulomb and other explicit gauge transformations},
  journal = {American Journal of Physics},
  volume  = {70},
  number  = {9},
  pages   = {917--928},
  year    = {2002},
  doi     = {10.1119/1.1491265}
}

@incollection{LaxMilgram1954,
  author    = {Lax, Peter D. and Milgram, Arthur N.},
  title     = {Parabolic equations},
  booktitle = {Contributions to the Theory of Partial Differential Equations},
  series    = {Annals of Mathematics Studies},
  volume    = {33},
  pages     = {167--190},
  publisher = {Princeton University Press},
  address   = {Princeton},
  year      = {1954},
  doi       = {10.1515/9781400882182-010}
}

@article{Kiffner2019,
  author  = {Kiffner, Martin and Coulthard, Jonathan R. and Schlawin, Frank and Ardavan, Arzhang and Jaksch, Dieter},
  title   = {Manipulating quantum materials with quantum light},
  journal = {Phys. Rev. B},
  volume  = {99},
  pages   = {085116},
  year    = {2019},
  doi     = {10.1103/PhysRevB.99.085116}
}

@article{LiEckstein2020,
  author  = {Li, Jiajun and Eckstein, Martin},
  title   = {Manipulating Intertwined Orders in Solids with Quantum Light},
  journal = {Phys. Rev. Lett.},
  volume  = {125},
  pages   = {217402},
  year    = {2020},
  doi     = {10.1103/PhysRevLett.125.217402}
}

@article{Nataf2019,
  author  = {Nataf, Pierre and Champel, Thierry and Blatter, Gianni and Basko, Denis M.},
  title   = {Rashba Cavity {QED}: A Route Towards the Superradiant Quantum Phase Transition},
  journal = {Phys. Rev. Lett.},
  volume  = {123},
  pages   = {207402},
  year    = {2019},
  doi     = {10.1103/PhysRevLett.123.207402}
}

@article{Andolina2020,
  author  = {Andolina, G. M. and Pellegrino, F. M. D. and Giovannetti, V. and MacDonald, A. H. and Polini, M.},
  title   = {Theory of photon condensation in a spatially varying electromagnetic field},
  journal = {Phys. Rev. B},
  volume  = {102},
  pages   = {125137},
  year    = {2020},
  doi     = {10.1103/PhysRevB.102.125137}
}

@misc{CiutiComment2026,
  title         = {Comment on ``{Electrostatics-induced breakdown of the integer quantum Hall effect in cavity QED}''},
  author        = {Ciuti, C. and Scalari, G. and Faist, J.},
  year          = {2026},
  eprint        = {2601.14974},
  archivePrefix = {arXiv},
  primaryClass  = {cond-mat.mes-hall},
  doi           = {10.48550/arXiv.2601.14974},
  url           = {https://arxiv.org/abs/2601.14974}
}

\end{document}